\documentclass[3p]{elsarticle}
\usepackage[T1]{fontenc}
\usepackage[utf8]{inputenc}
\usepackage{amsmath,amssymb,amsthm,mathtools,bm}
\usepackage{graphicx,booktabs,multirow,enumitem,xcolor,hyperref,physics,float,subcaption,setspace,tabularx,array,longtable}
\usepackage[nameinlink,noabbrev]{cleveref}
\usepackage{lineno}

\usepackage{rotating}
\usepackage{adjustbox}
\usepackage[table]{xcolor}

\hypersetup{colorlinks=true,linkcolor=blue,citecolor=blue,urlcolor=blue}

\usepackage{tikz}
\usepackage{verbatim}
\usepackage{todonotes} 
\usetikzlibrary{arrows.meta,calc,decorations.text,angles,quotes}

\makeatletter
\def\ps@pprintTitle{%
  \let\@oddhead\@empty
  \let\@evenhead\@empty
  \def\@oddfoot{\footnotesize\itshape
    Preprint submitted to \ifx\@journal\@empty Elsevier\else\@journal\fi\hfill\today}%
  \let\@evenfoot\@oddfoot
}
\makeatother

\newtheorem{theorem}{Theorem}[section]
\newtheorem{proposition}[theorem]{Proposition}
\newtheorem{remark}[theorem]{Remark}

\newtheorem{lemma}[theorem]{Lemma}
\newtheorem{corollary}[theorem]{Corollary}

\numberwithin{equation}{section}

\newcommand{\bn}{\boldsymbol{n}}
\newcommand{\bnu}{\boldsymbol{\nu}}

\newcommand{\be}{\boldsymbol{e}}

\newcommand{\bg}{\boldsymbol{g}}

\newcommand{\CAtfinal}{2.0}
\newcommand{\CAthetafinal}{89.84}

\newcommand{\CAsettletime}{0.7}
\newcommand{\acval}{30}
\newcommand{\tpreeq}{0.05}
\newcommand{\ratewindow}{[0.002,0.01]}
\newcommand{\ratewindowdv}{[0,0.05]}
\newcommand{\Dcval}{3\times10^{-2}}

\begin{document}

\begin{frontmatter}

\title{A ternary phase-field model for evaporation-induced salt precipitation: Sharp-interface asymptotics and numerical verification}

\author[1]{Tufan Ghosh\corref{cor1}}
\ead{tufan.ghosh@ians.uni-stuttgart.de}
\author[2]{Rainer Helmig}
\ead{rainer.helmig@iws.uni-stuttgart.de}
\author[1]{Christian Rohde}
\ead{christian.rohde@ians.uni-stuttgart.de}

\cortext[cor1]{Corresponding author.}

\address[1]{Institute of Applied Analysis and Numerical Simulation, University of Stuttgart, Stuttgart, Germany}
\address[2]{Institute for Modelling Hydraulic and Environmental Systems, University of Stuttgart, Stuttgart, Germany}

\begin{abstract}
We derive a ternary phase-field model for evaporation-induced salt precipitation in liquid--gas--mineral systems from a sharp-interface description of the coupled mass, momentum, component, and energy balances. Building on a recent Onsager-type exchange formulation, evaporation and precipitation processes are modelled by pairwise phase exchanges, which are driven by differences of chemical potentials derived from a single free energy. We extend this structure in two directions. The model distinguishes water in the brine from vapour in the gas, so that evaporation slows down when vapour diffusion is slow and stops at a salt content set by Raoult's law and the Kelvin effect. It also treats substrates and pores with moving liquid--gas--mineral contact lines. A reduced, diffusion-dominated model is shown to be thermodynamically consistent with reactions active. Matched asymptotic expansions recover the sharp-interface problem, including the Young--Neumann condition and the interface velocity laws. We  calibrate the Onsager coefficients to linearized Hertz--Knudsen evaporation and quadratic mass-action precipitation. A semi-implicit finite-volume scheme in exchange form preserves the phase-fraction constraint and the salt inventory to round-off and monitors the discrete energy balance. In the computations, the discrete energy balance closes to within \(0.2\%\), the contact angle relaxes to the Young angle from both sides to within \(0.2^\circ\), and the interface width and normal velocity agree with the asymptotic predictions without fitted parameters. Evaporation stops at the parameter-free Raoult--Kelvin salt content to within \(0.0015\), also in the limit of vanishing interface thickness. In a pore between two grains, mineral grows from the contact lines and clogs the openings beside the grains, while the throat between them stays open.
\end{abstract}


\end{frontmatter}

%------------------------------------------------------------------------
%------------------------------------------------------------------------
\section{Introduction}\label{sec:intro}
%------------------------------------------------------------------------
%------------------------------------------------------------------------
Evaporation-driven salt precipitation in porous media is a pervasive and complex physicochemical process that compromises the performance and longevity of many critical natural and engineered systems. The adverse impacts span a wide spectrum, including the degradation of salt-affected agricultural soils \citep{shokriMultiScale2024}, the decay of porous building materials \citep{doehneSalt2002}, potential sequestration capacity impairment in saline aquifer CO$_2$ storage \citep{cuiReview2023}, and efficiency losses in solar-driven interfacial desalination \citep{yangDevelopingSaltRejectingEvaporators2024}.

At the continuum scale, it is described within the classical theory of flow in porous media \citep{bear1972dynamics,hassanizadeh1990mechanics,helmig1997multiphase} and by reactive-transport simulation \citep{steefel2015reactive}. The precipitated mineral changes the pore geometry and the transport properties, and it can clog the pore space. In stone and other porous materials, growing crystals also exert a crystallization pressure, which \citet{steiger2005crystal} identified as the mechanism of salt damage. The chemomechanics of this damage was reviewed by \citet{espinosa2010salt} and \citet{flatt2014salt}.

At the pore scale, the process couples interface motion, phase change, component transport, and mineral growth. Three interfaces evolve at the same time: liquid--gas, liquid--mineral, and gas--mineral. They meet at moving triple junctions, whose equilibrium is set by the Young--Neumann balance of interfacial tensions \citep{deGennes2004capillarity}. A sharp-interface formulation describes this system by bulk partial differential equations coupled through jump conditions on the interfaces. Solving it numerically requires tracking the interfaces explicitly. This becomes impractical when interfaces merge, change topology, or when new solid forms continuously, which is the typical situation in a drying pore.

Diffuse-interface, or phase-field, methods avoid interface tracking. They replace each sharp interface by a thin transition layer, described by order parameters that are computed as part of the solution. The approach goes back to the interfacial free energy of \citet{cahn1958free} and to its dynamic forms for spinodal decomposition \citep{cahn1961spinodal} and for the motion of antiphase boundaries \citep{allen1979microscopic}. Phase-field methods are now a standard tool for free-boundary problems. They have been reviewed for fluid mechanics by \citet{anderson1998diffuse} and for solidification and microstructure evolution by \citet{boettinger2002phase} and \citet{chen2002phase}. \citet{jacqmin1999calculation} gave a variational formulation of two-phase Navier--Stokes flow.

For binary systems, the mathematical foundations are well established. They rest on the asymptotic theory of internal layers and diffuse interfaces \citep{fife1988dynamics}. \citet{bronsard1991motion} and \citet{rubinstein1989fast} independently showed that reaction--diffusion dynamics converge to motion by mean curvature. \citet{caginalp1986stefan} related phase-field equations to Stefan-type free-boundary problems. \citet{chen1996generation} established the generation and propagation of sharp interfaces for Allen--Cahn-type equations. \citet{chen1994spectrum} obtained the underlying spectral estimates. \citet{alikakos1994convergence} proved convergence of the Cahn--Hilliard equation to the Hele--Shaw problem, and related singular limits were studied by \citet{pego1989front} and \citet{alfaro2006singular}.

A second requirement for reliable phase-field models is a consistent energy structure. Models with a free energy that decreases along solutions are physically sound, and they lead to numerically stable schemes. Examples are the quasi-incompressible Cahn--Hilliard fluid of \citet{lowengrub1998quasi}, the thermodynamically consistent variable-density model of \citet{abels2012diffuse}, and the variable-density two-phase flow model of \citet{shen2010siam}. \citet{boyer2002theoretical} gave an early theoretical and numerical treatment of incompressible mixtures with phase separation. Energy-stable schemes were developed by \citet{wise2009energy}, \citet{guillen2013second}, and \citet{chen2016jcp}, and \citet{magaletti2013shock} studied the sharp-interface limit of the Cahn--Hilliard/Navier--Stokes system.

Evaporation-induced precipitation needs more than a binary model. It involves at least three phases, so the order parameter lives on a Gibbs simplex. Ternary and multiphase phase-field models have been developed in depth for alloy solidification and grain growth \citep{kim1999phase,emmerich2003diffuse,folch2005quantitative,nestler2005multicomponent,kim2007multiphase,moelans2008quantitative}. \citet{garcke1999multiphase} introduced a multiphase-field concept for moving boundaries with multiple junctions, and \citet{boyer2006cahn} formulated a three-component Cahn--Hilliard flow model. In porous media, ternary models have been applied to precipitation and dissolution. \citet{redeker2016upscaling} developed a tri-phase model with upscaling, and \citet{bringedal2020precipitation} a precipitation--dissolution model. \citet{rohde2021ternary} formulated a thermodynamically consistent ternary Cahn--Hilliard--Navier--Stokes model.

Evaporation has been studied extensively as well, but mostly without precipitation. \citet{deegan1997capillary} explained the coffee-ring deposits of drying droplets by capillary flow, and \citet{hu2002evaporating} analysed the evaporation of sessile droplets. In porous media, \citet{shokri2011evaporation} and \citet{shokri2011water} characterized drying rates and the second stage of evaporation, and \citet{bringedal2025density} analysed density instabilities driven by evaporation. \citet{ghosh2025phase} developed a phase-field model of evaporation from porous media together with its upscaling to the Darcy scale. Most recently, \citet{yang2025porescale} simulated brine de-wetting and salt precipitation at the pore scale during CO$_2$ injection.

These lines of work have developed largely in parallel. The reactive ternary models describe precipitation in a rigorous multiphase setting, but not together with evaporation at a moving liquid--gas--mineral triple junction. The evaporation models, in turn, do not include mineral growth. The closest work is the model of \citet{zendehroud2026combined} for aerosol droplets with a crystallizing solute. It is a thermodynamically consistent three-phase Cahn--Hilliard/Allen--Cahn model, in which every change of phase composition is a pairwise exchange driven by a difference of chemical potentials. The free energy couples the phase fields to a conserved solute. The authors establish the energy-dissipation and gradient-flow structure and a saddle-point weak formulation. Their spherically symmetric simulations show droplets that evaporate completely, remain as solution droplets, or form a crystalline crust. We adopt this exchange structure. Three aspects, however, are outside the scope of their model. Evaporation is driven by the interfacial energies rather than by the vapour content of the gas. The droplets are free, so there is no substrate and no contact line. The sharp-interface limit is not analysed.

The present paper addresses these three aspects and adds a discretization that keeps the structure of the model. We derive a constrained ternary Allen--Cahn model for evaporation-induced salt precipitation from a sharp-interface formulation of the coupled mass, momentum, component, and energy balances. Evaporation and precipitation are Onsager exchanges in the sense of \citet{zendehroud2026combined}. Water in the brine and vapour in the gas are tracked separately and coupled by a stoichiometric evaporation exchange. Evaporation is therefore driven by the difference of the chemical potentials of water in the two phases. It is limited by interfacial kinetics and, when vapour diffusion is slow, by vapour transport. It also depends on the salt content through Raoult's law, which follows from the free energy. The model also resolves the triple junction on substrates and grains. We derive the energy structure of the full model and prove thermodynamic consistency for the reduced, diffusion-dominated regime.

Matched asymptotic expansions then show that the model recovers the intended sharp-interface problem. This includes the bulk equations, the interfacial jump conditions, and the Young--Neumann condition. It also includes interface velocity laws in which curvature and chemical affinity share a common kinetic prefactor. The same analysis links the Onsager coefficients to standard kinetic laws, namely linearized Hertz--Knudsen evaporation and quadratic mass-action precipitation.

For the numerical study, we develop a linearly stabilized, semi-implicit finite-volume scheme in exchange form. It preserves the phase-fraction constraint and the salt inventory to round-off. It balances water up to the exchange with a vapour reservoir. In every time step, it splits the dissipation into capillary, reactive, and diffusive parts, so that the discrete energy balance can be monitored. We apply the scheme to contact-angle relaxation, evaporation-driven precipitation on a substrate, and mineral growth in a pore, together with droplet-radius, mesh, time-step, and interface-thickness studies.

The computations confirm the main theoretical results. The discrete free energy decreases as the energy law predicts. In the open system, the balance closes once the energy supplied by a vapour reservoir is included. The contact angle relaxes to the Young angle from both sides. The computed interface profiles agree with the inner solution of the asymptotic analysis, and the velocity law reproduces the measured interface velocity in sign and time dependence, without fitted parameters. The salt content at which evaporation stops agrees with the Raoult--Kelvin condition predicted by the free energy at all humidities tested. This agreement persists, and the precipitated area does not change, as the interface thickness tends to zero. The evaporation rate is linear in the undersaturation of the gas and decreases when vapour diffusion is slow. In a pore between two grains, the deposits grow from the contact lines and clog the pore openings next to the grains, while the throat between the grains stays open. The computations use the reduced model and neutral wetting; these limitations are discussed in Section~\ref{sec:conclusion}.

The paper is organized as follows. Section~\ref{sec:sharpinterface} introduces the sharp-interface formulation. Section~\ref{sec:phasefield} derives the ternary phase-field model and its reduced, diffusion-dominated form. Section~\ref{subsec:reduce-energy-dissipation} establishes the energy structure. Section~\ref{sec:sharp_interface_asymptotics} presents the matched asymptotic analysis and the sharp-interface limit. Section~\ref{sec:results} presents the numerical experiments and the thermodynamic diagnostics. The finite-volume discretization, the convergence and robustness studies, and further comparisons with the asymptotic results are given in \ref{app:numerics}. Section~\ref{sec:conclusion} summarizes the results and outlines future work.

%------------------------------------------------------------------------
%------------------------------------------------------------------------
\section{Sharp-interface formulation}\label{sec:sharpinterface}
\begin{figure}[htbp]
\centering
\begin{tikzpicture}[
    font=\sffamily,
    interface/.style={line width=1.15pt, black},
    normal/.style={-{Latex[length=2.6mm,width=1.9mm]}, line width=0.9pt, black},
    phase/.style={font=\sffamily\small, align=center},
    ilabel/.style={font=\sffamily\small, fill=white, inner sep=1.2pt},
    point/.style={circle, fill=black, inner sep=1.25pt},
    box/.style={line width=0.9pt, black},
    later/.style={line width=1.1pt, densely dotted},
    evap/.style={red!80!black},
    prec/.style={green!45!black},
    move/.style={-{Latex[length=2.0mm,width=1.5mm]}, line width=0.7pt, black},
    mlabel/.style={font=\sffamily\footnotesize, inner sep=1pt}
]
 
% --------------------------------------------------
% Domain box and geometry
% --------------------------------------------------
\coordinate (BL) at (-5.1,-2.55);
\coordinate (BR) at ( 5.1,-2.55);
\coordinate (TL) at (-5.1, 2.55);
\coordinate (TR) at ( 5.1, 2.55);
 
\coordinate (P)    at (0,0.18);       % triple junction
\coordinate (LGa)  at (0.10,2.55);    % liquid-gas interface at top
\coordinate (LMa)  at (-5.1,-1.55);   % liquid-mineral interface at left boundary
\coordinate (GMa)  at ( 5.1,-1.55);   % gas-mineral interface at right boundary
 
% --------------------------------------------------
% Phase regions
% liquid = blue, gas = orange, mineral = gray
% --------------------------------------------------
\begin{scope}
\clip (BL) rectangle (TR);
 
% Liquid region
\fill[blue!25]
    (BL) -- (TL) -- (LGa)
    .. controls (-0.05,1.70) and (-0.03,0.80) .. (P)
    .. controls (-1.25,-0.25) and (-3.10,-1.05) .. (LMa)
    -- cycle;
 
% Gas region
\fill[orange!25]
    (BR) -- (TR) -- (LGa)
    .. controls (-0.05,1.70) and (-0.03,0.80) .. (P)
    .. controls (1.25,-0.25) and (3.10,-1.05) .. (GMa)
    -- cycle;
 
% Mineral region
\fill[gray!35]
    (BL) -- (BR) -- (GMa)
    .. controls (3.10,-1.05) and (1.25,-0.25) .. (P)
    .. controls (-1.25,-0.25) and (-3.10,-1.05) .. (LMa)
    -- cycle;
 
\end{scope}
 
% --------------------------------------------------
% Sharp interfaces
% --------------------------------------------------
\draw[interface]
    (LGa) .. controls (-0.05,1.70) and (-0.03,0.80) .. (P);
 
\draw[interface]
    (LMa) .. controls (-3.10,-1.05) and (-1.25,-0.25) .. (P);
 
\draw[interface]
    (P) .. controls (1.25,-0.25) and (3.10,-1.05) .. (GMa);
 
% --------------------------------------------------
% Interfaces at a later time t + Delta t (dotted).
% Evaporation moves Gamma_lg into the liquid; precipitation moves
% Gamma_lm into the liquid. The receding contact line leaves new
% gas-mineral interface between the new junction (open circle) and P.
% --------------------------------------------------
\coordinate (P2) at (-1.05,0.20);
\draw[later, evap]
    (-0.55,2.55) .. controls (-0.75,1.70) and (-1.00,0.95) .. (P2);
\draw[later, prec]
    (-5.1,-1.00) .. controls (-3.20,-0.50) and (-1.90,-0.05) .. (P2)
    .. controls (-0.60,0.30) and (-0.25,0.24) .. (P);
\node[point, fill=white, draw=black, inner sep=1.3pt] at (P2) {};
 
% motion arrows
\draw[move, evap] (0.06,2.15) -- (-0.62,2.15);
\node[mlabel, evap, anchor=east] at (-0.80,2.15) {Evaporation};
\draw[move, prec] (-3.64,-1.13) -- (-3.77,-0.66);
\node[mlabel, prec, anchor=south west] at (-4.70,-0.47) {Precipitation};
 
% Domain box
\draw[box] (BL) rectangle (TR);
 
% --------------------------------------------------
% Triple point
% --------------------------------------------------
\coordinate (Plabel) at (1.90,0.00);
\draw[-{Latex[length=2.2mm,width=1.6mm]}, line width=0.7pt, black]
    (Plabel) -- (P);
\node[point] at (P) {};
\node[font=\sffamily\small, anchor=west] at (Plabel)
{$P_{\ell gm}(t)$};
 
% --------------------------------------------------
% Phase labels
% --------------------------------------------------
\node[phase] at (-2.85,1.15) {Liquid phase\\[-0.3mm]$\Omega_\ell(t)$};
\node[phase] at (2.95,1.15) {Gas phase\\[-0.3mm]$\Omega_g(t)$};
\node[phase] at (0,-1.95) {Mineral phase\\[-0.3mm]$\Omega_m(t)$};
 
% --------------------------------------------------
% Interface labels
% --------------------------------------------------
\node[ilabel, rotate=88] at (0.05,1.55) {$\Gamma_{\ell g}(t)$};
\node[ilabel, rotate=18] at (-2.75,-0.85) {$\Gamma_{\ell m}(t)$};
\node[ilabel, rotate=-18] at (2.75,-0.85) {$\Gamma_{gm}(t)$};
 
% --------------------------------------------------
% Unit normals
% --------------------------------------------------
% n_lg: liquid -> gas
\draw[normal] (-0.04,0.80) -- (0.65,0.80)
    node[right, font=\sffamily\small] {$\bm n_{\ell g}$};
 
% n_lm: liquid -> mineral
\draw[normal] (-1.35,-0.30) -- (-1.05,-0.95)
    node[below right, font=\sffamily\small] {$\bm n_{\ell m}$};
 
% n_gm: gas -> mineral
\draw[normal] (1.35,-0.30) -- (1.05,-0.95)
    node[below left, font=\sffamily\small] {$\bm n_{gm}$};
 
% --------------------------------------------------
% Contact angles theta_1, theta_2, theta_3 at the triple junction
% --------------------------------------------------
\coordinate (TlgDir) at ($(P)+(92.77:0.9)$);
\coordinate (TlmDir) at ($(P)+(198.98:0.9)$);
\coordinate (TgmDir) at ($(P)+(341.02:0.9)$);
 
\pic[draw, black, angle radius=0.42cm, angle eccentricity=1.35,
    font=\sffamily\small, "$\theta_3$"] {angle = TlgDir--P--TlmDir};
\pic[draw, black, angle radius=0.42cm, angle eccentricity=1.18,
    font=\sffamily\small, "$\theta_2$"] {angle = TlmDir--P--TgmDir};
\pic[draw, black, angle radius=0.42cm, angle eccentricity=1.35,
    font=\sffamily\small, "$\theta_1$"] {angle = TgmDir--P--TlgDir};
 
\end{tikzpicture}
\caption{Geometric configuration of the evolving three-phase system. The liquid, gas, and mineral subdomains are denoted by $\Omega_\ell(t)$, $\Omega_g(t)$, and $\Omega_m(t)$, respectively. The corresponding interfaces $\Gamma_{\ell g}(t)$, $\Gamma_{gm}(t)$, and $\Gamma_{\ell m}(t)$ meet at the triple--junction point $P_{\ell gm}(t)$. The vectors ${\bf n}_{\ell g}$, ${\bf n}_{gm}$, and ${\bf n}_{\ell m}$ denote the chosen unit normal vectors on the interfaces, and $\theta_1$, $\theta_2$, and $\theta_3$ denote the contact angles subtended at $P_{\ell gm}(t)$ by the gas, mineral, and liquid phases, respectively, as defined in Section~\ref{subsec:triple-junction}. Dotted lines show the interfaces at a later time $t+\Delta t$: evaporation moves $\Gamma_{\ell g}$ into the liquid (red), precipitation moves $\Gamma_{\ell m}$ into the liquid (green), and the triple junction moves to the open circle.}
\label{fig:triphase_schematic}
\end{figure}
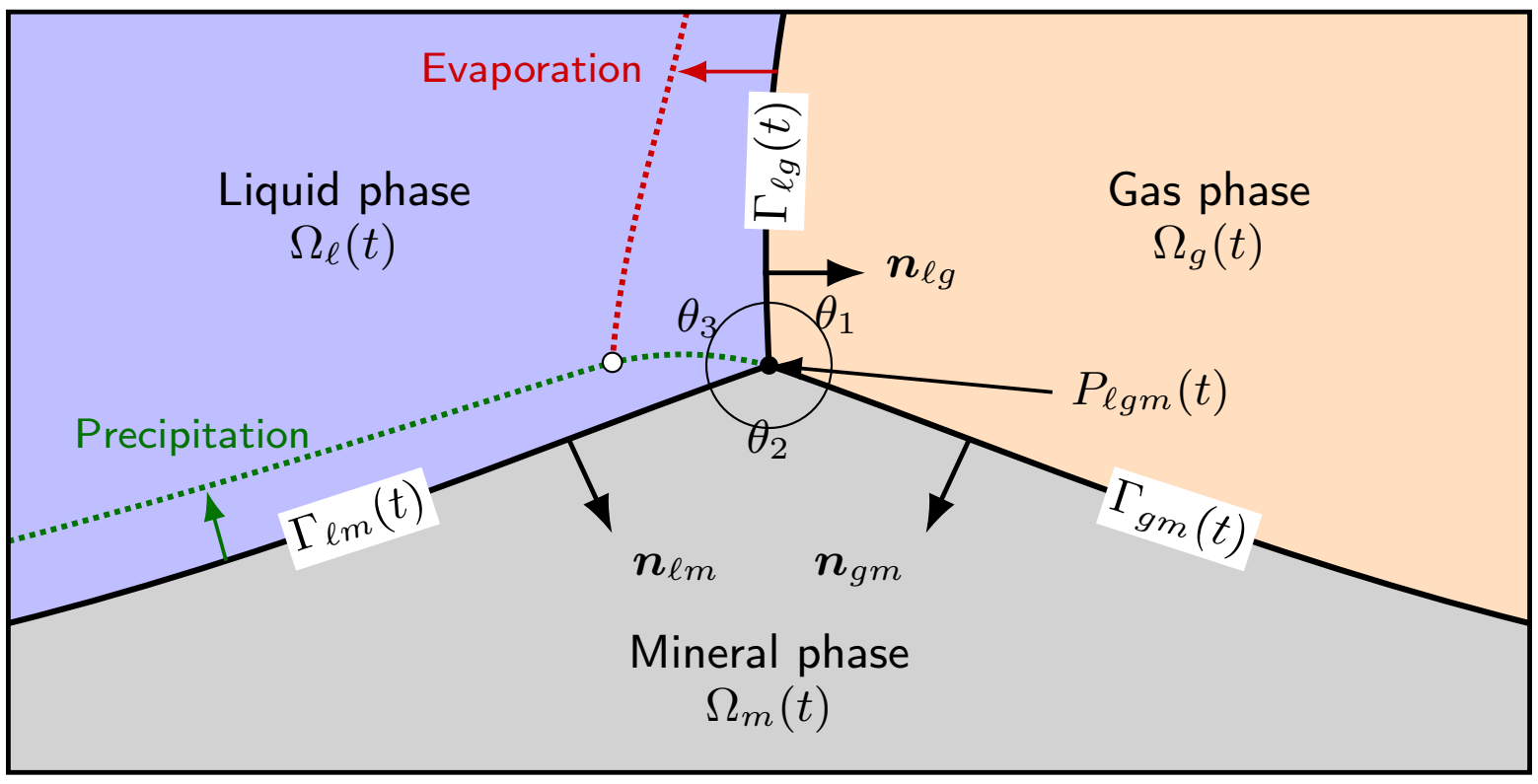

%------------------------------------------------------------------------
%------------------------------------------------------------------------
We consider an evolving three-phase liquid--gas--mineral configuration. The dynamics is described by bulk balance laws, coupled through jump conditions at the moving interfaces and a capillary condition at the triple junction \citep{herring1951surface,finn1986equilibrium,taylor1995multiphase}. We extend this framework to evaporation-induced salt precipitation by adding evaporation and precipitation kinetics at the moving interfaces. The time-dependent subdomains are denoted by
\(\Omega_\ell(t)\), \(\Omega_g(t)\), and \(\Omega_m(t)\), respectively. Their pairwise interfaces are denoted by
\(\Gamma_{\ell g}(t)\), \(\Gamma_{\ell m}(t)\), and \(\Gamma_{gm}(t)\). The unit normal vector on \(\Gamma_{ij}(t)\) is denoted by \({\bf n}_{ij}\); it points from \(\Omega_i(t)\) into \(\Omega_j(t)\), so \({\bf n}_{\ell g}\) points into the gas and \({\bf n}_{\ell m}\) into the mineral. The scalar normal velocity of the interface in this direction is denoted by \(\nu_{ij}^n\); \(\nu_{ij}^n>0\) means that phase \(i\) advances into phase \(j\). Tangential unit vectors on \(\Gamma_{ij}(t)\) are denoted by \({\bf t}_{ij,k}\), \(k=1,\ldots,d-1\). Unless stated otherwise, all interface conditions are written with respect to the indicated normal orientation. The three interfaces meet at the triple-junction point \(P_{\ell gm}(t)\) (Figure~\ref{fig:triphase_schematic}), where \(\theta_1\), \(\theta_2\), and \(\theta_3\) denote the associated contact angles, defined precisely in Section~\ref{subsec:triple-junction}.

%-----------------------------------------------------------------------
\subsection{Mass and component balances}\label{subsec:mass-species}
%-----------------------------------------------------------------------

In the liquid and gas phases, the total mass balance is given by
\begin{equation}\label{ES2-1}
    \partial_t \rho_\alpha + \nabla \cdot \left( \rho_\alpha {\bf v}_\alpha \right) = 0
    \qquad \text{in } \Omega_\alpha(t), \quad \alpha \in \{\ell, g\}.
\end{equation}
Here, \(\rho_\alpha\) and \({\bf v}_\alpha\) denote the density and velocity of phase \(\alpha\), respectively. The liquid phase contains water and dissolved salt, with mass fractions \(\chi_\ell^w\) and \(\chi_\ell^c\), while the gas phase contains vapour with mass fraction \(\chi_g^v\). Their diffusive fluxes relative to the mass-averaged velocity \({\bf v}_\alpha\) of each phase are given by Fick's law,
\begin{equation}\label{eq:diffusive-fluxes}
    {\bf j}_\ell^\beta := -D_\ell^\beta \rho_\ell \nabla \chi_\ell^\beta,
    \qquad \beta\in\{w,c\},
    \qquad
    {\bf j}_g^v := -D_g^v \rho_g \nabla \chi_g^v .
\end{equation}
Since \(\chi_\ell^w+\chi_\ell^c=1\) and the fluxes are taken relative to
the mass-averaged velocity, the two fluxes of the binary brine satisfy
\({\bf j}_\ell^w=-{\bf j}_\ell^c\); hence \(D_\ell^w=D_\ell^c\). Hence, the component balances in the bulk phases read as
\begin{align}
    \partial_t \left( \rho_\ell \chi_\ell^\beta \right)
    + \nabla \cdot \left( \rho_\ell \chi_\ell^\beta {\bf v}_\ell + {\bf j}_\ell^\beta \right)
    &= 0,
    && \text{in } \Omega_\ell(t), \quad \beta\in\{w,c\},
    \label{ES2-2}\\
    \partial_t \left( \rho_g \chi_g^v \right)
    + \nabla \cdot \left( \rho_g \chi_g^v {\bf v}_g + {\bf j}_g^v \right)
    &= 0,
    && \text{in } \Omega_g(t).
    \label{ES2-3}
\end{align}

The bulk equations are coupled via the moving interfaces. On the liquid--gas interface \(\Gamma_{\ell g}(t)\), total mass conservation gives
\begin{equation}\label{ES2-4}
    \left( \rho_\ell {\bf v}_\ell - \rho_g {\bf v}_g \right) \cdot {\bf n}_{\ell g} = \left( \rho_\ell - \rho_g \right) \nu_{\ell g}^{n}
    \qquad \text{on } \Gamma_{\ell g}(t).
\end{equation}
The dissolved salt is assumed to remain in the liquid phase across \(\Gamma_{\ell g}(t)\). Hence
\begin{equation}\label{ES2-5}
    \left( \rho_\ell \chi_\ell^c {\bf v}_\ell + {\bf j}_\ell^c \right) \cdot {\bf n}_{\ell g} = \rho_\ell \chi_\ell^c \nu_{\ell g}^n
    \qquad \text{on } \Gamma_{\ell g}(t).
\end{equation}
For the water/vapour component, conservation across the liquid--gas interface yields
\begin{equation}\label{ES2-6}
    \left[
    \left( \rho_\ell \chi_\ell^w {\bf v}_\ell + {\bf j}_\ell^w \right)
    -
    \left( \rho_g \chi_g^v {\bf v}_g + {\bf j}_g^v \right)
    \right]\cdot {\bf n}_{\ell g}
    = \left( \rho_\ell \chi_\ell^w - \rho_g \chi_g^v \right) \nu_{\ell g}^{n}
    \qquad \text{on } \Gamma_{\ell g}(t).
\end{equation}
This condition describes the exchange of water mass between liquid and gas through evaporation or condensation.

At the liquid--mineral interface \(\Gamma_{\ell m}(t)\), the constant mineral density is denoted by \(\rho_m^*\). The total mass balance reads
\begin{equation}\label{ES2-7}
    \rho_\ell {\bf v}_\ell \cdot {\bf n}_{\ell m}
    = \left( \rho_\ell - \rho_m^* \right) \nu^n_{\ell m}
    \qquad \text{on } \Gamma_{\ell m}(t).
\end{equation}
The water component does not contribute to the mineral phase and therefore satisfies
\begin{equation}\label{ES2-7b}
    \left( \rho_\ell \chi_\ell^w {\bf v}_\ell + {\bf j}_\ell^w \right) \cdot {\bf n}_{\ell m}
    = \rho_\ell \chi_\ell^w \nu_{\ell m}^n
    \qquad \text{on } \Gamma_{\ell m}(t).
\end{equation}
The dissolved salt balance is coupled to mineral formation or dissolution according to
\begin{equation}\label{ES2-8}
   \left( \rho_\ell \chi_\ell^c {\bf v}_\ell + {\bf j}_\ell^c \right) \cdot {\bf n}_{\ell m}
   = \left( \rho_\ell \chi_\ell^c - \rho_m^* \right) \nu^n_{\ell m}
   \qquad \text{on } \Gamma_{\ell m}(t).
\end{equation}
Thus, motion of \(\Gamma_{\ell m}(t)\) represents conversion between dissolved salt in the liquid and solid mineral mass.

At the gas--mineral interface \(\Gamma_{gm}(t)\), the total mass balance is written as
\begin{equation}\label{ES2-9}
    \rho_g {\bf v}_g \cdot {\bf n}_{gm}
    = \left( \rho_g - \rho_m^* \right) \nu_{gm}^{n}
    \qquad \text{on } \Gamma_{gm}(t),
\end{equation}
and the vapour balance is
\begin{equation}\label{ES2-10}
    \left( \rho_g \chi_g^v {\bf v}_g + {\bf j}_g^v \right) \cdot {\bf n}_{gm}
    = \rho_g \chi_g^v \nu_{gm}^{n}
    \qquad \text{on } \Gamma_{gm}(t).
\end{equation}
In the present model, the reaction law specified below (see \eqref{ES2-26}) implies \(\nu_{gm}^n=0\), so that \(\Gamma_{gm}(t)\) is treated as a stationary gas--mineral boundary.

%-----------------------------------------------------------------------
\subsection{Momentum balance}\label{subsec:momentum}
%-----------------------------------------------------------------------

We next formulate the momentum balance in the fluid subdomains. Both fluids are assumed to be Newtonian, so that for \(\alpha \in \{\ell, g\}\) it reads
\begin{equation}\label{ES2-11}
    \partial_t \left( \rho_\alpha {\bf v}_\alpha \right)
    + \nabla \cdot \left( \rho_\alpha {\bf v}_\alpha \otimes {\bf v}_\alpha \right)
    = - \nabla \left( p_\alpha + \pi_\alpha \right) + \nabla \cdot \mathcal{T}_\alpha + \rho_\alpha {\bf g}.
\end{equation}
Here \(p_\alpha\) is the mechanical pressure, \(\pi_\alpha\) is the chemical pressure of the mixture in phase \(\alpha\), \({\bf g}\) is the gravitational acceleration, and
\begin{equation}\label{eq:viscous-stress}
    \mathcal{T}_\alpha
    := \mu_\alpha \left( \nabla {\bf v}_\alpha + \nabla {\bf v}_\alpha^T \right)
    + \xi_\alpha \left( \nabla \cdot {\bf v}_\alpha \right) {\bf I},
\end{equation}
where \(\mu^{\mathrm{vis}}_\alpha\) and \(\xi_\alpha\) denote the shear and bulk viscosity coefficients. The mineral phase is assumed to be rigid and immobile, so that
\begin{equation}\label{ES2-12}
    {\bf v}_m = {\bf 0}
    \qquad \text{in } \Omega_m(t).
\end{equation}

At the liquid--gas interface, the normal stress balance includes capillarity and the momentum transfer due to interfacial mass exchange. We impose
\begin{equation}\label{ES2-13}
    \left( - \left[ \left( p_\ell + \pi_\ell \right) - \left( p_g + \pi_g \right) \right] {\bf I}
    + \left( \mathcal{T}_\ell - \mathcal{T}_g \right) \right) \cdot {\bf n}_{\ell g}
    = \dot{m} \left( {\bf v}_\ell - {\bf v}_g \right)
    - \sigma_{\ell g} \kappa_{\ell g} {\bf n}_{\ell g}
    \qquad \text{on } \Gamma_{\ell g}(t).
\end{equation}
Here \(\sigma_{\ell g}\) is the liquid--gas surface tension coefficient, \(\kappa_{\ell g}\) is the mean curvature of \(\Gamma_{\ell g}(t)\), and \(\dot m\) denotes the liquid--gas interfacial mass flux. Consistently with \eqref{ES2-4}, it is defined by
\begin{equation}\label{eq:mdot-lg}
    \dot m
    := \rho_\ell \left( {\bf v}_\ell \cdot {\bf n}_{\ell g} - \nu_{\ell g}^n\right)
     = \rho_g \left( {\bf v}_g \cdot {\bf n}_{\ell g} - \nu_{\ell g}^n\right).
\end{equation}
Since \({\bf n}_{\ell g}\) points into the gas, \(\dot m>0\) corresponds to evaporation and \(\dot m<0\) to condensation. The chemical pressure \(\pi_\alpha\) is determined by the bulk chemical free energy of phase \(\alpha\); its explicit form, \(\pi_\alpha=-\partial_{\varphi_\alpha}f_{ch}\), follows from the phase-field free energy and is given in Section~\ref{subsec:diff-momentum}. Since \(\pi_\ell\) depends on the salt mass fraction, \(\nabla\pi_\ell\neq\mathbf 0\) in general, and \(\pi_\ell\neq\pi_g\) on \(\Gamma_{\ell g}(t)\), so the chemical pressure enters both the bulk momentum balance and the normal stress balance. For incompressible phases, \(p_\alpha\) acts as a Lagrange multiplier and can absorb \(\pi_\alpha\) in \eqref{ES2-11}; the two pressures must nevertheless be distinguished in the energy balance below. The coefficient \(\sigma_{\ell g}\) is the surface tension of the interfacial energy.

The tangential velocity is continuous along \(\Gamma_{\ell g}(t)\), namely
\begin{equation}\label{ES2-14}
    {\bf v}_\ell \cdot {\bf t}_{\ell g,i}
    = {\bf v}_g \cdot {\bf t}_{\ell g,i}
    \qquad \text{on } \Gamma_{\ell g}(t), \quad i=1,\ldots,d-1.
\end{equation}
On the fluid--mineral interfaces, the tangential no-slip conditions are
\begin{equation}\label{ES2-15}
    {\bf v}_\ell \cdot {\bf t}_{\ell m,i} = 0
    \qquad \text{on } \Gamma_{\ell m}(t), \quad i=1,\ldots,d-1,
\end{equation}
and
\begin{equation}\label{ES2-16}
    {\bf v}_g \cdot {\bf t}_{gm,i} = 0
    \qquad \text{on } \Gamma_{gm}(t), \quad i=1,\ldots,d-1.
\end{equation}
These conditions express that the mineral is an immobile solid.

%-----------------------------------------------------------------------
\subsection{Energy balance}\label{subsec:energy}
%-----------------------------------------------------------------------

We now state the thermal energy balances. In the liquid and gas phases, the internal energy balance is written as
\begin{equation}\label{ES2-17}
    \partial_t (\rho_\alpha u_\alpha)
    + \nabla \cdot \left( \rho_\alpha h_\alpha {\bf v}_\alpha \right)
    = \nabla \cdot \left( \kappa_\alpha \nabla T_\alpha \right)
    + {\bf v}_\alpha \cdot \nabla p_\alpha
    + \mathcal{T}_\alpha : \nabla {\bf v}_\alpha
    \qquad \text{in } \Omega_\alpha(t), \quad \alpha \in \{\ell, g\},
\end{equation}
where \(u_\alpha\) and \(h_\alpha\) denote the specific internal energy and specific enthalpy, respectively. Here \(p_\alpha\) is the mechanical pressure only: the work of the chemical pressure \(\pi_\alpha\) is exchanged with the chemical free energy rather than with the internal energy, consistently with the phase-field energy balance \eqref{eq:pf_energy}. Accordingly,
\begin{equation}\label{eq:enthalpy}
    h_\alpha := u_\alpha + \frac{p_\alpha}{\rho_\alpha}.
\end{equation}
The thermal conductivity of phase \(\alpha\) is denoted by \(\kappa_\alpha\). In the mineral phase, the temperature satisfies the heat equation
\begin{equation}\label{ES2-18}
    \partial_t \left( \rho_m^* c_{p,m} T_m \right)
    = \nabla \cdot \left( \kappa_m \nabla T_m \right)
    \qquad \text{in } \Omega_m(t),
\end{equation}
where \(c_{p,m}\) and \(\kappa_m\) are the heat capacity and thermal conductivity of the mineral phase.

At the liquid--gas interface, local thermal equilibrium is imposed by
\begin{equation}\label{ES2-19}
    T_\ell = T_g
    \qquad \text{on } \Gamma_{\ell g}(t).
\end{equation}
The jump in conductive heat flux balances the latent heat associated with phase change:
\begin{equation}\label{ES2-20}
    \left( \kappa_g \nabla T_g - \kappa_\ell \nabla T_\ell \right) \cdot {\bf n}_{\ell g}
    = \dot{m} \mathcal{L}
    \qquad \text{on } \Gamma_{\ell g}(t),
\end{equation}
where
\begin{equation}\label{eq:latent-heat}
    \mathcal{L} := h_g - h_\ell
\end{equation}
is the latent heat associated with the liquid--gas transition.

At the fluid--mineral interfaces, we impose temperature continuity,
\begin{equation}\label{ES2-21}
    T_m = T_\alpha
    \qquad \text{on } \Gamma_{\alpha m}(t), \quad \alpha \in \{\ell, g\}.
\end{equation}
Conservation of energy across the moving liquid--mineral interface gives
\begin{equation}\label{ES2-22}
    \left( \rho_\ell u_\ell {\bf v}_\ell - \kappa_\ell \nabla T_\ell + \kappa_m \nabla T_m \right) \cdot {\bf n}_{\ell m}
    = \left( \rho_\ell u_\ell - \rho_m^* c_{p,m} T_m \right) \nu^n_{\ell m}
    \qquad \text{on } \Gamma_{\ell m}(t).
\end{equation}
At the gas--mineral interface, where the present reaction law gives \(\nu_{gm}^n=0\), the heat flux is continuous:
\begin{equation}\label{ES2-23}
    \kappa_m \nabla T_m \cdot {\bf n}_{gm}
    = \kappa_g \nabla T_g \cdot {\bf n}_{gm}
    \qquad \text{on } \Gamma_{gm}(t).
\end{equation}

%-----------------------------------------------------------------------
\subsection{Interfacial reaction laws}\label{subsec:reaction-laws}
%-----------------------------------------------------------------------

The interface velocities are closed by kinetic relations for liquid--gas phase change and liquid--mineral precipitation or dissolution. Both laws are two-way: they describe evaporation and condensation, as well as precipitation and dissolution, depending on the sign of the departure from equilibrium. For evaporation we use linear law with respect to the relative undersaturation. This is the linearized Hertz--Knudsen relation \citep{Hertz1882,Knudsen1915,PersadWard2016}, which is accurate close to saturation.

For precipitation we use the quadratic law of \citet{Knabner1995} and \citet{redeker2016upscaling}, which is the standard choice in dissolution--precipitation models for porous media. It follows from the law of mass action for a salt that dissociates into two ions, such as NaCl. In the dilute limit and without activity corrections, each ion concentration is proportional to \(\chi_\ell^c\). The ion activity product is then proportional to \((\chi_\ell^c)^2\), and the saturation ratio is \(\mathrm{SR}=(\chi_\ell^c/\chi_{eq}^c)^2\). The rate law \(r\propto\mathrm{SR}-1\) of transition-state theory \citep{Lasaga1998} is therefore quadratic in the dissolved-salt fraction. A law linear in \(\chi_\ell^c/\chi_{eq}^c-1\) agrees with it to leading order at equilibrium but has half its slope there.

The analysis below uses only the sign structure \eqref{eq:kinetic_sign}, which holds for both forms. The thermodynamically consistent formulation of Section~\ref{subsec:tc_affinities} reproduces either form exactly through a state-dependent Onsager coefficient. 

On \(\Gamma_{\ell g}(t)\), we prescribe
\begin{equation}\label{ES2-24}
    \frac{\rho_\ell + \rho_g}{2}
    \left( \nu_{\ell g}^n - {\bf v}_g \cdot {\bf n}_{\ell g} \right)
    = f(\chi_g^v),
    \qquad
    f(\chi_g^v) = R_{\ell g}
    \left( \frac{\chi_g^v}{\chi_{sat}^v} - 1 \right)
    \qquad \text{on } \Gamma_{\ell g}(t),
\end{equation}
where \(R_{\ell g} \ge 0\) is a kinetic coefficient and \(\chi_{sat}^v\) denotes the saturated vapour mass fraction. Since \({\bf n}_{\ell g}\) points into the gas, an undersaturated gas (\(f<0\)) makes the interface recede into the liquid relative to the gas, i.e.\ the liquid evaporates, and a supersaturated gas makes it condense. 

On the liquid--mineral interface,
\begin{equation}\label{ES2-25}
    \frac{\rho_\ell + \rho_m^*}{2} \nu_{\ell m}^n
    = - r(\chi_\ell^c),
    \qquad
    r(\chi_\ell^c) = R_{\ell m}
    \left( \left(\frac{\chi_\ell^c}{\chi_{eq}^c}\right)^{2} - 1 \right)
    \qquad \text{on } \Gamma_{\ell m}(t),
\end{equation}
where \(R_{\ell m} \ge 0\) is the liquid--mineral reaction coefficient and \(\chi_{eq}^c\) is the equilibrium dissolved-salt mass fraction. A supersaturated brine (\(r>0\)) gives \(\nu_{\ell m}^n<0\): the mineral grows into the liquid. Activity coefficients and the dependence of \(\chi_{sat}^v\) on the salt content are neglected in these laws. The phase-field model of Section~\ref{sec:phasefield} contains this dependence at leading order, through the chemical potential of water in the brine (Section~\ref{subsec:tc_affinities}). Dissolution (\(\chi_\ell^c<\chi_{eq}^c\)) is bounded by \(|r|\le R_{\ell m}\), whereas precipitation grows quadratically with supersaturation. Both laws satisfy
\begin{equation}\label{eq:kinetic_sign}
    (\chi - \chi_{sat}^v)\, f(\chi) \ge 0,
    \qquad
    (\chi - \chi_{eq}^c)\, r(\chi) \ge 0,
\end{equation}
with equality at equilibrium.

Finally, no reaction is prescribed at the gas--mineral interface, so
\begin{equation}\label{ES2-26}
    \nu_{gm}^n = 0
    \qquad \text{on } \Gamma_{gm}(t),
\end{equation}
that is, \(\Gamma_{gm}(t)\) is stationary in the normal direction.

%-----------------------------------------------------------------------
\subsection{Triple-junction condition}\label{subsec:triple-junction}
%-----------------------------------------------------------------------

At the triple-junction point $P_{\ell gm}(t)$, the three interfaces $\Gamma_{\ell g}(t)$, $\Gamma_{\ell m}(t)$, and $\Gamma_{gm}(t)$ meet and divide a neighbourhood of $P_{\ell gm}(t)$ into three angular sectors, one per bulk phase. We denote by $\theta_1$, $\theta_2$, and $\theta_3$ the angles subtended at $P_{\ell gm}(t)$ by the gas, mineral, and liquid phases, respectively. Thus $\theta_1$ is the angle between $\Gamma_{\ell g}(t)$ and $\Gamma_{gm}(t)$, $\theta_2$ the angle between $\Gamma_{\ell m}(t)$ and $\Gamma_{gm}(t)$, and $\theta_3$ the angle between $\Gamma_{\ell g}(t)$ and $\Gamma_{\ell m}(t)$ (Figure~\ref{fig:triphase_schematic}).

The equilibrium of three interfaces meeting at a point is governed by the Young--Herring capillary force balance \citep{herring1951surface,taylor1995multiphase}. At equilibrium, it yields the Young--Neumann angle condition
\begin{equation}\label{ES2-27}
\frac{\sin\theta_1}{\sigma_{\ell m}}
=
\frac{\sin\theta_2}{\sigma_{\ell g}}
=
\frac{\sin\theta_3}{\sigma_{gm}},
\end{equation}
where $\sigma_{\ell g}$, $\sigma_{\ell m}$, and $\sigma_{gm}$ denote the pairwise surface tension coefficients associated with the liquid--gas, liquid--mineral, and gas--mineral interfaces, respectively. For a rigid mineral, only the component of this balance along the solid surface applies, which is Young's relation (Remark~\ref{rem:young_rigid}).

To close the sharp-interface model, the remaining constitutive relations must be specified, following the standard continuum treatment of multiphase and porous-media systems \citep{bear1972dynamics,hassanizadeh1990mechanics,helmig1997multiphase}. Equations of state for the phase densities \(\rho_\alpha\) and constitutive relations for the internal energy \(u_\alpha\) and enthalpy \(h_\alpha\) complete the balance laws of Sections~\ref{subsec:mass-species}--\ref{subsec:energy}. The diffusivities \(D_\ell^w\), \(D_\ell^c\), \(D_g^v\), the viscosities \(\mu^{\mathrm{vis}}_\alpha\), \(\xi_\alpha\), the thermal conductivities \(\kappa_\ell\), \(\kappa_g\), \(\kappa_m\), the surface tensions \(\sigma_{\ell g}\), \(\sigma_{\ell m}\), \(\sigma_{gm}\) \citep{deGennes2004capillarity}, and the kinetic coefficients \(R_{\ell g}\), \(R_{\ell m}\) are prescribed as material parameters. The saturation and equilibrium fractions \(\chi_{sat}^v\) and \(\chi_{eq}^c\) may, if needed, be taken as temperature-dependent. For water and NaCl brines, these relations are available from standard property formulations \citep{wagner2002iapws,driesner2007h2o_part1,driesner2007h2o_part2}.

%-----------------------------------------------------------------------
%-----------------------------------------------------------------------
\section{Ternary phase-field formulation}\label{sec:phasefield}
%-----------------------------------------------------------------------
%-----------------------------------------------------------------------
We now introduce the diffuse-interface counterpart of the sharp-interface model of Section~\ref{sec:sharpinterface}. Three phase fields represent the liquid, gas, and mineral phases, and the sharp interfaces are replaced by diffuse layers of thickness \(\mathcal{O}(\lambda)\). Here, $\lambda>0$ denotes the diffuse-interface thickness. The system is posed on a fixed domain \(\Omega\). No moving interface is tracked, and topological changes and triple-junction motion need no special treatment. For diffuse-interface models of multiphase flow, wetting, and multicomponent phase separation, see \citet{yue2004diffuse} and the references therein. For the phase changes, we adopt the Onsager exchange structure of \citet{zendehroud2026combined}: every change of phase composition is a pairwise exchange between two phases, driven by a difference of chemical potentials derived from a single free energy. Evaporation and precipitation are therefore not prescribed as sources but follow from the free energy, localized at the diffuse interfaces. Unlike \citet{zendehroud2026combined}, we distinguish water in the brine from vapour in the gas, and we include substrates and moving contact lines; the resulting differences in the modelling choices are summarized in Remark~\ref{rem:modelling_choices}.

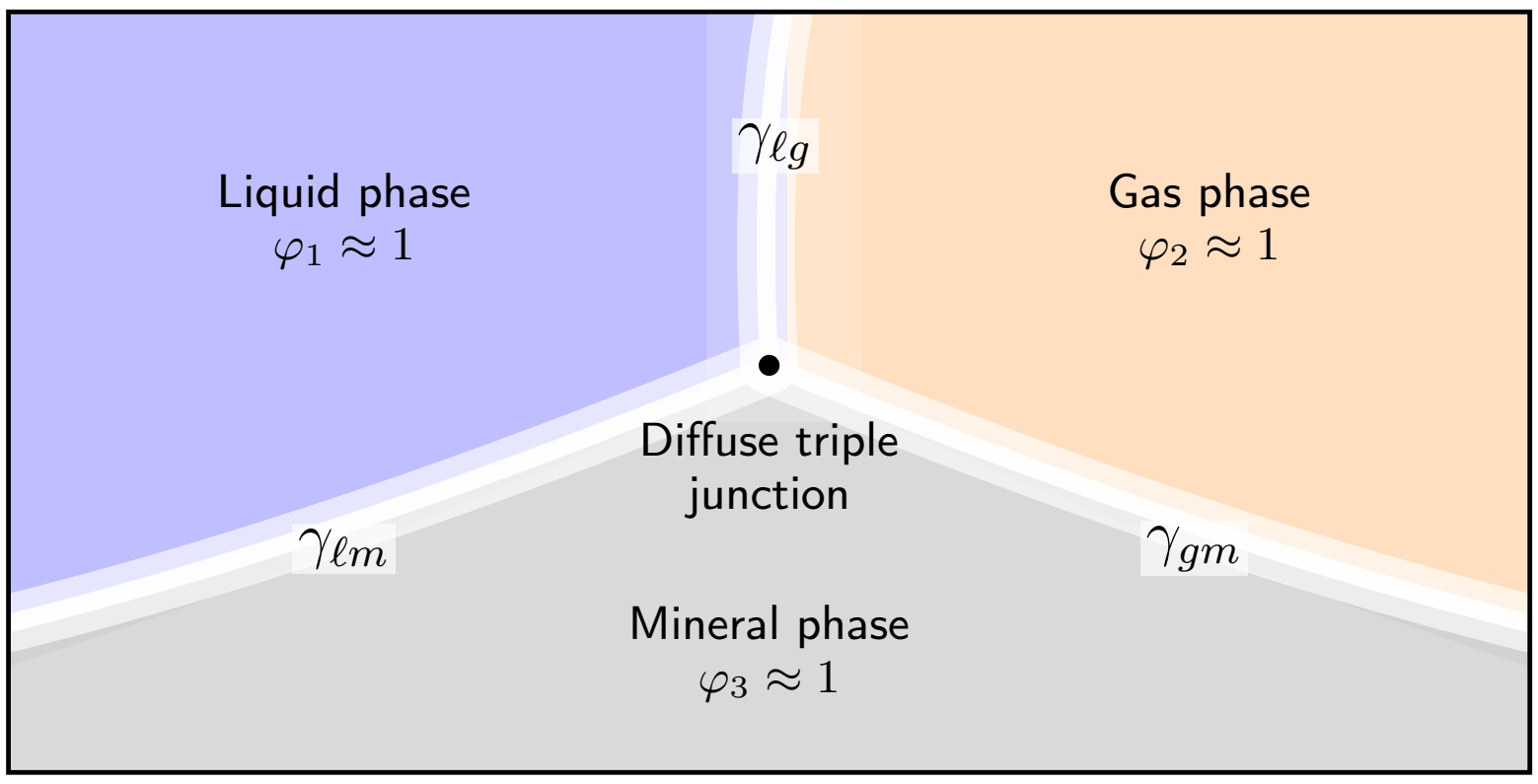
\begin{figure}[htbp]
\centering
\begin{tikzpicture}[
    font=\sffamily,
    phase/.style={font=\sffamily\small, align=center},
    smallphase/.style={font=\sffamily\small, align=center},
    ilabel/.style={font=\sffamily\large, fill=white, fill opacity=0.65, text opacity=1, inner sep=1pt},
    frame/.style={line width=0.9pt, black},
    diffuse/.style={line width=11pt, white, opacity=0.62, line cap=round},
    diffusecore/.style={line width=3.5pt, white, opacity=0.95, line cap=round},
]

% --------------------------------------------------
% Domain and key points
% --------------------------------------------------
\coordinate (A) at (-5.1,-2.55);
\coordinate (B) at (5.1,2.55);
\coordinate (P) at (0,0.18);       % diffuse triple-junction center
\coordinate (Top) at (0.10,2.55);
\coordinate (Left) at (-5.1,-1.55);
\coordinate (Right) at (5.1,-1.55);

% --------------------------------------------------
% Clip everything inside the rectangular computational box
% --------------------------------------------------
\begin{scope}
\clip (A) rectangle (B);

% Background phase regions, with straight lower boundary of the box
\fill[blue!25] (A) rectangle (0.12,2.55);
\fill[orange!25] (0.12,-2.55) rectangle (B);
\fill[gray!35]
    (-5.1,-2.55) -- (5.1,-2.55) -- (5.1,-1.55)
    .. controls (3.10,-1.05) and (1.25,-0.25) .. (P)
    .. controls (-1.25,-0.25) and (-3.10,-1.05) .. (-5.1,-1.55)
    -- cycle;

% Slight overlays to smooth the colored regions near interfaces
\fill[white,opacity=0.18]
    (-0.42,2.55) rectangle (0.62,-0.20);
\fill[white,opacity=0.18]
    (-5.1,-1.84) .. controls (-3.15,-1.20) and (-1.15,-0.45) .. (P)
    .. controls (1.15,-0.45) and (3.15,-1.20) .. (5.1,-1.84)
    -- (5.1,-2.55) -- (-5.1,-2.55) -- cycle;

% Diffuse interface bands: broad translucent white plus narrow bright core
\draw[diffuse] (Top) .. controls (-0.05,1.70) and (-0.03,0.80) .. (P);
\draw[diffusecore] (Top) .. controls (-0.05,1.70) and (-0.03,0.80) .. (P);

\draw[diffuse] (-5.1,-1.55) .. controls (-3.05,-1.04) and (-1.18,-0.30) .. (P);
\draw[diffusecore] (-5.1,-1.55) .. controls (-3.05,-1.04) and (-1.18,-0.30) .. (P);

\draw[diffuse] (P) .. controls (1.18,-0.30) and (3.05,-1.04) .. (5.1,-1.55);
\draw[diffusecore] (P) .. controls (1.18,-0.30) and (3.05,-1.04) .. (5.1,-1.55);

\end{scope}

% --------------------------------------------------
% Bounding box
% --------------------------------------------------
\draw[frame] (A) rectangle (B);

% --------------------------------------------------
% Phase labels
% --------------------------------------------------
\node[phase] at (-2.85,1.15) {Liquid phase\\[-0.3mm]$\varphi_1\approx 1$};
\node[phase] at (2.95,1.15) {Gas phase\\[-0.3mm]$\varphi_2\approx 1$};
\node[phase] at (0,-1.75) {Mineral phase\\[-0.3mm]$\varphi_3\approx 1$};

% Diffuse triple junction marker and label
\fill[black] (P) circle (2.0pt);
\node[phase, font=\sffamily\small, anchor=north] at ($(P)+(0,-0.25)$)
    {Diffuse triple\\[-0.3mm] junction};

% Interface-indicator labels
\node[ilabel] at (0.04,1.65) {$\gamma_{\ell g}$};
\node[ilabel] at (-2.85,-1.05) {$\gamma_{\ell m}$};
\node[ilabel] at (2.85,-1.05) {$\gamma_{gm}$};

\end{tikzpicture}
\label{fig:phase-field}
\caption{Schematic representation of the ternary phase-field formulation for the liquid--gas--mineral system. The three phases are described by the order parameters \( \varphi_1 \), \( \varphi_2 \), and \( \varphi_3 \), with \( \varphi_1 \approx 1 \), \( \varphi_2 \approx 1 \), and \( \varphi_3 \approx 1 \) in the liquid, gas, and mineral regions, respectively. In contrast to the sharp-interface description, the interfaces are replaced by diffuse transition layers of thickness \( \mathcal{O}(\lambda) \), indicated by the shaded bands separating the bulk phases. The quantities \( \gamma_{\ell g} \), \( \gamma_{\ell m} \), and \( \gamma_{gm} \) denote localization functions associated with the liquid--gas, liquid--mineral, and gas--mineral diffuse interfaces, respectively, and the three diffuse interfaces meet in a diffuse triple-junction region.}
\end{figure}

%-----------------------------------------------------------------------
\subsection{Order parameters and interfacial localization} \label{subsec:param_interface}
%-----------------------------------------------------------------------

Let \( \varPhi = (\varphi_1, \varphi_2, \varphi_3)^\top \) denote the vector of order parameters, where $\varphi_1$, $\varphi_2$, and $\varphi_3$ represent the liquid, gas, and mineral phases, respectively. The order parameters satisfy
\begin{equation}
    \varphi_1 + \varphi_2 + \varphi_3 = 1,
    \qquad 0 \leq \varphi_i \leq 1, \quad i=1,2,3.
    \label{eq:pf_constraint}
\end{equation}
Thus, $\varphi_i \simeq 1$ identifies the region occupied by phase $i$, while diffuse interfaces correspond to smooth transitions between two or more phase fields.

The ternary phase separation is driven by the triple-well potential \citep{boyer2006cahn}
\begin{equation}
    W(\varPhi)
    =
    \sum_{k=1}^{3} c_k \varphi_k^2 (1 - \varphi_k)^2,
    \qquad c_k >0.
    \label{eq:triple_well}
\end{equation}
The analysis below is written for arbitrary $c_k$, with $\delta_{ij}:=c_i+c_j$. Its pairwise reduction (Lemma~\ref{lem:pairwise_reduction}) is exact only for equal well depths, $c_1=c_2=c_3=c$. Otherwise the third phase is forced on every binary edge (Remark~\ref{rem:tc_contamination}). To localize the interfacial reaction terms near the diffuse interfaces, we introduce the indicator functions
\begin{equation}
    \gamma_{ij}(t,{\bf x})
    =
    \lambda \sqrt{\delta_{ij}}\,\varphi_i(t,{\bf x}) \varphi_j(t,{\bf x}),
    \qquad i,j \in \{1,2,3\},\quad i \neq j.
    \label{eq:gamma_indicator}
\end{equation}
The constants $\delta_{ij} > 0$ set the strength of the localization. The prefactor $\lambda\sqrt{\delta_{ij}}=\lambda k_{ij}$ contains the steepness $k_{ij}=\sqrt{\delta_{ij}}$ of the pairwise interface profile (Lemma~\ref{lem:monotone_profile}); with this normalization the sharp-interface kinetic laws carry unit coefficients (Section~\ref{subsec:velocity_laws}). In particular, $\gamma_{12}$ is concentrated near the liquid--gas transition layer, while $\gamma_{13}$ is concentrated near the liquid--mineral transition layer.

%-----------------------------------------------------------------------
\subsection{Free energy and chemical potentials} \label{subsec:tc_energy}
%-----------------------------------------------------------------------

As in Section~\ref{sec:sharpinterface}, the liquid is a brine of water and dissolved salt, with mass fractions $\chi_\ell^w$ and $\chi^c$, $\chi_\ell^w+\chi^c=1$. The gas is a mixture of air and water vapour with vapour mass fraction $\chi^v$. The model tracks two conserved contents: the total salt content (dissolved and precipitated) and the vapour content in the gas phase,
\begin{equation}
S:=\rho_\ell\varphi_1\chi^c+\rho_m^\ast\varphi_3,
\qquad
V:=\rho_g\varphi_2\chi^v .
\label{eq:tc_conserved}
\end{equation}
The liquid water content $\rho_\ell\varphi_1\chi_\ell^w$ is not an independent variable; it follows from the liquid volume and composition. Water passes from the liquid to the vapour by the evaporation exchange of Section~\ref{subsec:phase-field}, which carries the water of the converted brine into $V$.

We use $(\varPhi,S,V)$ as state variables, so that the mass fractions are derived quantities,
\begin{equation}
\chi^c=\frac{S-\rho_m^\ast\varphi_3}{\rho_\ell\tilde\varphi_1},
\qquad
\chi^v=\frac{V}{\rho_g\tilde\varphi_2},
\qquad
\tilde\varphi_i=\varphi_i^++\varepsilon_\ell\quad(i=1,2),
\label{eq:tc_massfractions}
\end{equation}
where \(\varphi_i^+:=\max\{\varphi_i,0\}\) denotes the positive part and $0<\varepsilon_\ell\ll1$ regularizes the mass fractions where the carrying phase vanishes. The positive part is needed because the constrained Allen--Cahn dynamics preserve \(\sum_i\varphi_i=1\) but not the bounds \(0\le\varphi_i\le1\), so small negative values can occur in
the diffuse layers. The regularized weights are used consistently in the energy and in all its derivatives. Accordingly, the conserved contents are $S=\rho_\ell\tilde\varphi_1\chi^c+\rho_m^\ast\varphi_3$ and $V=\rho_g\tilde\varphi_2\chi^v$, which reduce to \eqref{eq:tc_conserved} as $\varepsilon_\ell\to0$.

As in \citet{zendehroud2026combined}, the isothermal free energy is the sum of the interfacial (Ginzburg--Landau) energy and a chemical free energy of the two mixtures,
\begin{equation}
E_{GL}+E_{ch}
=
\int_\Omega\bigl(f_{GL}+f_{ch}\bigr)\,dx,
\qquad
f_{GL}:=\omega\lambda^{-1}W(\varPhi)+\frac12\omega\lambda\sum_{i=1}^3|\nabla\varphi_i|^2,
\label{eq:tc_free_energy}
\end{equation}
where $\omega>0$ is the capillary coefficient. The chemical free-energy density is
\begin{equation}
f_{ch}(\varPhi,S,V)
=
\rho_\ell\tilde\varphi_1\,\psi_c(\chi^c)
+
\rho_g\tilde\varphi_2\,\psi_v(\chi^v)
+
\sum_{i=1}^3\rho_i e_i\varphi_i,
\qquad
(\rho_1,\rho_2,\rho_3)=(\rho_\ell,\rho_g,\rho_m^\ast).
\label{eq:tc_chem_energy}
\end{equation}
Here $\psi_c$ and $\psi_v$ are strictly convex specific free energies of the brine, as a function of its salt fraction, and of the gas, as a function of its vapour fraction. The $e_i$ are constant reference energies of the pure phases.

The two mixture contributions to the chemical free energy are given by $\tilde\varphi_1\psi_c(X/(\rho_\ell\tilde\varphi_1))$, where $X=S-\rho_m^\ast\varphi_3$, and $\tilde\varphi_2\psi_v(V/(\rho_g\tilde\varphi_2))$. These contributions are convex with respect to the corresponding phase fractions and conserved contents, namely $(\varphi_1,X)$ and $(\varphi_2,V)$, respectively. In the limit of a vanishing phase fraction, the chemical free energy remains finite provided that the associated content decreases at an appropriate rate. Consequently, the formulation energetically penalizes physically inadmissible states in which dissolved salt persists in the absence of liquid or vapour persists in the absence of gas.

The chemical potentials of the conserved contents are
\begin{equation}
\mu_S:=\frac{\partial f_{ch}}{\partial S} \bigg|_{\varPhi,V} =\psi_c'(\chi^c),
\qquad
\mu_V:=\frac{\partial f_{ch}}{\partial V} \bigg|_{\varPhi,S} =\psi_v'(\chi^v).
\label{eq:tc_mu_species}
\end{equation}

They are the exchange potentials salt-versus-water in the brine and vapour-versus-air in the gas. The phase potentials are the variational derivatives of the free-energy densities at fixed conserved contents,
\begin{equation}
\mu_i:=\frac{\delta (f_{GL} + f_{ch})}{\delta\varphi_i}\bigg|_{S,V}
=
\omega\lambda^{-1}\partial_{\varphi_i}W(\varPhi)
-\omega\lambda\Delta\varphi_i
+\partial_{\varphi_i}f_{ch},
\qquad i=1,2,3.
\label{eq:tc_mu_phase}
\end{equation}

Writing $\omega_\alpha(\chi):=\psi_\alpha(\chi)-\chi\psi_\alpha'(\chi)$, $\alpha\in\{c,v\}$, a direct computation using \eqref{eq:tc_massfractions}--\eqref{eq:tc_chem_energy} gives
\begin{equation}
\partial_{\varphi_1}f_{ch}=\rho_\ell\bigl(\omega_c(\chi^c)+e_1\bigr),
\qquad
\partial_{\varphi_2}f_{ch}=\rho_g\bigl(\omega_v(\chi^v)+e_2\bigr),
\qquad
\partial_{\varphi_3}f_{ch}=\rho_m^\ast\bigl(e_3-\mu_S\bigr).
\label{eq:tc_dg}
\end{equation}
Through the regularization, $\omega_c$ and $\omega_v$ in \eqref{eq:tc_dg} carry the factor $\partial\tilde\varphi_i/\partial\varphi_i=\mathbb 1[\varphi_i>0]$, which equals 1 wherever the carrying phase is present. By the Gibbs--Duhem relation of a binary mixture, $\omega_c$ is the chemical potential of water in the brine and $\omega_v$ that of air in the gas, both per unit mass. 

%-----------------------------------------------------------------------
\subsection{Phase-field equations} \label{subsec:phase-field}
%-----------------------------------------------------------------------

Constrained Allen--Cahn formulations \citep{allen1979microscopic,kim1999phase} are an alternative to Cahn--Hilliard-type models. Their dynamics are second order and non-conserved, and they extend to three or more coupled phase fields without additional chemical-potential equations. We extend this class of models to evaporation-induced precipitation and preserve the Gibbs-simplex constraint. In the exchange structure introduced above, each change of phase composition is driven by the difference of the potentials \eqref{eq:tc_mu_phase} of the two phases involved. For $i=1,2,3$, the phase-field equations are
\begin{equation}
\rho(\varPhi)\left( \partial_t \varphi_i + {\bf v} \cdot \nabla \varphi_i \right)
=
-\sum_{j\neq i}H_{ij}\,d_{ij}
\qquad \text{in } \Omega_T := \Omega \times (0, T) ,
\label{eq:pf_phase_equations}
\end{equation}
driven by the pairwise differences
\begin{equation}
d_{ij}:=\mu_i-\mu_j-s_{ij}\,\mu_V,
\qquad
s_{12}=-s_{21}=\rho_\ell,
\qquad
s_{13}=s_{31}=s_{23}=s_{32}=0 .
\label{eq:pf_pair_differences}
\end{equation}
The stoichiometric coefficient $s_{12}$ expresses the water released when a unit volume of liquid is converted into gas. The brine has the fixed density $\rho_\ell$, and its salt remains in the liquid: the dissolved salt $S-\rho_m^\ast\varphi_3$ is unchanged by this exchange. The liquid mass removed, $\rho_\ell$ per unit volume, is therefore entirely water, and it enters the vapour content (see \eqref{eq:pf_water_vapor_mass}). This agrees with the sharp-interface balances \eqref{ES2-5}--\eqref{ES2-6}. For $\mathbf v=\mathbf 0$ and $\mathbf j_\ell^w=-\mathbf j_\ell^c$, \eqref{ES2-5} and \eqref{ES2-6} give the vapour flux $(\rho_\ell-\rho_g\chi_g^v)\nu_{\ell g}^n$ into the gas. The term $\rho_g\chi_g^v\nu_{\ell g}^n$ is the vapour already present in the swept gas volume, which $V$ carries automatically. Accordingly, $d_{12}$ is the energy released per unit volume of liquid converted into gas at fixed salt, including the vapour produced. The other pairs exchange no vapour. Since $d_{ji}=-d_{ij}$, each pair is a reaction with its own affinity, as in the Onsager treatment of coupled chemical reactions \citep{zendehroud2026combined}. The exchange coefficients are symmetric and nonnegative and describe an immobile crystal,
\begin{equation}
\begin{aligned}
H_{12}=H_{21}=\frac{1}{2\tau\lambda}+\frac{K_{12}}{\lambda^2},
\quad
H_{13}=H_{31}=\frac{K_{13}}{\lambda^2},
\quad
H_{23}=H_{32}=0, \\
K_{12}=|\gamma_{12}|\,\ell_e,
\quad
K_{13}=|\gamma_{13}|\,\ell_c .
\end{aligned}
\label{eq:pf_exchange_coeffs}
\end{equation}
The indicator functions $\gamma_{ij}$ defined in \eqref{eq:gamma_indicator} confine evaporation and precipitation to the liquid--gas ($\gamma_{12}$) and liquid--mineral ($\gamma_{13}$) transition layers, respectively. The constants $\delta_{ij}>0$ are fixed by the pairwise interface profiles which are given in Section~\ref{sec:sharp_interface_asymptotics}. The quantities $\ell_e,\ell_c\ge0$ are Onsager coefficients for evaporation and precipitation (Section~\ref{subsec:tc_affinities}). In \eqref{eq:pf_phase_equations}, ${\bf v}$ denotes the mixture velocity of the liquid and gas, whose momentum balance is given in Section~\ref{subsec:diff-momentum}, and $\tau>0$ is the relaxation time of the phase evolution. The mixture density in \eqref{eq:pf_phase_equations} is interpolated by
\begin{equation}
    \rho(\varPhi)
    =
    \varphi_1 \rho_\ell + \varphi_2 \rho_g + \varphi_3 \rho_m^*,
    \label{eq:rho_pf}
\end{equation}
where $\rho_\ell$, $\rho_g$, and $\rho_m^*$ are the liquid, gas, and mineral densities, respectively.

The exchange coefficients $(H_{ij})$ encode two physical choices. The first is the \emph{capillary driving force} between liquid and gas. The pre-factor $1/(2\tau\lambda)$ of $H_{12}$ relaxes the liquid--gas interface towards smaller interfacial energy and produces the curvature-driven motion of the liquid. Without chemistry and reactions ($f_{ch}\equiv0$, $K_{ij}\equiv0$), the mineral is stationary, and the phase field $\varphi_1$ obeys the binary Allen--Cahn equation
\begin{equation}
\rho(\varPhi)\left(\partial_t\varphi_1+{\bf v}\cdot\nabla\varphi_1\right)
=
-\frac{1}{2\tau\lambda}(\mu_1-\mu_2),
\qquad
\varphi_2=1-\varphi_1-\varphi_3 ,
\label{eq:pf_capillary_ac}
\end{equation}
in the region not occupied by the mineral. The pre-factor $1/(2\tau\lambda)$ in \eqref{eq:pf_capillary_ac} gives the same pairwise interface kinetics as the projected ternary Allen--Cahn operator $-(\tau\lambda)^{-1}P\mu$ on a binary edge (Lemma~\ref{lem:pairwise_reduction}). The second choice is an \emph{immobile crystal}. The mineral has no capillary mobility ($H_{23}=0$ and no capillary part in $H_{13}$). It changes only by precipitation and dissolution, through the interfacial reaction term $K_{13}/\lambda^2$, localized within the liquid--mineral transition layer, with no direct volume exchange with the gas phase. This is the structure of \citet{zendehroud2026combined}, whose crystal carries no flux ($J_c=0$) and exchanges only with the liquid, with the Cahn--Hilliard fluxes of the fluids switched off. 

\paragraph{\bf Relation to prescribed reaction sources}
Let $\eta$ denote the capillary driving force, obtained by projecting the interfacial contribution in \eqref{eq:tc_mu_phase} onto the constraint-preserving subspace of the Gibbs simplex. Its explicit expression is given in \eqref{eq:eta_definition} of Section~\ref{subsec:energy-functional}. Let further
\begin{equation}
\mathcal A_{ij}:=\partial_{\varphi_i}f_{ch}-\partial_{\varphi_j}f_{ch}-s_{ij}\,\mu_V
\label{eq:tc_pair_affinity}
\end{equation}
be the chemical affinity of the pair $(i,j)$. Splitting $d_{ij}=(\eta_i-\eta_j)+\mathcal A_{ij}$, \eqref{eq:pf_phase_equations} reads
\begin{equation}
\rho(\varPhi)\left(\partial_t\varphi_i+{\bf v}\cdot\nabla\varphi_i\right)
=
-\sum_{j\neq i}H^{\rm cap}_{ij}(\eta_i-\eta_j)
+\frac{\widehat q_i}{\lambda^{2}}
-\sum_{j\neq i}H^{\rm cap}_{ij}\mathcal A_{ij}
-\frac{1}{\lambda^{2}}\sum_{j\neq i}K_{ij}\,(\eta_i-\eta_j),
\label{eq:tc_expanded}
\end{equation}
where $\widehat q_i:=-\sum_{j\neq i}K_{ij}\,\mathcal A_{ij}$, $H^{\rm cap}_{12}=1/(2\tau\lambda)$ and $H^{\rm cap}_{13}=H^{\rm cap}_{23}=0$. The first two terms on the right hand side of \eqref{eq:tc_expanded} have the form of a constrained Allen--Cahn equation with localized reaction sources $\widehat q_i$, which satisfy $\sum_i\widehat q_i=0$ and reproduce the kinetic laws \eqref{ES2-24}--\eqref{ES2-25} at leading order (Section~\ref{subsec:tc_affinities}). The last two terms on the right-hand side of \eqref{eq:tc_expanded} are required for thermodynamic consistency (Remark~\ref{rem:no_reaction_potential}). The third term is a chemical contribution to the capillary driving force. The fourth is a capillary correction to the interfacial reaction kinetics, i.e.\ the Gibbs--Thomson/Kelvin effect. It vanishes for a planar interface at equilibrium and is proportional to the curvature of a curved interface.

The phase-field variables are constrained by the Gibbs simplex
\(
\mathcal G
:=
\left\{
\varPhi\in\mathbb{R}^3:
\varphi_1+\varphi_2+\varphi_3=1
\right\}.
\)

Since only the antisymmetric differences $d_{ij}$ appear in \eqref{eq:pf_phase_equations} and the coefficients $H_{ij}$ are symmetric, the resulting contributions cancel when summed over all phases. Consequently, the phase-fraction constraint defining the Gibbs simplex $\mathcal G$ is automatically preserved, without requiring an explicit Lagrange multiplier.

\begin{proposition}[Invariance of the Gibbs simplex]
\label{prop:constraint_preservation}
Assume that the initial data satisfy
\(
    \varphi_1({\bf x},0)+\varphi_2({\bf x},0)+\varphi_3({\bf x},0)=1
\)
for ${\bf x}\in\Omega$, that $H_{ij}=H_{ji}$, and that ${\bf v}\cdot{\bf n}=0$ on $\partial\Omega_T$. Then every smooth solution of \eqref{eq:pf_phase_equations} satisfies
\(
    \varphi_1({\bf x},t)+\varphi_2({\bf x},t)+\varphi_3({\bf x},t)=1, ~\text{for all } ({\bf x}, t) \in \Omega_T.
\)
\end{proposition}

\begin{proof}
Summing \eqref{eq:pf_phase_equations} over \(i=1,2,3\) gives
\[
\rho(\varPhi)\left(\partial_t+{\bf v}\cdot\nabla\right)
\left(\sum_{i=1}^3\varphi_i\right)
=
-\sum_{i\neq j}H_{ij}\,d_{ij}=0,
\]
since each unordered pair contributes $H_{ij}(d_{ij}+d_{ji})=0$. Hence $\sum_i\varphi_i$ is constant along the characteristics of the flow field ${\bf v}$, which do not leave $\Omega$, and equals its initial value $1$.
\end{proof}

%-----------------------------------------------------------------------
\subsection{Affinities and Onsager coefficients}
\label{subsec:tc_affinities}
%-----------------------------------------------------------------------

The reaction sources in \eqref{eq:tc_expanded} are $\widehat q_2=K_{12}\mathcal A_e$ and $\widehat q_3=K_{13}\mathcal A_c$, and $\widehat q_1=-\widehat q_2-\widehat q_3$. They are driven by the affinities \eqref{eq:tc_pair_affinity} for evaporation (liquid$\to$gas, with the vapour it produces) and precipitation (liquid$\to$mineral),
\[
\mathcal A_e:=\mathcal A_{12}=\partial_{\varphi_1}f_{ch}-\partial_{\varphi_2}f_{ch}-\rho_\ell\,\mu_V,
\qquad
\mathcal A_c:=\mathcal A_{13}=\partial_{\varphi_1}f_{ch}-\partial_{\varphi_3}f_{ch}.
\]
Take quadratic specific free energies centred at the equilibrium states of \eqref{ES2-24}--\eqref{ES2-25},
\[
\psi_c(\chi)=\frac{a_c}{2}\bigl(\chi-\chi^c_{eq}\bigr)^2,
\qquad
\psi_v(\chi)=\frac{a_v}{2}\bigl(\chi-\chi^v_{sat}\bigr)^2,
\qquad a_c,a_v>0 .
\]
The constants $a_c,a_v$ are thermodynamic factors; for an ideal mixture, $a\chi_{eq}\approx RT/\mathcal M$ with $\mathcal M$ the molar mass. The reference energies are fixed by $e_2=0$, $e_1=-\omega_c(\chi^c_{\mathrm{ref}})$ and $\rho_m^\ast e_3=\rho_\ell e_1$. Then $\mathcal A_e$ vanishes at $(\chi^v,\chi^c)=(\chi^v_{sat},\chi^c_{\mathrm{ref}})$ and $\mathcal A_c$ at $\chi^c=\chi^c_{eq}$. With $\omega_c=-\tfrac{a_c}{2}\bigl((\chi^c)^2-(\chi^c_{eq})^2\bigr)$, $\omega_v=-\tfrac{a_v}{2}\bigl((\chi^v)^2-(\chi^v_{sat})^2\bigr)$ and $\mu_V=a_v(\chi^v-\chi^v_{sat})$, \eqref{eq:tc_dg} gives
\begin{equation}
\mathcal A_c
=
Q_c(\chi^c)\Bigl(\frac{\chi^c}{\chi^c_{eq}}-1\Bigr),
\qquad
\mathcal A_e
=
Q_e(\chi^c,\chi^v)\Bigl(1-\frac{\chi^v}{\chi^v_{sat}}\Bigr)+\rho_\ell\bigl(\omega_c(\chi^c)-\omega_c(\chi^c_{\mathrm{ref}})\bigr),
\label{eq:tc_affinities}
\end{equation}
with
\[
Q_c=a_c\chi^c_{eq}\Bigl[\rho_m^\ast-\frac{\rho_\ell}{2}\bigl(\chi^c+\chi^c_{eq}\bigr)\Bigr],
\qquad
Q_e=a_v\chi^v_{sat}\Bigl[\rho_\ell-\frac{\rho_g}{2}\bigl(\chi^v+\chi^v_{sat}\bigr)\Bigr].
\]
The signs of both prefactors have a direct physical meaning. $Q_c>0$ whenever the salt density of the solid exceeds that of the brine, $\rho_m^\ast>\rho_\ell(\chi^c+\chi^c_{eq})/2$. $Q_e>0$ always, since the liquid density exceeds the vapour density of the gas, $\rho_\ell>\rho_g(\chi^v+\chi^v_{sat})/2$. The precipitation affinity has no cross term: precipitation exchanges no vapour. For the parameters of Table~\ref{tab:common_numerical_parameters}, $\rho_m^\ast=1.8>\rho_\ell(1+\chi^c_{eq})/2=0.825$, so $Q_c>0$ for every $\chi^c\in[0,1]$. 

\paragraph{\bf Recovery of \eqref{ES2-24}--\eqref{ES2-25}}
With the \emph{pointwise} calibration
\begin{equation}
\ell_e=\frac{R_{\ell g}}{Q_e},
\qquad
\ell_c=\frac{R_{\ell m}}{Q_c}\Bigl(\frac{\chi^c}{\chi^c_{eq}}+1\Bigr),
\label{eq:tc_pointwise}
\end{equation}
and for $\varphi_i\in[0,1]$,
\begin{equation}
\widehat q_3=\gamma_{13}\,r(\chi^c),
\qquad
\widehat q_2=-\gamma_{12}\,f(\chi^v)+\gamma_{12}\,\ell_e\,\rho_\ell\bigl(\omega_c(\chi^c)-\omega_c(\chi^c_{\mathrm{ref}})\bigr).
\label{eq:tc_recovery}
\end{equation}
Precipitation reproduces \eqref{ES2-25} exactly. For the quadratic law, $r=R_{\ell m}(\chi^c/\chi^c_{eq}-1)(\chi^c/\chi^c_{eq}+1)$: the affinity supplies the first factor, and the positive second factor is absorbed into the state-dependent, nonnegative coefficient $\ell_c$ (Theorem~\ref{thm:tc_reduced}).

Evaporation reproduces \eqref{ES2-24} up to the chemical term. The direction of phase change is fixed by the affinity: mineral grows from supersaturated liquid, and the gas fraction grows when $\chi^v<\chi^v_{sat}$ for the reference brine. The \emph{sharp-interface} calibration, which reproduces $R_{\ell g},R_{\ell m}$ exactly in the limit $\lambda\to0$, is given in Section~\ref{subsec:velocity_laws}. Any bounded $\ell\ge0$ preserves the energy structure. In the computations, $Q_c$ and $Q_e$ are therefore evaluated with the mass fractions clipped to $[0,1]$ and bounded below by $10^{-8}$. The clipping is active only in cells without the carrying phase, where the coefficients vanish.

\paragraph{\bf Salt-dependent saturation}
The chemical term in \eqref{eq:tc_affinities} is the diffuse-interface form of Raoult's law. Setting $\mathcal A_e=0$ gives the vapour fraction in equilibrium with a brine of salt fraction $\chi^c$,
\[
\chi^v_{\mathrm{eq}}(\chi^c)=\chi^v_{sat}\Bigl[1+\frac{\rho_\ell}{Q_e}\bigl(\omega_c(\chi^c)-\omega_c(\chi^c_{\mathrm{ref}})\bigr)\Bigr].
\]
Since $\omega_c$ decreases with $\chi^c$, dissolved salt lowers the equilibrium vapour content, and evaporation slows as the brine concentrates. This dependence, which \eqref{ES2-24} neglects, follows here from the free energy rather than being prescribed. In particular, evaporation stops at a finite, concentrated solution droplet if the gas is humid enough, as in \citet{zendehroud2026combined}.

\paragraph{\bf Role of the thermodynamic factors}
The constants $a_c,a_v$ control the departures of \eqref{eq:tc_expanded} from a model with prescribed sources. At fixed kinetic coefficients $R$, the chemical tilt and the chemical term scale with $a$, whereas $\ell\propto1/a$, so the Kelvin correction scales with $1/a$. No choice of $a$ removes all of them simultaneously; this is the precise sense in which a model with prescribed sources $-\gamma_{12}f$, $\gamma_{13}r$ is not thermodynamically consistent.

The tilt acts in the uniform capillary channel and is therefore also active at the vertices of the simplex, where it shifts the bulk phase values by $\mathcal O\bigl(\lambda|\mathcal A|/(\omega c)\bigr)$. If this offset is significant at the chosen $\lambda$, the linear weights $\varphi_i$ in \eqref{eq:tc_chem_energy} and \eqref{eq:tc_conserved} can be replaced by interpolation functions with vanishing derivatives at the vertices \citep{folch2005quantitative}. The chemical force then vanishes in the bulk and, on each edge, is proportional to $\varphi_i\varphi_j$, so the localization $\gamma_{ij}$ follows from the energy instead of being imposed.

\begin{remark}[Modelling choices relative to \citet{zendehroud2026combined}]
\label{rem:modelling_choices}
Three constitutive choices differ from theirs, and a fourth is shared. First, the Allen--Cahn form treats evaporation and precipitation directly as non-conserved phase changes. Interfaces then also move by curvature, so droplet volumes change by capillarity as well as by reaction. A Cahn--Hilliard flux, as in their model, or a Rubinstein--Sternberg multiplier on the capillary channel removes this within the same energy structure. The multiplier is used here for the contact-angle benchmark (\ref{subsec:constraint_reaction}). Second, the quadratic $\psi_c$ makes the affinities linear in the departure from equilibrium, so the kinetic laws are recovered in closed form. Unlike a logarithmic mixing energy, however, it does not bound $\chi^c$. This bound comes instead from the salt-availability condition and from an chemical coupling strong enough to stop evaporation before the brine leaves its admissible range. Third, their model has no vapour field, and evaporation is driven by the interfacial energies. Here, water in the brine and vapour in the gas are connected by the stoichiometric exchange \eqref{eq:pf_pair_differences}. Evaporation is therefore driven by the difference of the chemical potentials of water in the two phases, and vapour transport can limit it. Finally, as in their model, the crystal changes only by exchange with the liquid. Here this is also required for the vapour stoichiometry to be consistent (Section~\ref{subsec:phase-field}).
\end{remark}

%-----------------------------------------------------------------------
\subsection{Diffuse mass and component balances} \label{subsec:diff-mass-species}
%-----------------------------------------------------------------------

The phase-field equations are coupled to mixture mass and component balances posed on the fixed domain $\Omega$. The total mixture mass balance is
\begin{equation}
    \partial_t \rho + \nabla \cdot (\rho{\bf v}) = 0
    \qquad \text{in } \Omega_T ,
    \label{eq:pf_total_mass}
\end{equation}
where $\rho=\rho(\varPhi)$ is the mixture density \eqref{eq:rho_pf} and ${\bf v}$ is the mixture velocity introduced in Section~\ref{subsec:phase-field}.

For the salt/mineral component, the conserved quantity consists of dissolved salt in the liquid phase and precipitated mineral mass. Its balance law is
\begin{equation}
    \partial_t\left(\varphi_1\rho_\ell\chi_\ell^c + \varphi_3\rho_m^*\right)
    +
    \nabla\cdot
    \left[
    \left(\varphi_1\rho_\ell\chi_\ell^c + \varphi_3\rho_m^*\right){\bf v}
    \right]
    =
    \nabla\cdot
    \left(
    D_\ell^c\rho_\ell\varphi_1\nabla\chi_\ell^c
    \right)
    \qquad \text{in } \Omega_T .
    \label{eq:pf_salt_mass}
\end{equation}
This equation expresses conservation of the total salt content, allowing for exchange between dissolved salt and the mineral phase through the evolution of $\varphi_3$.

The vapour is carried by the gas. It is produced by evaporation, i.e.\ by the liquid-to-gas exchange of \eqref{eq:pf_phase_equations}, whose volumetric rate is
\[
\Xi_{\ell g}:=\frac{H_{12}\,d_{12}}{\rho}.
\]
Each unit volume of converted liquid releases the water $\rho_\ell$ into the gas, since the salt stays in the brine of fixed density (Section~\ref{subsec:phase-field}). The vapour balance is therefore
\begin{equation}
    \partial_t\left(\varphi_2\rho_g\chi^v\right)
    +
    \nabla\cdot\left(\varphi_2\rho_g\chi^v{\bf v}\right)
    =
    \nabla\cdot\left(D_g^v\rho_g\varphi_2\nabla\chi^v\right)
    +\rho_\ell\,\Xi_{\ell g}
    \qquad \text{in } \Omega_T .
    \label{eq:pf_water_vapor_mass}
\end{equation}
Vapour diffuses only where gas is present. The water of the brine is $\rho_\ell\varphi_1-(S-\rho_m^\ast\varphi_3)$. It moves with the liquid, and its diffusive flux in the binary brine is the negative of the salt flux, so no separate liquid-water diffusivity enters.

The total water content $\rho_\ell\varphi_1-(S-\rho_m^\ast\varphi_3)+V$ is therefore conserved by evaporation, condensation, and transport. It is not conserved at the liquid--mineral interface. A unit volume of liquid converted into mineral removes the mass $\rho_\ell$ from the liquid but $\rho_m^\ast$ of salt from the brine, so the liquid water changes by $(\rho_m^\ast-\rho_\ell)$. In the sharp-interface model this difference is balanced by a liquid flow \eqref{ES2-7}, which the static reduced model does not resolve.

In the sharp-interface limit, \eqref{eq:pf_salt_mass} and \eqref{eq:pf_water_vapor_mass} are designed to recover the liquid--gas and liquid--mineral jump conditions for salt, water, and vapour.

With the mobilities
\begin{equation}
M_S:=\frac{D_\ell^c\rho_\ell\varphi_1}{\psi_c''(\chi^c)},
\qquad
M_V:=\frac{D_g^v\rho_g\varphi_2}{\psi_v''(\chi^v)},
\label{eq:tc_species_mob}
\end{equation}
one has $D_\ell^c\rho_\ell\varphi_1\nabla\chi^c=M_S\nabla\mu_S$ and $D_g^v\rho_g\varphi_2\nabla\chi^v=M_V\nabla\mu_V$. In terms of the conserved contents \eqref{eq:tc_conserved}, \eqref{eq:pf_salt_mass}--\eqref{eq:pf_water_vapor_mass} read
\begin{equation}
\partial_tS+\nabla\cdot(S{\bf v})=\nabla\cdot\bigl(M_S\nabla\mu_S\bigr),
\qquad
\partial_tV+\nabla\cdot(V{\bf v})=\nabla\cdot\bigl(M_V\nabla\mu_V\bigr)+\rho_\ell\,\Xi_{\ell g}.
\label{eq:tc_species}
\end{equation}

%-----------------------------------------------------------------------
\subsection{Momentum balance} \label{subsec:diff-momentum}
%-----------------------------------------------------------------------

The complete phase-field model contains a one-fluid momentum equation for the fluid velocity ${\bf v}$. Since the mineral phase is immobile, the fluid density is interpolated only over the liquid and gas phases,
\begin{equation}
    \rho_f = \varphi_1 \rho_\ell + \varphi_2 \rho_g.
    \label{eq:rho_f}
\end{equation}
Similarly, we define
\(
    p_f = \varphi_1 p_\ell + \varphi_2 p_g,
    \text{ and }
    \mathcal{T}_f = \varphi_1 \mathcal{T}_\ell + \varphi_2 \mathcal{T}_g.
\)
The diffuse momentum balance is
\begin{equation}
\begin{aligned}
    \partial_t(\rho_f {\bf v})
    +
    \nabla\cdot(\rho_f {\bf v} \otimes {\bf v}) =
    &
    -\nabla p_f
    +
    \nabla \cdot \mathcal{T}_f
    +
    \nabla\cdot\mathbb S_K \\
    & +
    \rho_f {\bf g}
    -
    g(\varphi_f, \lambda) {\bf v}
    +
    \frac{1}{2} \rho_f {\bf v} \, \partial_t \varphi_f
    \qquad \text{in } \Omega_T .
\end{aligned}
\label{eq:pf_momentum}
\end{equation}
The capillary and chemical forces enter through the Korteweg stress
\begin{equation}
\mathbb S_K
:=
\bigl(f_{GL}+f_{ch}-S\mu_S-V\mu_V\bigr)\mathbb I
-\omega\lambda\sum_{i=1}^3\nabla\varphi_i\otimes\nabla\varphi_i ,
\label{eq:korteweg_stress}
\end{equation}
which is determined by the free energy \eqref{eq:tc_free_energy}. Using $\nabla\cdot(\nabla\varphi_i\otimes\nabla\varphi_i)=\Delta\varphi_i\nabla\varphi_i+(\nabla\nabla\varphi_i)\nabla\varphi_i$, the chain rule for $f_{GL}$ and $f_{ch}$, and $\sum_i\nabla\varphi_i=\mathbf 0$, one finds
\begin{equation}
\nabla\cdot\mathbb S_K
=
\sum_{i=1}^3\eta_i\nabla\varphi_i-\nabla p_{ch},
\qquad
p_{ch}:=S\mu_S+V\mu_V-f_{ch},
\label{eq:korteweg_identity}
\end{equation}
with $\eta_i$ from \eqref{eq:eta_definition}. This force is the one required by the energy balance: its work cancels exactly the convective change of the free energy (Proposition~\ref{prop:formal_energy_balance}). The stress has three properties. In a pure phase $\alpha$, $\mathbb S_K=-\pi_\alpha\mathbb I$ with the chemical pressure $\pi_\alpha:=-\partial_{\varphi_\alpha}f_{ch}$, e.g.\ $\pi_\ell=-\rho_\ell(\omega_c+e_1)$ and $\pi_g=-\rho_g(\omega_v+e_2)$. It adds to the mechanical pressure. On a pairwise layer, $\nabla\varphi_j=-\nabla\varphi_i$, and the anisotropic part of $\mathbb S_K$ equals $2\omega\lambda\nabla\varphi_i\otimes\nabla\varphi_j$. It thus has the structure of the classical diffuse surface-tension term $\lambda\sigma\nabla\varphi_i\otimes\nabla\varphi_j$, but with a coefficient tied to the interfacial energy. The resulting surface tension is $\sigma_{ij}=2\omega\lambda\int(\partial_n\varphi_i)^2\,dn=\omega k_{ij}/3$, with $k_{ij}$ the profile steepness of Section~\ref{sec:sharp_interface_asymptotics}, and is therefore consistent with the surface tensions that determine the triple-junction angles. Finally, the force acts on all three pairwise layers; at the fluid--mineral layers it is balanced by the penalization below.

The damping term $g(\varphi_f, \lambda) {\bf v}$ suppresses the velocity in the mineral region and acts as a Brinkman-type penalization. It is given by
\begin{equation}
    g(\varphi_f, \lambda)
    =
    \frac{K}{\lambda} \frac{(1 - \varphi_f)n} {\varphi_f + n},
    \qquad n=10,
    \label{eq:velocity_penalty}
\end{equation}
where $\varphi_f = \varphi_1 + \varphi_2$ is the fluid fraction. This choice satisfies
\(
    g(1, \lambda) = 0,
    \text{ and }
    g(0, \lambda) = K \lambda^{-1} > 0,
\)
so the pure fluid is not penalized, whereas the velocity is strongly damped in the mineral. This penalization follows \citet[Section~2.2.2]{bringedal2020precipitation}. The remaining term $\tfrac{1}{2}\rho_f{\bf v}\,\partial_t\varphi_f$ accounts for the momentum of fluid mass that is converted to or from the immobile mineral. During precipitation, $\varphi_f$ decreases, and the consumed fluid leaves the fluid pool while still carrying the mixture velocity ${\bf v}$. The correction keeps the kinetic energy implied by the momentum equation consistent with this exchange.

%-----------------------------------------------------------------------
\subsection{Energy balance} \label{subsec:diff-energy}
%-----------------------------------------------------------------------

The diffuse energy equation combines the fluid internal energy with the thermal energy stored in the mineral phase. Let \( u_f = \varphi_1 u_\ell + \varphi_2 u_g, \) \( h_f = \varphi_1 h_\ell + \varphi_2 h_g,
\) and let the interpolated thermal conductivity be
\begin{equation}
    \kappa = \varphi_1 \kappa_\ell + \varphi_2 \kappa_g + \varphi_3 \kappa_m.
    \label{eq:k_interp}
\end{equation}
Then the energy balance reads
\begin{equation}
\begin{aligned}
    \partial_t(\rho_f u_f)
    +
    \partial_t(\varphi_3 \rho_m^* c_{p,m} T_m)
    +
    \nabla\cdot(\rho_f h_f {\bf v})
    & =
    \nabla\cdot(\kappa \nabla T)
    +
    {\bf v}\cdot\nabla p_f
    +
    \mathcal{T}_f:\nabla{\bf v}
    \\
    &\quad
    +
    \left(
    g(\varphi_f,\lambda)
    -
    \frac{1}{2}\rho_f\partial_t\varphi_f
    \right)
    {\bf v}\cdot{\bf v}
    \qquad \text{in } \Omega_T .
\end{aligned}
\label{eq:pf_energy}
\end{equation}
This equation is the diffuse-interface analogue of the sharp-interface energy balance. The heat conduction term uses the phase-dependent conductivity $\kappa$, while the remaining terms account for pressure work, viscous dissipation, and the energetic contribution associated with velocity penalization and phase evolution. The work of the Korteweg stress \eqref{eq:korteweg_stress} does not appear: it is exchanged with the free energy $E_{GL}+E_{ch}$ rather than with the internal energy. In the sharp-interface limit, this balance is designed to recover temperature continuity and the heat-flux jump conditions, including the latent-heat contribution at the liquid--gas interface.

%-----------------------------------------------------------------------
\subsection{Thermodynamic consistency}
%\subsection{Energy functional}
\label{subsec:energy-functional}
%-----------------------------------------------------------------------

Many phase-field models are constructed as energy-dissipating flows \citep{boyer2002theoretical,wise2009energy,shen2010siam,guillen2013second}. For the full ternary evaporation--precipitation model, we derive the formal energy balance. The total energy is
\begin{equation}
E(t) = \int_{\Omega} \left\{ \frac{1}{2} \rho_f |{\bf v}|^2 + f_{GL}(\varPhi,\nabla\varPhi) + f_{ch}(\varPhi,S,V) + \rho_f u_f +\varphi_3 \rho_m^\ast c_{p,m} T_m \right\}\,dx,
\label{eq:total_energy_full}
\end{equation}
with $f_{GL}$ and $f_{ch}$ from \eqref{eq:tc_free_energy}--\eqref{eq:tc_chem_energy}. We introduce the capillary driving force
\begin{equation}
\eta_i = \frac{1}{3} \omega \lambda^{-1} \sum_{j\neq i} \left( \partial_{\varphi_i} -\partial_{\varphi_j} \right) W(\varPhi) - \omega \lambda \Delta \varphi_i, \qquad i = 1,2,3.
\label{eq:eta_definition}
\end{equation}
In particular $\sum_i\eta_i=0$, and $\eta_i-\eta_j$ equals the difference of the interfacial parts of $\mu_i$ and $\mu_j$. With the material derivative $D_t:=\partial_t+{\bf v}\cdot\nabla$, the phase-field equation \eqref{eq:pf_phase_equations} reads
\begin{equation}
D_t \varphi_i = -\frac{1}{\rho}\sum_{j\neq i}H_{ij}\,d_{ij}, \qquad i=1,2,3.
\label{eq:phasefield_eta_form}
\end{equation}

\begin{proposition}[Formal energy balance]
\label{prop:formal_energy_balance}
Assume that the ternary phase-field system defined in Sections~\ref{subsec:phase-field}--\ref{subsec:diff-energy} admits a smooth solution, that the boundary conditions eliminate boundary fluxes of momentum, heat, mass, and phase fields, and that $H_{ij}=H_{ji}\ge0$ and $M_S,M_V\ge0$. Then the energy \eqref{eq:total_energy_full} formally satisfies
\begin{equation}
\frac{d}{dt}E(t)+\mathcal D(t)
=
\int_{\Omega}
\left\{
\rho_f {\bf v} \cdot \bg
+
\frac12|{\bf v}|^2\rho_m^\ast
\bigl(D_t\varphi_3+\varphi_3\nabla\cdot{\bf v}\bigr)
\right\}dx,
\label{eq:formal_energy_balance}
\end{equation}
where $D_t\varphi_3$ is given by \eqref{eq:phasefield_eta_form} and
\begin{equation}
\mathcal D
=
\int_\Omega
\Bigl[
\frac1\rho\sum_{i<j}H_{ij}\,d_{ij}^2
+M_S|\nabla\mu_S|^2
+M_V|\nabla\mu_V|^2
\Bigr]dx \;\ge\;0,
\label{eq:full_dissipation}
\end{equation}
is the dissipation by capillary relaxation, reactions, and diffusion of salt and vapour. 
\end{proposition}

\begin{proof}[Proof.]
Differentiate \eqref{eq:total_energy_full} in time and integrate over the
fixed domain \(\Omega\).

\noindent $\bullet$ \emph{Step 1 (kinetic energy).} By the product rule,
\begin{equation}
\partial_t\left(\frac12\rho_f|{\bf v}|^2\right)
=
{\bf v}\cdot\partial_t(\rho_f{\bf v})
-
\frac12|{\bf v}|^2\partial_t\rho_f .
\label{eq:app_energy_kinetic}
\end{equation}

\noindent $\bullet$ \emph{Step 2 (free energy).} By the chain rule and integration by parts for the gradient term (boundary fluxes vanish by assumption), and by \eqref{eq:tc_mu_species}--\eqref{eq:tc_mu_phase},
\begin{equation}
\frac{d}{dt}\int_\Omega\bigl(f_{GL}+f_{ch}\bigr)\,dx
=
\int_\Omega
\Bigl(\sum_{i=1}^3\mu_i\,\partial_t\varphi_i+\mu_S\,\partial_tS+\mu_V\,\partial_tV\Bigr)dx .
\label{eq:app_energy_eta_form}
\end{equation}

\noindent $\bullet$ \emph{Step 3 (phase and transport equations).} By \eqref{eq:phasefield_eta_form} and the symmetry of $H$,
\begin{equation}
\sum_{i=1}^3\mu_i\,\partial_t\varphi_i
=
-\frac1\rho\sum_{i<j}H_{ij}\,d_{ij}\,(\mu_i-\mu_j)
-{\bf v}\cdot\sum_{i=1}^3\mu_i\nabla\varphi_i ,
\label{eq:app_energy_eta_substituted}
\end{equation}
since each unordered pair contributes $H_{ij}[\mu_id_{ij}+\mu_jd_{ji}]=H_{ij}d_{ij}(\mu_i-\mu_j)$. By \eqref{eq:tc_species} and the no-flux conditions,
$\int_\Omega\mu_S\partial_tS\,dx=\int_\Omega\bigl(S\,{\bf v}\cdot\nabla\mu_S-M_S|\nabla\mu_S|^2\bigr)dx$. Likewise
$\int_\Omega\mu_V\partial_tV\,dx=\int_\Omega\bigl(V\,{\bf v}\cdot\nabla\mu_V-M_V|\nabla\mu_V|^2+\rho^{-1}s_{12}\mu_V H_{12}d_{12}\bigr)dx$, where the last term is the vapour produced by evaporation. It combines with the $(1,2)$ term of \eqref{eq:app_energy_eta_substituted} to $-\rho^{-1}H_{12}d_{12}(\mu_1-\mu_2-s_{12}\mu_V)=-\rho^{-1}H_{12}d_{12}^2$. Hence all exchanges dissipate $\rho^{-1}H_{ij}d_{ij}^2\ge0$. The convective contributions combine to
\[
-\int_\Omega{\bf v}\cdot\Bigl(\sum_i\mu_i\nabla\varphi_i-S\nabla\mu_S-V\nabla\mu_V\Bigr)dx
=
-\int_\Omega{\bf v}\cdot\bigl(\nabla\cdot\mathbb S_K\bigr)\,dx,
\]
where the chain rule $\sum_i\partial_{\varphi_i}f_{ch}\,\nabla\varphi_i+\mu_S\nabla S+\mu_V\nabla V=\nabla f_{ch}$ and the identity \eqref{eq:korteweg_identity} have been used. Hence the free energy changes by $-\mathcal D-\int_\Omega{\bf v}\cdot(\nabla\cdot\mathbb S_K)\,dx$.

\noindent $\bullet$ \emph{Step 4 (momentum, energy, and mass balances).}
The remaining part of \(dE/dt\) is
\[
\int_\Omega
\left\{
{\bf v}\cdot\partial_t(\rho_f{\bf v})
-
\frac12|{\bf v}|^2\partial_t\rho_f
+
\partial_t(\rho_fu_f)
+
\partial_t(\varphi_3\rho_m^\ast c_{p,m}T_m)
\right\}dx .
\]
Substitute the momentum equation \eqref{eq:pf_momentum} for
\(\partial_t(\rho_f{\bf v})\) and the energy equation \eqref{eq:pf_energy} for
\(\partial_t(\rho_fu_f)+\partial_t(\varphi_3\rho_m^\ast c_{p,m}T_m)\). The
convective momentum flux satisfies
\({\bf v}\cdot\nabla\cdot(\rho_f{\bf v}\otimes{\bf v})
=\nabla\cdot(\tfrac12\rho_f|{\bf v}|^2{\bf v})+\tfrac12|{\bf v}|^2\nabla\cdot(\rho_f{\bf v})\).
After integrating the divergence terms by parts (boundary fluxes vanish by
assumption), the following cancellations occur. The pressure-work terms \(\mp{\bf v}\cdot\nabla p_f\) cancel between the momentum and energy contributions. The viscous terms combine into \(\nabla\cdot(\mathcal T_f{\bf v})={\bf v}\cdot(\nabla\cdot\mathcal T_f)+\mathcal T_f:\nabla{\bf v}\), a pure boundary term. The Korteweg work \(\int_\Omega{\bf v}\cdot(\nabla\cdot\mathbb S_K)\,dx\) cancels the convective free-energy change of Step~3. The penalization terms \(g(\varphi_f,\lambda)|{\bf v}|^2\) and the exchange terms \(\tfrac12\rho_f|{\bf v}|^2\partial_t\varphi_f\) cancel pairwise. What survives is
\begin{equation}
\int_\Omega
\left\{
\rho_f{\bf v}\cdot\bg
-
\frac12|{\bf v}|^2\bigl(\partial_t\rho_f+\nabla\cdot(\rho_f{\bf v})\bigr)
\right\}dx .
\label{eq:app_energy_bulk_reduced}
\end{equation}
Using the decomposition \(\rho=\rho_f+\varphi_3\rho_m^\ast\) and the mass
balance \eqref{eq:pf_total_mass},
\(\partial_t\rho_f+\nabla\cdot(\rho_f{\bf v})
=-\rho_m^\ast\bigl(D_t\varphi_3+\varphi_3\nabla\cdot{\bf v}\bigr)\), so that \eqref{eq:app_energy_bulk_reduced} equals the right-hand side of \eqref{eq:formal_energy_balance}.

\noindent $\bullet$ \emph{Step 5 (assembly).} Summing the contributions of Steps~1--4 gives \eqref{eq:formal_energy_balance}.
\end{proof}

\begin{remark}[Why the reactions act on potential differences]
\label{rem:no_reaction_potential}
A simpler alternative would keep the capillary relaxation $-\eta_i/(\tau\lambda)$ and add prescribed localized sources, $\widehat q_2=-\gamma_{12}f(\chi^v)$ and $\widehat q_3=\gamma_{13}r(\chi^c)$, with the signs of \eqref{eq:tc_recovery}. It is then tempting to absorb these sources into an additional bulk free energy $F(\varPhi)$ satisfying $P\nabla_\varPhi F=-\tau\lambda^{-1}\widehat q$, so that the reactions would enter the driving force \eqref{eq:eta_definition} and inherit its gradient structure. Such a potential does not exist in general. At frozen $\chi^c,\chi^v$, write $\gamma_{ij}=\lambda k_{ij}\varphi_i\varphi_j$ with $k_{ij}=\sqrt{\delta_{ij}}$. In the coordinates $(\varphi_2,\varphi_3)$ on the simplex, the one-form $\widehat q\cdot d\varPhi$ then has exterior derivative proportional to
\[
k_{12}\,f(\chi^v)\,(\varphi_1+\varphi_2)
+
k_{13}\,r(\chi^c)\,(\varphi_1+\varphi_3),
\]
which vanishes identically only if both reactions are switched off; it is nonzero even when only one reaction is active. Moreover, any energy with respect to which the capillary part is a gradient flow fixes the metric to $P/(\tau\rho\lambda)$. An additional reaction mobility acting on $\delta E/\delta\varPhi$ then necessarily acts on its capillary part as well. For this reason the reactions in \eqref{eq:pf_phase_equations} act on the full potential differences $\mu_i-\mu_j$, which include both the chemical affinity and the capillary contribution. On a single pairwise edge of the simplex the obstruction disappears: there $\varphi_i(1-\varphi_i)=\tfrac16 h'(\varphi_i)$ with $h(\varphi)=3\varphi^2-2\varphi^3$, so the binary source is the derivative of a tilted double well.
\end{remark}

%-----------------------------------------------------------------------
%-----------------------------------------------------------------------
\section{A reduced diffusion-dominated model} \label{sec:reduce_diff_model}
%-----------------------------------------------------------------------
%-----------------------------------------------------------------------

Proposition~\ref{prop:formal_energy_balance} is an energy \emph{balance} rather than a dissipation law. Capillary, chemical, and reaction work are balanced exactly: the Korteweg stress \eqref{eq:korteweg_stress} returns the work of the free energy to the momentum balance, and the reactions are Onsager exchanges driven by potential differences. Two mechanisms remain outside this structure, and neither is sign-definite. The first is a density effect. Fluid mass is converted into the immobile mineral, which produces the mineral-inertia terms, and gravity does work on the fluid. The second is heat. The total energy \eqref{eq:total_energy_full} combines the isothermal free energy with the internal energy, but the dissipation is not returned to the internal energy, and the temperature does not enter the driving forces. The second law can therefore not be assessed within the present isothermal free energy. Controlling the density effect requires a mass-consistent treatment of the fluid-to-solid conversion, and controlling heat requires an entropy functional. Constructing this structure for the fully coupled system is beyond the scope of this work.

Setting \({\bf v}=\mathbf 0\) and omitting thermal transport removes both mechanisms. What remains is the ternary Allen--Cahn relaxation, the diffusive transport of salt and vapour, and the localized reaction exchange. These are precisely the ingredients that govern evaporation-driven precipitation. The resulting diffusion-dominated model has a property that the full system lacks: it is thermodynamically consistent in the strict sense, with reactions active. Its free energy is nonincreasing along every solution, and the dissipation is identified term by term (Theorem~\ref{thm:tc_reduced}).

%-----------------------------------------------------------------------
\subsection{Governing equations}
\label{subsec:reduce_equations}
%-----------------------------------------------------------------------

With ${\bf v}=\mathbf 0$ and without thermal transport, the phase-field equations \eqref{eq:pf_phase_equations} become
\begin{equation}
\rho(\varPhi)\,\partial_t\varphi_i
=
-\sum_{j\neq i}H_{ij}\,d_{ij},
\qquad i=1,2,3,
\label{eq:reduced_phase}
\end{equation}
with $d_{ij}$ from \eqref{eq:pf_pair_differences}, $\mu_i$ from \eqref{eq:tc_mu_phase}, and $H_{ij}$ from \eqref{eq:pf_exchange_coeffs}. The reaction parts of $H_{ij}$ act through the affinities of Section~\ref{subsec:tc_affinities}.

The salt and vapour contents are evolved by
\begin{align}
\partial_t \left( \varphi_1 \rho_\ell \chi^c + \varphi_3 \rho_m^\ast \right)
&=
\nabla \cdot \left( D_\ell^c \rho_\ell \varphi_1 \nabla \chi^c \right),
\label{eq:reduced_salt}\\
\partial_t \left( \varphi_2 \rho_g \chi^v \right)
&=
\nabla \cdot \left( D_g^v \rho_g \varphi_2 \nabla \chi^v \right)
+\rho_\ell\,\Xi_{\ell g},
\label{eq:reduced_vapor}
\end{align}
with $\Xi_{\ell g}=H_{12}d_{12}/\rho$, i.e.\ $\partial_tS=\nabla\cdot(M_S\nabla\mu_S)$ and $\partial_tV=\nabla\cdot(M_V\nabla\mu_V)+\rho_\ell\Xi_{\ell g}$ by \eqref{eq:tc_species}. The free energy of the reduced model \eqref{eq:reduced_phase}--\eqref{eq:reduced_vapor} is given by
\begin{equation}
E_{reduced}(t)=E_{GL}(t)+E_{ch}(t)=\int_\Omega\bigl(f_{GL}+f_{ch}\bigr)\,dx .
\label{eq:reduced_energy}
\end{equation}

%-----------------------------------------------------------------------
\subsection{Energy-dissipation law} \label{subsec:reduce-energy-dissipation}
%-----------------------------------------------------------------------

\begin{theorem}[Thermodynamic consistency of the reduced model]
\label{thm:tc_reduced}
Let $(\varPhi,S,V)$ be a smooth solution of \eqref{eq:reduced_phase}--\eqref{eq:reduced_vapor} with homogeneous Neumann conditions for $\varPhi$ and zero salt and vapour fluxes on $\partial\Omega$, with initial data on the Gibbs simplex, $\rho(\varPhi)>0$, $H_{ij}=H_{ji}\ge0$, and $M_S,M_V\ge0$. Then $\varphi_1+\varphi_2+\varphi_3=1$ for all $t>0$, and
\begin{equation}
\frac{d}{dt}E_{reduced}(t)
=
-\mathcal D(t)\le0,
\label{eq:reduced_energy_law}
\end{equation}
with $\mathcal D$ from \eqref{eq:full_dissipation}. The dissipation splits into capillary, reactive and diffusive parts,
\[
\mathcal D
=
\underbrace{\int_\Omega\frac{d_{12}^2}{2\tau\lambda\rho}\,dx}_{\mathcal D_{\rm cap}}
+
\underbrace{\int_\Omega\frac{K_{12}\,d_{12}^2+K_{13}\,d_{13}^2}{\lambda^2\rho}\,dx}_{\mathcal D_{\rm rx}}
+
\underbrace{\int_\Omega\bigl(M_S|\nabla\mu_S|^2+M_V|\nabla\mu_V|^2\bigr)dx}_{\mathcal D_{\rm diff}} .
\]
\end{theorem}

\begin{proof}
The constraint follows from Proposition~\ref{prop:constraint_preservation} with ${\bf v}=\mathbf 0$. The energy law is Steps~2 and~3 of the proof of Proposition~\ref{prop:formal_energy_balance} with ${\bf v}=\mathbf 0$, where all convective terms vanish. The splitting follows from \eqref{eq:pf_exchange_coeffs}.
\end{proof}

Three properties follow directly from the proof. First, for $K_{ij}\equiv0$ and $f_{ch}\equiv0$, \eqref{eq:reduced_phase} is the gradient flow of $E_{GL}$ with respect to $\varphi_1$ at fixed $\varphi_3$, in the weighted metric $\langle\xi,\zeta\rangle=\int_\Omega2\tau\lambda\rho\,\xi\zeta\,dx$. Second, the proof uses only $H_{ij}=H_{ji}\ge0$. The Onsager coefficients may therefore depend on the state and need not be smooth; in particular, irreversible precipitation ($\ell_c=0$ for $\chi^c<\chi^c_{eq}$) is admissible. Third, the theorem is stronger than what a model with prescribed sources provides. For the capillary relaxation with prescribed sources, $\rho\partial_t\varphi_i=-\eta_i/(\tau\lambda)+\widehat q_i/\lambda^2$ with $\widehat q_2=-\gamma_{12}f$ and $\widehat q_3=\gamma_{13}r$, one only has the budget $\dot E_{GL}=-\mathcal D_{\rm cap}+\int_\Omega\sum_i\eta_i\widehat q_i/(\rho\lambda^2)\,dx$. Its reaction work is indefinite (Remark~\ref{rem:no_reaction_potential}). Theorem~\ref{thm:tc_reduced} replaces this budget by a dissipation inequality for the complete reduced model.

The reduced model \eqref{eq:reduced_phase}--\eqref{eq:reduced_vapor} couples building blocks whose properties are well established. Without reactions, the fluids follow a binary Allen--Cahn flow around a stationary crystal. Its sharp-interface limit is mean-curvature flow of the liquid--gas interface with Young's condition on the solid. With a capillary-mobile third phase, the model would be the vector-valued Allen--Cahn system on the Gibbs simplex \citep{garcke1999multiphase}, with Young--Herring conditions at triple junctions \citep{bronsard1993three}. On a single pairwise edge with a frozen driving force, the localized source is proportional to \(\varphi_i(1-\varphi_i)\), the derivative of a smooth step. The equation then becomes a binary Allen--Cahn equation with a tilted double well, whose sharp-interface limit is a kinetic Gibbs--Thomson law. Restricted to the liquid--mineral pair and supplemented with salt transport, the model has the structure of the kinetic dissolution--precipitation phase-field models of \citet{vannoorden2011phase} and \citet{redeker2016upscaling}. Restricted to the liquid--gas pair, it reduces to the evaporation model of \citet{ghosh2025phase}. Finally, for a radially symmetric droplet with Cahn--Hilliard fluxes, the exchange structure is that of \citet{zendehroud2026combined}.

\paragraph{\bf Open system}
In the computations of Sections~\ref{subsec:test_2}--\ref{subsec:test_3}, part of the boundary, $\Gamma_{\mathrm{res}}\subset\partial\Omega$, is a vapour reservoir with $\chi^v=\chi^v_{\mathrm{amb}}$. The integration by parts in the proof then leaves a boundary term, and leads to
\[
\frac{d}{dt}E(t)
=
-\mathcal D(t)
+\mu_V(\chi^v_{\mathrm{amb}})\int_{\Gamma_{\mathrm{res}}}M_V\nabla\mu_V\cdot{\bf n}\,ds .
\]
The integral is the vapour inflow from the reservoir, and the last term is the energy it supplies. Its time integral is the boundary work $W_{\mathrm{bdry}}$ monitored in the computations (%Appendix~
\ref{subsec:diagnostics}).

\paragraph{\bf Discrete counterpart}
The scheme of \ref{subsec:temporal_dis} is linearly stabilized with explicit potentials. It evaluates the dissipation of every step exactly, as the power of the phase increments against the potentials plus the diffusive dissipation of the transport step. It does not, however, guarantee $E_h^{n+1}\le E_h^n$ a priori. The discrete energy balance is therefore monitored in the numerical experiments (\ref{subsec:diagnostics}).

%-----------------------------------------------------------------------
%-----------------------------------------------------------------------
\section{Sharp-interface asymptotics} \label{sec:sharp_interface_asymptotics}
%-----------------------------------------------------------------------
%-----------------------------------------------------------------------

We now show, formally, that the ternary phase-field model recovers the sharp-interface formulation of Section~\ref{sec:sharpinterface} as the interface thickness \(\lambda\to0\). We use matched asymptotic expansions, as developed for various diffuse-interface models \citep{caginalp1986stefan,pego1989front,chen1994spectrum,chen1996generation,karma1996quantitative,almgren1999second}, and extend them to the present reactive ternary system. Throughout, \(\lambda=\zeta L\), where \(\zeta\to0\) is the asymptotic parameter and \(L\) is a fixed reference length; stretched coordinates are scaled with \(\zeta\).

The analysis has four steps. The outer expansion identifies the pure bulk phases and recovers the bulk equations (Section~\ref{subsec:outer}). The inner expansion near each pairwise interface gives the interface profiles and the velocity laws (Section~\ref{subsec:inner}). Integration across the diffuse layers gives the jump conditions (Section~\ref{subsec:balance_laws}). Finally, the expansion near the triple junction gives the capillary condition at \(P_{\ell gm}(t)\) (Section~\ref{subsec:triple_asymptotics}). We state the principal results here; the order-by-order calculations are given in \ref{app:sharp_interface_asymptotics}.

%-----------------------------------------------------------------------
\subsection{Outer expansions and bulk equations} \label{subsec:outer}
%-----------------------------------------------------------------------

Away from the interfacial layers, we use the outer expansion
\begin{equation}
\varPhi^{\rm out}
=
\varPhi^{\rm out}_0+\zeta \varPhi^{\rm out}_1+\zeta^2\varPhi^{\rm out}_2+\cdots,
\qquad
\varPhi^{\rm out}_k
=
\bigl(\varphi^{\rm out}_{1,k},\varphi^{\rm out}_{2,k},\varphi^{\rm out}_{3,k}\bigr)^\top .
\label{eq:outer_expansion_phi}
\end{equation}
Inserting \eqref{eq:outer_expansion_phi} into the phase-field equations and collecting the leading-order terms gives
\begin{equation}
\sum_{j\neq i}
\left(\partial_{\varphi_i}-\partial_{\varphi_j}\right)
W(\varPhi^{\rm out}_0)=0,
\qquad i=1,2,3.
\label{eq:outer_leading_stationarity}
\end{equation}
The stable solutions of \eqref{eq:outer_leading_stationarity} are the pure phases
\begin{equation}
\varPhi^{\rm out}_0
\in
\left\{
(1,0,0)^\top,\,
(0,1,0)^\top,\,
(0,0,1)^\top
\right\}.
\label{eq:pure_phase_outer_states}
\end{equation}
Thus, in the sharp-interface limit the domain decomposes into the liquid, gas, and mineral regions
\(
\Omega_\ell^0(t), ~
\Omega_g^0(t),\)
\(\Omega_m^0(t),
\)
separated by the limiting interfaces
\(
\Gamma_{\ell g}^0(t), ~
\Gamma_{\ell m}^0(t), ~
\Gamma_{gm}^0(t).
\)

In each pure fluid region, the leading-order outer equations coincide with the corresponding bulk equations \eqref{ES2-1}--\eqref{ES2-3}, \eqref{ES2-11}, and \eqref{ES2-17} of the sharp-interface formulation. In particular, in the liquid region \(\Omega_\ell^0(t)\), one obtains
\begin{align}
\partial_t \rho_\ell+\nabla\cdot(\rho_\ell{\bf v}_\ell)&=0,
\label{eq:outer_liquid_mass}\\
\partial_t(\rho_\ell\chi_\ell^c)+\nabla\cdot(\rho_\ell\chi_\ell^c{\bf v}_\ell)
&=
\nabla\cdot(D_\ell^c\rho_\ell\nabla\chi_\ell^c),
\label{eq:outer_liquid_salt}\\
\partial_t(\rho_\ell{\bf v}_\ell)+\nabla\cdot(\rho_\ell{\bf v}_\ell\otimes{\bf v}_\ell)
&=
-\nabla (p_\ell+\pi_\ell)+\nabla\cdot\mathcal T_\ell+\rho_\ell\bg,
\label{eq:outer_liquid_momentum}\\
\partial_t(\rho_\ell u_\ell)+\nabla\cdot(\rho_\ell h_\ell{\bf v}_\ell)
&=
\nabla\cdot(\kappa_\ell\nabla T_\ell)
+{\bf v}_\ell\cdot\nabla p_\ell+\mathcal T_\ell:\nabla{\bf v}_\ell.
\label{eq:outer_liquid_energy}
\end{align}
The gas region \(\Omega_g^0(t)\) satisfies the analogous equations for \(\rho_g\), \({\bf v}_g\), \(p_g\), \(u_g\), \(h_g\), and the vapour mass fraction \(\chi_g^v\), namely
\begin{align}
\partial_t \rho_g+\nabla\cdot(\rho_g{\bf v}_g)&=0,
\label{eq:outer_gas_mass}\\
\partial_t(\rho_g\chi_g^v)+\nabla\cdot(\rho_g\chi_g^v{\bf v}_g)
&=
\nabla\cdot(D_g^v\rho_g\nabla\chi_g^v),
\label{eq:outer_gas_vapor}\\
\partial_t(\rho_g{\bf v}_g)+\nabla\cdot(\rho_g{\bf v}_g\otimes{\bf v}_g)
&=
-\nabla (p_g+\pi_g)+\nabla\cdot\mathcal T_g+\rho_g\bg,
\label{eq:outer_gas_momentum}\\
\partial_t(\rho_g u_g)+\nabla\cdot(\rho_g h_g{\bf v}_g)
&=
\nabla\cdot(\kappa_g\nabla T_g)
+{\bf v}_g\cdot\nabla p_g+\mathcal T_g:\nabla{\bf v}_g.
\label{eq:outer_gas_energy}
\end{align}
Here $\pi_\alpha=-\partial_{\varphi_\alpha}f_{ch}$ is the chemical pressure of the pure phase, i.e.\ the outer limit of the isotropic part of the Korteweg stress \eqref{eq:korteweg_stress}; its interfacial part vanishes outside the diffuse layers. With this identification, \eqref{eq:outer_liquid_momentum} and \eqref{eq:outer_gas_momentum} are exactly the bulk momentum balance \eqref{ES2-11}. The energy equations contain only the mechanical pressure, since the work of the Korteweg stress is exchanged with the free energy (Section~\ref{subsec:diff-energy}).

Finally, in the mineral region,
\begin{align}
{\bf v}_m&=\mathbf 0,
\label{eq:outer_mineral_velocity}\\
\partial_t(\rho_m^\ast c_{p,m}T_m)
&=
\nabla\cdot(\kappa_m\nabla T_m).
\label{eq:outer_mineral_energy}
\end{align}
Hence the outer expansion recovers the bulk part of the sharp-interface model.

%-----------------------------------------------------------------------
\subsection{Inner expansions and interfacial profiles} \label{subsec:inner}\label{subsec:velocity_laws}
%-----------------------------------------------------------------------

Near a limiting interface \(\Gamma_{ij}^0(t)\), we introduce the stretched normal coordinate
\[
z=\frac{d(x,\Gamma_{ij}^0(t))}{\zeta},
\]
where \(d(x,\Gamma_{ij}^0(t))\) is the signed distance to the interface. The inner expansion is written as
\begin{equation}
\varPhi^{\rm in}
=
\varPhi_0^{\rm in}
+\zeta \varPhi_1^{\rm in}
+\zeta^2\varPhi_2^{\rm in}
+\cdots .
\label{eq:inner_expansion_phi}
\end{equation}

The inner analysis is performed separately near each pairwise interface. Only two phases coexist within an individual diffuse layer, so the third phase vanishes at leading order, and the ternary phase-field equation reduces locally to an effective binary Allen--Cahn problem on the corresponding edge of the Gibbs simplex.

\begin{lemma}[Reduction to a pairwise interface problem]
\label{lem:pairwise_reduction}
Let \(\Gamma_{ij}^0(t)\) be a limiting pairwise interface between phases \(i\) and \(j\), let \(k\notin\{i,j\}\), and assume equal well depths, \(c_i=c_j\). In the leading-order inner expansion near \(\Gamma_{ij}^0(t)\), the inactive phase satisfies
\[
    \varphi_{k,0}^{\rm in}=0,
\]
and the constraint reduces to
\[
    \varphi_{i,0}^{\rm in}+\varphi_{j,0}^{\rm in}=1.
\]
Consequently, the projected ternary Allen--Cahn operator reduces to a binary Allen--Cahn driving force with effective pairwise coefficient
\[
    \delta_{ij}=c_i+c_j.
\]
In particular, if \(\phi=\varphi_{i,0}^{\rm in}\), then the leading-order inner profile equation is
\begin{equation}
    L^2\phi''-\tfrac12(c_i+c_j)P'(\phi)=0,
    \qquad
    P(\phi)=\phi^2(1-\phi)^2 .
    \label{eq:pairwise_profile_general}
\end{equation}
\end{lemma}

\begin{proof}
Near a pairwise interface, matching with the outer pure states gives \(\varphi_{k,0}^{\rm in}=0\) for the inactive phase. The simplex constraint then gives \(\varphi_{j,0}^{\rm in}=1-\varphi_{i,0}^{\rm in}\). On this edge,
\[
W(\varPhi)
=
c_iP(\varphi_i)+c_jP(\varphi_j)
=
(c_i+c_j)P(\varphi_i),
\]
because \(P(1-\varphi_i)=P(\varphi_i)\). Half the difference of the \(i\)- and \(j\)-equations then yields \eqref{eq:pairwise_profile_general}. The equation for the inactive phase is forced by \((P\nabla_\varPhi W)_k=-\tfrac13(c_i-c_j)P'(\varphi_i)\), which vanishes for \(c_i=c_j\); for equal well depths, \(\varphi_{k,0}^{\rm in}=0\) is therefore consistent at leading order.
\end{proof}

Thus, for the liquid--gas interface, \(\delta_{\ell g}=c_1+c_2\); for the liquid--mineral interface, \(\delta_{\ell m}=c_1+c_3\); and for the gas--mineral interface, \(\delta_{gm}=c_2+c_3\).

To proceed we rely on the following statement on the explicit solution of a basic boundary value problem.

\begin{lemma}[Monotone heteroclinic interface profile]
\label{lem:monotone_profile}
Let \(\delta_{ij}=c_i+c_j>0\). The boundary-value problem
\[
    L^2\phi''-\tfrac12\delta_{ij}P'(\phi)=0,
    \qquad
    \phi(-\infty)=1,\quad \phi(+\infty)=0,
\]
with normalization \(\phi(0)=1/2\), admits the monotone solution
\begin{equation}
    \phi(z)
    =
    \frac{1}{1+\exp(\sqrt{\delta_{ij}}\,z/L)}.
    \label{eq:monotone_profile_solution}
\end{equation}
\end{lemma}

For example, on \(\Gamma_{\ell g}^0(t)\) the leading-order profile satisfies then
\begin{equation}
\varphi_{\ell,0}^{\rm in}(z)
=
\frac{1}{1+\exp(\sqrt{\delta_{\ell g}}\,z/L)},
\qquad
\varphi_{g,0}^{\rm in}(z)
=
1-\varphi_{\ell,0}^{\rm in}(z).
\label{eq:inner_profile_lg}
\end{equation}
Analogous solutions can be found for \(\Gamma_{\ell m}^0(t)\) and \(\Gamma_{gm}^0(t)\).

At the next order, solvability of the linearized inner problem yields the normal velocity laws. Because the reaction channel of \eqref{eq:pf_phase_equations} acts on the full potential difference, the curvature and the affinity enter these laws with a common kinetic prefactor. Define
\begin{equation}
J(\beta):=\int_0^1\frac{u(1-u)}{1+\beta u(1-u)}\,du
=
\frac1\beta\left[1-\frac{4}{\sqrt{\beta(\beta+4)}}\,\operatorname{artanh}\sqrt{\frac{\beta}{\beta+4}}\right],
\qquad
\mathcal E(\beta):=\frac{1}{6J(\beta)} .
\label{eq:tc_enhancement}
\end{equation}
The function $\mathcal E$ is increasing, with $\mathcal E(0)=1$ and $\mathcal E(\beta)\sim\beta/6$ as $\beta\to\infty$. On $\Gamma^0_{ij}$, let $k_{ij}:=\sqrt{\delta_{ij}}$ denote the profile steepness of Lemma~\ref{lem:monotone_profile} in the unscaled distance $d=\zeta z$. Then $\varphi_{i,0}^{\rm in}=[1+\exp(k_{ij}d/\lambda)]^{-1}$ and $\gamma_{ij}=\lambda k_{ij}\varphi_i\varphi_j$. We denote by $\mathcal H_{ij}=\nabla\cdot{\bf n}_{ij}$ the mean curvature of $\Gamma^0_{ij}$, i.e.\ $\kappa_{ij}$ of Section~\ref{sec:sharpinterface}; it is positive for a liquid droplet surrounded by gas. Let
\[
\beta_{ij}:=2\tau k_{ij}\ell_{ij}
\]
be evaluated at the interface, with $\ell_{12}=\ell_e$, $\ell_{13}=\ell_c$ and $\ell_{23}=0$.

\begin{lemma}[Solvability condition for the liquid--gas interface]
\label{lem:lg_solvability}
Let \(\Gamma_{\ell g}^0(t)\) be the limiting liquid--gas interface, assume that the phase densities \(\rho_\ell\) and \(\rho_g\) are constant across the layer, and assume that the mineral phase is absent from the liquid--gas layer to $\mathcal O(\zeta)$. Then the first-order inner problem for the liquid--gas profile admits a bounded solution only if
\begin{equation}
    \frac{\rho_\ell+\rho_g}{2}
    \left(
    \nu_{\ell g}^{n}
    -
    {\bf v}_g\cdot\bn_{\ell g}
    \right)
    =
    -\mathcal E(\beta_{\ell g})
    \left[
    \frac{\omega}{\tau}\mathcal{H}_{\ell g}
    +
    \frac{3}{\tau k_{\ell g}}\,\mathcal A_e
    \right]
    \qquad \text{on } \Gamma_{\ell g}^0(t).
    \label{eq:lg_solvability_velocity_law}
\end{equation}
\end{lemma}

\begin{proof}
On the liquid--gas edge, half the difference of the $\varphi_1$- and $\varphi_2$-equations has mobility $(\tau\lambda)^{-1}[1+\beta_{\ell g}\varphi_1\varphi_2]$ and driving force $\eta_1+\tfrac12\mathcal A_e$, where $\mathcal A_e$ includes the vapour released by evaporation. No exchange acts on the mineral there. Dividing by the mobility, the linearized operator is self-adjoint with kernel spanned by \(\partial_z\varphi_{\ell,0}^{\rm in}\). The Fredholm solvability condition, evaluated with the weighted moment $\int\rho(\partial_z\phi)^2/(1+\beta\phi(1-\phi))\,dz$, gives \eqref{eq:lg_solvability_velocity_law}. The detailed calculation is recorded in \ref{app:sharp_interface_asymptotics}.
\end{proof}

\begin{proposition}[Interface velocity laws]
\label{prop:tc_sharp}
Under the assumptions of Lemma~\ref{lem:lg_solvability}, applied to each pairwise interface, and with $\sigma_{\ell m}=\omega k_{\ell m}/3$, the pairwise interface velocity laws are
\begin{align}
\frac{\rho_\ell+\rho_g}{2}
\left(
\nu_{\ell g}^{n}
-{\bf v}_g\cdot\bn_{\ell g}
\right)
&=
-\mathcal E(\beta_{\ell g})
\Bigl[\frac{\omega}{\tau}\mathcal{H}_{\ell g}+\frac{3}{\tau k_{\ell g}}\,\mathcal A_e\Bigr]
&&\text{on }\Gamma_{\ell g}^0(t),
\label{eq:asymptotic_velocity_lg}\\
\frac{\rho_\ell+\rho_m^\ast}{2}
\nu_{\ell m}^{n}
&=
-\ell_c\bigl[\sigma_{\ell m}\mathcal{H}_{\ell m}+\mathcal A_c\bigr]
&&\text{on }\Gamma_{\ell m}^0(t),
\label{eq:asymptotic_velocity_lm}\\
\nu_{gm}^{n}
&=0
&&\text{on }\Gamma_{gm}^0(t),
\label{eq:asymptotic_velocity_gm}
\end{align}
\end{proposition}

The diffuse-interface model thus recovers curvature-driven interface motion \citep{mantegazza2011lecture} coupled to evaporation/condensation and precipitation/dissolution. Proposition~\ref{prop:tc_sharp} has three consequences.

\emph{Calibration.} On the liquid--mineral interface, the reaction channel is the only mobility. Its law \eqref{eq:asymptotic_velocity_lm} is the $\beta\to\infty$ form of \eqref{eq:asymptotic_velocity_lg}, with $J(\beta)=1/\beta$ exactly. The pointwise calibration \eqref{eq:tc_pointwise} therefore reproduces \eqref{ES2-25} exactly in the limit: $\frac{\rho_\ell+\rho_m^\ast}{2}\nu_{\ell m}^n=-r(\chi^c_\ell)-\ell_c\sigma_{\ell m}\mathcal H_{\ell m}$.

On the liquid--gas interface, $\mathcal E(\beta)\,3/(\tau k)\to\ell$ for $\beta\gg1$, and \eqref{eq:asymptotic_velocity_lg} reduces to the pointwise rate. To recover the kinetic coefficient of \eqref{ES2-24} exactly for all $\beta$, choose $\ell_e$ from \(\mathcal E(\beta_{\ell g})\,3Q_e/(\tau k_{\ell g})=R_{\ell g}\). Since $\mathcal E\ge1$, this is solvable if and only if $R_{\ell g}\ge3Q_e/(\tau k_{\ell g})$: the reaction must be at least as fast as the kinetics produced by the chemical tilt alone. With this calibration, and up to the chemical term, the reaction part of \eqref{eq:asymptotic_velocity_lg} is $+f(\chi^v_g)$, so the liquid recedes from an undersaturated gas.

\emph{Kelvin and Gibbs--Thomson corrections.} On the liquid--gas interface the curvature coefficient is multiplied by $\mathcal E(\beta)\ge1$. On the liquid--mineral interface, curvature enters as the Gibbs--Thomson shift $\sigma_{\ell m}\mathcal H_{\ell m}$ of the precipitation affinity, so convex crystals dissolve more readily than flat ones. Curvature-driven motion of a reactive interface cannot be removed in a thermodynamically consistent model with interfacial energy. It can only be suppressed by setting the corresponding exchange coefficient to zero, which freezes the interface altogether.

\emph{Gas--mineral interface.} Since the crystal exchanges no volume with the gas ($H_{23}=0$), $\nu_{gm}^n=0$ holds exactly. This is compatible with the salt jump condition \eqref{eq:asymptotic_gm_stationary} and recovers \eqref{ES2-26}.

\begin{remark}[Third-phase contamination]
\label{rem:tc_contamination}
Because the crystal changes only through $K_{13}\propto|\varphi_1\varphi_3|$, no mineral is created on a liquid--gas layer, and the assumption of Lemma~\ref{lem:lg_solvability} holds there exactly. On a liquid--mineral layer, the capillary liquid--gas channel can create a gas fraction of order $\mathcal O(\lambda|\mathcal A_e|/\omega)$ through the chemical tilt. This contamination is assumed to be $\mathcal O(\zeta)$ in \eqref{eq:asymptotic_velocity_lm}.
\end{remark}

%-----------------------------------------------------------------------
\subsection{Recovered interfacial balance laws} \label{subsec:balance_laws}
%-----------------------------------------------------------------------

Matching the inner and outer expansions and integrating the leading-order equations across each diffuse layer yields the sharp-interface jump conditions. Since the phase-field profile converges to a one-dimensional heteroclinic connection across each interface, only the corresponding pairwise phases contribute to the limiting balance laws.

On \(\Gamma_{\ell g}^0(t)\), one obtains
\begin{equation}
\nu_{\ell g}^{n}(\rho_g-\rho_\ell)
=
(\rho_g{\bf v}_g-\rho_\ell{\bf v}_\ell)\cdot\bn_{\ell g},
\label{eq:asymptotic_lg_mass}
\end{equation}
together with
\begin{equation}
\rho_\ell\chi_\ell^c\nu_{\ell g}^{n}
=
\left(
\rho_\ell\chi_\ell^c{\bf v}_\ell
-
D_\ell^c\rho_\ell\nabla\chi_\ell^c
\right)\cdot\bn_{\ell g},
\label{eq:asymptotic_lg_salt}
\end{equation}
and
\begin{align}
(\rho_\ell\chi_\ell^w-\rho_g\chi_g^v)\nu_{\ell g}^{n}
&=
\Big[
\rho_\ell\chi_\ell^w{\bf v}_\ell
-
D_\ell^w\rho_\ell\nabla\chi_\ell^w
\nonumber\\
&\qquad
-
\bigl(
\rho_g\chi_g^v{\bf v}_g
-
D_g^v\rho_g\nabla\chi_g^v
\bigr)
\Big]\cdot\bn_{\ell g}.
\label{eq:asymptotic_lg_water_vapor}
\end{align}
Here \(\chi_\ell^w=1-\chi_\ell^c\) and \(D_\ell^w=D_\ell^c\), since the diffusive water flux in the binary brine is the negative of the salt flux (Section~\ref{subsec:mass-species}).

On \(\Gamma_{\ell m}^0(t)\), the limiting balances are
\begin{align}
\nu_{\ell m}^{n}(\rho_\ell-\rho_m^\ast)
&=
\rho_\ell{\bf v}_\ell\cdot\bn_{\ell m},
\label{eq:asymptotic_lm_mass}\\
\left(
\rho_\ell\chi_\ell^c{\bf v}_\ell
-
D_\ell^c\rho_\ell\nabla\chi_\ell^c
\right)\cdot\bn_{\ell m}
&=
(\rho_\ell\chi_\ell^c-\rho_m^\ast)\nu_{\ell m}^{n},
\label{eq:asymptotic_lm_salt}\\
\left(
\rho_\ell\chi_\ell^w{\bf v}_\ell
-
D_\ell^w\rho_\ell\nabla\chi_\ell^w
\right)\cdot\bn_{\ell m}
&=
\rho_\ell\chi_\ell^w\nu_{\ell m}^{n}.
\label{eq:asymptotic_lm_water}
\end{align}

On \(\Gamma_{gm}^0(t)\), one obtains
\begin{align}
\nu_{gm}^{n}(\rho_g-\rho_m^\ast)
&=
\rho_g{\bf v}_g\cdot\bn_{gm},
\label{eq:asymptotic_gm_mass}\\
\rho_m^\ast\nu_{gm}^{n}
&=0,
\label{eq:asymptotic_gm_stationary}\\
\left(
\rho_g\chi_g^v{\bf v}_g
-
D_g^v\rho_g\nabla\chi_g^v
\right)\cdot\bn_{gm}
&=
\rho_g\chi_g^v\nu_{gm}^{n}.
\label{eq:asymptotic_gm_vapor}
\end{align}

The relation \eqref{eq:asymptotic_gm_stationary} reflects the absence of mineral production at the gas--mineral interface in the present model.

The momentum expansion gives the tangential no-slip relations at the fluid--solid interfaces,
\begin{equation}
{\bf v}_\ell \cdot {\bf t}_{\ell m}=0
\quad\text{on }\Gamma_{\ell m}^0(t),
\qquad
{\bf v}_g \cdot {\bf t}_{gm}=0
\quad\text{on }\Gamma_{gm}^0(t).
\label{eq:asymptotic_tangential_noslip}
\end{equation}

At the liquid--gas interface, the momentum expansion yields continuity of the tangential velocity and the stress balance
\begin{equation}
\Big(-\big[(p_\ell+\pi_\ell)-(p_g+\pi_g)\big]{\bf I}+(\mathcal T_\ell-\mathcal T_g)\Big)\bn_{\ell g}
=\dot m({\bf v}_\ell-{\bf v}_g)-\sigma^{\rm eff}_{\ell g}\kappa_{\ell g}\bn_{\ell g}+\nabla_\Gamma\sigma^{\rm eff}_{\ell g},
\qquad
\sigma^{\rm eff}_{\ell g}:=\sigma_{\ell g}-2\dot m\,M_{\ell g},
\label{eq:asymptotic_lg_stress}
\end{equation}
whose normal component reads
\begin{equation}
-\big[(p_\ell+\pi_\ell)-(p_g+\pi_g)\big]+\bn_{\ell g}\cdot(\mathcal T_\ell-\mathcal T_g)\bn_{\ell g}
=\dot m^2\Big(\frac1{\rho_\ell}-\frac1{\rho_g}\Big)-\sigma^{\rm eff}_{\ell g}\kappa_{\ell g}.
\label{eq:asymptotic_lg_normal_stress}
\end{equation}
Here
\(
M_{\ell g}=\mu^{\mathrm{vis}}_g/\rho_g-\mu^{\mathrm{vis}}_\ell/\rho_\ell+(\mu^{\mathrm{vis}}_\ell-\mu^{\mathrm{vis}}_g)\ln(\rho_\ell/\rho_g)/(\rho_\ell-\rho_g)>0
\)
(\ref{app:sharp_interface_asymptotics}). For $\dot m=0$ or $\rho_\ell=\rho_g$, \eqref{eq:asymptotic_lg_stress} coincides with \eqref{ES2-13}.

\begin{remark}[Excess viscous stress of the evaporating layer]
For $\dot m\neq0$ and $\rho_\ell\neq\rho_g$, mass conservation forces an $O(1)$ jump of the normal velocity across the diffuse layer, i.e.\ $\nabla\cdot{\bf v}=O(\lambda^{-1})$ inside it. The associated viscous stress is purely tangential to the layer. It integrates to the surface stress $-2\dot mM_{\ell g}$, which acts as a correction to the surface tension and is independent of the bulk viscosities $\xi_\alpha$. Its relative size is $2\dot mM_{\ell g}/\sigma_{\ell g}\approx2\mu^{\mathrm{vis}}_g(\dot m/\rho_g)/\sigma_{\ell g}$, a capillary number of the vapour outflow, which is negligible for evaporating droplets.
\end{remark}

The energy expansion gives temperature continuity and heat-flux balances,
\begin{equation}
T_\ell=T_m
\quad\text{on }\Gamma_{\ell m}^0(t),
\qquad
T_g=T_m
\quad\text{on }\Gamma_{gm}^0(t),
\label{eq:asymptotic_temperature_continuity}
\end{equation}
and
\begin{equation}
\left(
\rho_\ell u_\ell{\bf v}_\ell
-
\kappa_\ell\nabla T_\ell
+
\kappa_m\nabla T_m
\right)\cdot\bn_{\ell m}
=
\left(
\rho_\ell u_\ell
-
\rho_m^\ast c_{p,m}T_m
\right)\nu_{\ell m}^{n}
\quad\text{on }\Gamma_{\ell m}^0(t),
\label{eq:asymptotic_lm_energy}
\end{equation}
while
\begin{equation}
\kappa_g\nabla T_g\cdot\bn_{gm}
=
\kappa_m\nabla T_m\cdot\bn_{gm}
\quad\text{on }\Gamma_{gm}^0(t).
\label{eq:asymptotic_gm_heat_flux}
\end{equation}
At the liquid--gas interface, the same procedure gives temperature continuity \eqref{ES2-19} and the heat-flux balance \eqref{ES2-20} with the latent heat \eqref{eq:latent-heat}.

%-----------------------------------------------------------------------
\subsection{Triple-junction asymptotics} \label{subsec:triple_asymptotics}
%-----------------------------------------------------------------------

It remains to identify the limiting condition at the triple-junction point \(P_{\ell gm}(t)\). Unlike the pairwise interfaces, all three order parameters remain active in a neighbourhood of the triple junction. Consequently, the binary reduction used above is no longer valid, and the full projected ternary operator must be retained.

Introducing the stretched coordinate
\[
\mathcal Z=\frac{x-P_{\ell gm}(t)}{\zeta},
\]
we write
\[
\varPhi
=
\varPhi_0^{tj}(\mathcal Z,t)
+
\zeta\varPhi_1^{tj}(\mathcal Z,t)
+
O(\zeta^2).
\]
At leading order, the triple-junction profile satisfies
\begin{equation}
\nabla_{\mathcal Z}^2\varPhi_0^{tj}
-
\frac{1}{3L^2}
\left[
3\nabla_\varPhi W(\varPhi_0^{tj})
-
\be\bigl(\nabla_\varPhi W(\varPhi_0^{tj})\cdot\be\bigr)
\right]
=0.
\label{eq:triple_junction_inner_equation}
\end{equation}

\begin{lemma}[Triple-junction capillary balance]
\label{lem:triple_junction_balance}
Let \(\varPhi_0^{tj}\) be a finite-energy solution of \eqref{eq:triple_junction_inner_equation}, matched to the three one-dimensional pairwise profiles along the far-field directions of \(\Gamma_{\ell g}^0(t)\), \(\Gamma_{\ell m}^0(t)\), and \(\Gamma_{gm}^0(t)\). Then the surface-tension vectors satisfy
\begin{equation}
    \sigma_{\ell g} {\bf t}_{\ell g}
    +
    \sigma_{gm} {\bf t}_{gm}
    +
    \sigma_{\ell m} {\bf t}_{\ell m}
    =
    \mathbf 0
    \qquad \text{at } P_{\ell gm}(t),
    \label{eq:triple_junction_vector_balance}
\end{equation}
where \({\bf t}_{ij}\) are the tangent directions of the corresponding interfaces at the triple point, oriented consistently around the junction.
\end{lemma}

\begin{proof}
We multiply \eqref{eq:triple_junction_inner_equation} by tangential derivatives of \(\varPhi_0^{tj}\), and integrate over a large triangular control region around the triple point. Applying the divergence theorem then gives boundary integrals over the three sides of the triangle. The finite-energy condition and the matching relations imply that the boundary contributions away from the diffuse interfaces vanish in the far-field limit. The remaining contributions reduce to the pairwise interfacial energies of the three heteroclinic profiles. Passing to the limit yields \eqref{eq:triple_junction_vector_balance}; see \ref{app:sharp_interface_asymptotics} for the detailed calculation.
\end{proof}

\begin{remark}[Rigid crystal: Young's condition]
\label{rem:young_rigid}
Lemma~\ref{lem:triple_junction_balance} assumes that all three phases can deform at the junction. With the immobile crystal of \eqref{eq:pf_exchange_coeffs}, the mineral boundary is fixed on the time scale of capillary relaxation, and only displacements of the junction along it are admissible. Only the component of \eqref{eq:triple_junction_vector_balance} tangential to the mineral boundary then holds. On a flat mineral this is Young's relation \eqref{eq:young_relation}, $\sigma_{\ell g}\cos\theta_Y=\sigma_{gm}-\sigma_{\ell m}$; the normal component is carried by the solid. This is the physically appropriate condition at a solid substrate and is the one tested by the contact-angle benchmark.
\end{remark}

\begin{corollary}[Young--Neumann angle relation]
\label{cor:young_neumann}
Let \(\theta_1,\theta_2,\theta_3\) be the angles subtended at the limiting triple junction by the gas, mineral, and liquid, as in Section~\ref{subsec:triple-junction}. Then the capillary balance \eqref{eq:triple_junction_vector_balance} is equivalent to
\begin{equation}
    \frac{\sin\theta_1}{\sigma_{\ell m}}
    =
    \frac{\sin\theta_2}{\sigma_{\ell g}}
    =
    \frac{\sin\theta_3}{\sigma_{gm}},
    \label{eq:young_neumann_corollary}
\end{equation}
i.e.\ the Young--Neumann condition \eqref{ES2-27}.
\end{corollary}

\begin{proof}
The three surface-tension vectors in \eqref{eq:triple_junction_vector_balance} form a closed force triangle. Applying the sine rule to this triangle gives \eqref{eq:young_neumann_corollary}.
\end{proof}

%-----------------------------------------------------------------------
\subsection{Limiting sharp-interface problem} \label{subsec:limit_sharp}
%-----------------------------------------------------------------------

Collecting the outer equations, the pairwise interfacial asymptotics, and the triple-junction analysis yields the complete limiting free-boundary problem.

\begin{theorem}[Formal sharp-interface limit]
\label{thm:formal_sharp_interface_limit}
Let \(\{\varPhi^\lambda,{\bf v}^\lambda,\chi^\lambda,T^\lambda\}\) be a sufficiently smooth family of solutions of the ternary phase-field model, and assume that the matched asymptotic expansions described above are valid as \(\lambda\to0\). Then, formally, the leading-order outer fields converge to a solution of the sharp-interface model consisting of:
\begin{enumerate}
    \item the bulk liquid \eqref{eq:outer_liquid_mass}--\eqref{eq:outer_liquid_energy}, gas \eqref{eq:outer_gas_mass}--\eqref{eq:outer_gas_energy}, and mineral \eqref{eq:outer_mineral_velocity}--\eqref{eq:outer_mineral_energy} equations in the pure-phase regions;
    \item the interfacial mass and component jump conditions \eqref{eq:asymptotic_lg_mass}--\eqref{eq:asymptotic_gm_vapor} on
    \(\Gamma_{\ell g}^0(t)\), \(\Gamma_{\ell m}^0(t)\), and \(\Gamma_{gm}^0(t)\);
    \item the curvature- and reaction-driven interface velocity laws \eqref{eq:asymptotic_velocity_lg}--\eqref{eq:asymptotic_velocity_gm};
    \item the tangential no-slip conditions \eqref{eq:asymptotic_tangential_noslip}, the liquid--gas stress balance \eqref{eq:asymptotic_lg_stress}, which reduces to \eqref{ES2-13} for \(\dot m=0\) or \(\rho_\ell=\rho_g\), and the energy interface conditions \eqref{ES2-19}, \eqref{ES2-20}, and \eqref{eq:asymptotic_temperature_continuity}--\eqref{eq:asymptotic_gm_heat_flux};
    \item the Young--Neumann triple-junction condition
    \eqref{eq:young_neumann_corollary}, which reduces to Young's condition \eqref{eq:young_relation} for the immobile crystal (Remark~\ref{rem:young_rigid}).
\end{enumerate}
Consequently, the constrained ternary phase-field formulation is formally asymptotically consistent with the sharp-interface liquid--gas--mineral model.
\end{theorem}

\begin{proof}
The outer expansion identifies the pure bulk phases. It yields the leading-order governing equations in each subdomain. Lemmas~\ref{lem:pairwise_reduction} and~\ref{lem:monotone_profile} identify the pairwise diffuse-interface profiles. The first-order solvability conditions, represented by Lemma~\ref{lem:lg_solvability} and its analogues for the other interfaces, yield the limiting interface motion laws. Integrating the inner mass, component, momentum, and energy balances across each diffuse layer gives the corresponding jump conditions. For the liquid--gas stress balance, the \(O(\zeta^{-2})\) momentum equation fixes the inner pressure correction, and the integrated \(O(\zeta^{-1})\) equation yields \eqref{eq:asymptotic_lg_stress}. Finally, Lemma~\ref{lem:triple_junction_balance} and Corollary~\ref{cor:young_neumann} yield the triple-junction capillary balance. Collecting these results gives the stated limiting free-boundary problem.
\end{proof}

Together with Theorem~\ref{thm:tc_reduced}, this shows that the reduced model is a thermodynamically consistent and formally asymptotically consistent diffuse-interface approximation of the sharp-interface problem. Section~\ref{sec:results} tests both properties numerically.

%-----------------------------------------------------------------------
%-----------------------------------------------------------------------
\section{Numerical experiments}\label{sec:results}
%-----------------------------------------------------------------------
%-----------------------------------------------------------------------

In this section we assess the model numerically. The experiments serve two purposes. First, they verify the main theoretical results: the energy law, the Young condition at the triple junction, and the sharp-interface velocity law and the zero-evaporation condition. Second, they illustrate the coupled evaporation and precipitation dynamics that the model can describe. All computations use the reduced diffusion-dominated model of Section~\ref{sec:reduce_diff_model}, discretized by the finite-volume scheme of \ref{app:numerics}. Quantities are nondimensionalized as in \eqref{eq:computational_scaling}, and the parameters are listed in \ref{app:benchmark_parameters}. For brevity, we write \(D_c:=D_\ell^c\) and \(D_v:=D_g^v\) for the salt and vapour diffusivities. We begin with the capillary relaxation of a sessile droplet at a diffuse triple junction (Section~\ref{subsec:test_1}). We then switch on evaporation alone (Section~\ref{subsec:evap_only}) and add precipitation in a saline droplet on a substrate (Section~\ref{subsec:test_2}) and examine the resulting evaporation law in more detail (Section~\ref{subsec:evaporation_law}). Finally, we apply the model to mineral growth and clogging in a pore between two grains (Section~\ref{subsec:test_3}). Section~\ref{subsec:accuracy} compares the computed interfaces with the asymptotic analysis and summarizes the sensitivity to the grid, the time step, and the interface thickness. The underlying convergence and robustness studies are given in Appendices~\ref{subsec:disc_convergence} and~\ref{subsec:supplementary}.

%--------------------------------------------------------------------
\subsection{Capillary relaxation at a triple junction} \label{subsec:test_1}
%--------------------------------------------------------------------

This test refers to capillarity effects only. It asks whether the Young condition from Section~\ref{subsec:triple_asymptotics} emerges from the diffuse triple junction without being imposed, and it confirms the energy law from Theorem~\ref{thm:tc_reduced} on the discrete level.

A liquid cap is placed on a flat diffuse substrate (\ref{subsec:diffuse_triple_junction}; CA column of Table~\ref{tab:benchmark_specific_parameters}). Evaporation and precipitation are switched off, the mineral is fixed, and the liquid area is conserved by the volume multiplier (\ref{subsec:constraint_reaction}). All well depths are equal, so the three surface tensions coincide and \(\theta_Y=90^\circ\). The apparent contact angle is obtained by fitting a circle to the zero level set of \(\varphi_1-\varphi_2\) (\ref{subsec:diagnostics}).

With equal tensions, a final angle of \(90^\circ\) could also result from symmetry alone. We therefore start the same liquid area on both sides of \(\theta_Y\): at \(120^\circ\), where the droplet has to spread, and at \(60^\circ\) (cap radius \(0.416\)), where it has to retract. To detect an offset caused by the finite interface thickness, the \(120^\circ\) case is repeated for six radii, \(R/R_0=0.75\)--\(2\) with \(R_0=0.205\). This gives \(\lambda/R=0.117\)--\(0.044\) at fixed \(\lambda=0.018\) and fixed \(\lambda/\Delta x\).

\begin{figure}[htbp]
\centering
\begin{subfigure}[b]{0.50\textwidth}
\centering
\includegraphics[width=\textwidth]{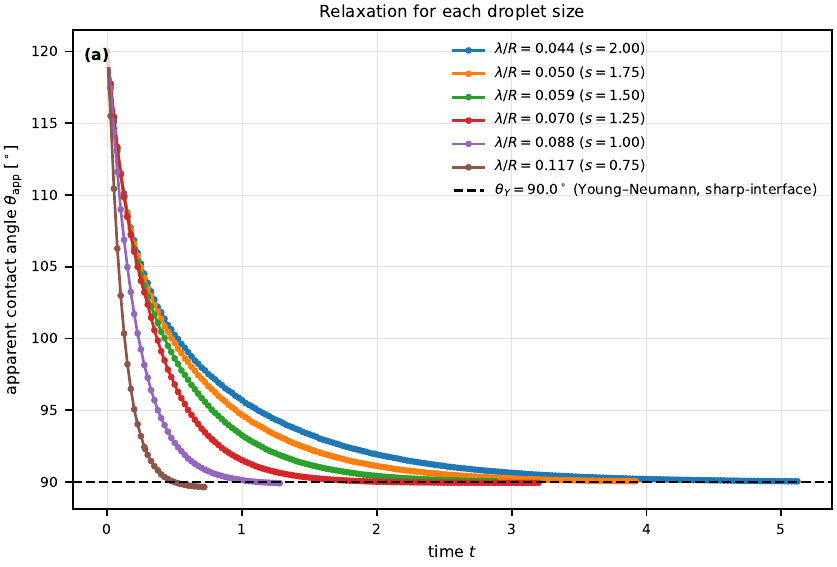}
\caption{}\label{fig:droplet_radius_convergence}
\end{subfigure}\hfill
\begin{subfigure}[b]{0.50\textwidth}
\centering
\includegraphics[width=\textwidth]{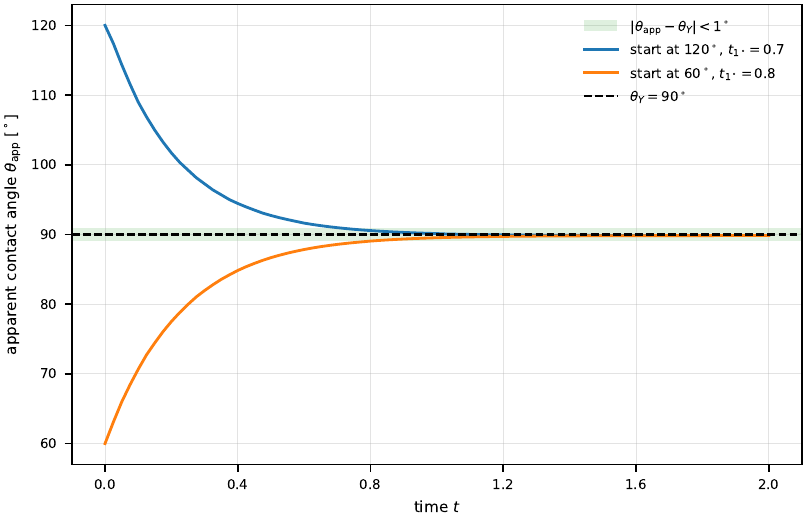}
\caption{}\label{fig:contact_angle_two_sided}
\end{subfigure}
\caption{Capillary relaxation towards the Young angle \(\theta_Y=90^\circ\). (a) Apparent contact angle versus time for six droplet radii, \(\lambda/R=0.044\)--\(0.117\); \(s=R/R_0\). (b) The same liquid area started at \(120^\circ\) (spreading) and at \(60^\circ\) (retracting); the shaded band is \(|\theta_{\mathrm{app}}-\theta_Y|<1^\circ\).}
\label{fig:contact_angle_relaxation}
\end{figure}

Both initial states converge monotonically to the same angle, \(\CAthetafinal^\circ\) at \(t=\CAtfinal\) (Figure~\ref{fig:contact_angle_relaxation}(b)). They enter the \(1^\circ\) band around \(\theta_Y\) at \(t=\CAsettletime\) and \(t=0.8\). The retracting droplet is slower because its contact lines travel further (about \(0.10\), against \(0.08\)). The contact line is therefore driven towards \(\theta_Y\) by the junction itself, not held there by symmetry. In the radius sweep (Figure~\ref{fig:contact_angle_relaxation}(a)), all final angles lie within \(0.36^\circ\) of \(90^\circ\), and those of the five larger droplets within \(0.09^\circ\). Only the smallest droplet (\(\lambda/R=0.117\)) ends visibly below, at \(89.64^\circ\). We find no offset that grows with \(\lambda/R\). This is plausible for neutral wetting, where liquid and gas play identical roles at the junction. The droplet size affects only the relaxation time, which grows roughly like \(R^2\), as expected for curvature-driven motion. The equilibrium angle is thus set by the surface tensions alone, and the diffuse junction introduces no spurious length scale.

Since the system is closed and free of reactions, Theorem~\ref{thm:tc_reduced} applies without exchange or boundary terms. The change of the discrete free energy matches the accumulated dissipation to within \(10^{-4}E_h(0)\) (Figure~\ref{fig:energy_law}(a)). The energy decreases by about \(2.8\%\) and becomes constant once the droplet reaches its equilibrium shape. All of this energy is dissipated through the capillary channel, which stays positive throughout. This purely capillary balance is the reference for Section~\ref{subsec:test_2}, where the reactive and diffusive channels are also active.

%--------------------------------------------------------------------
\subsection{Evaporation without precipitation} 
\label{subsec:evap_only}
%--------------------------------------------------------------------

\begin{figure}[htbp]
\centering
\includegraphics[width=\textwidth]{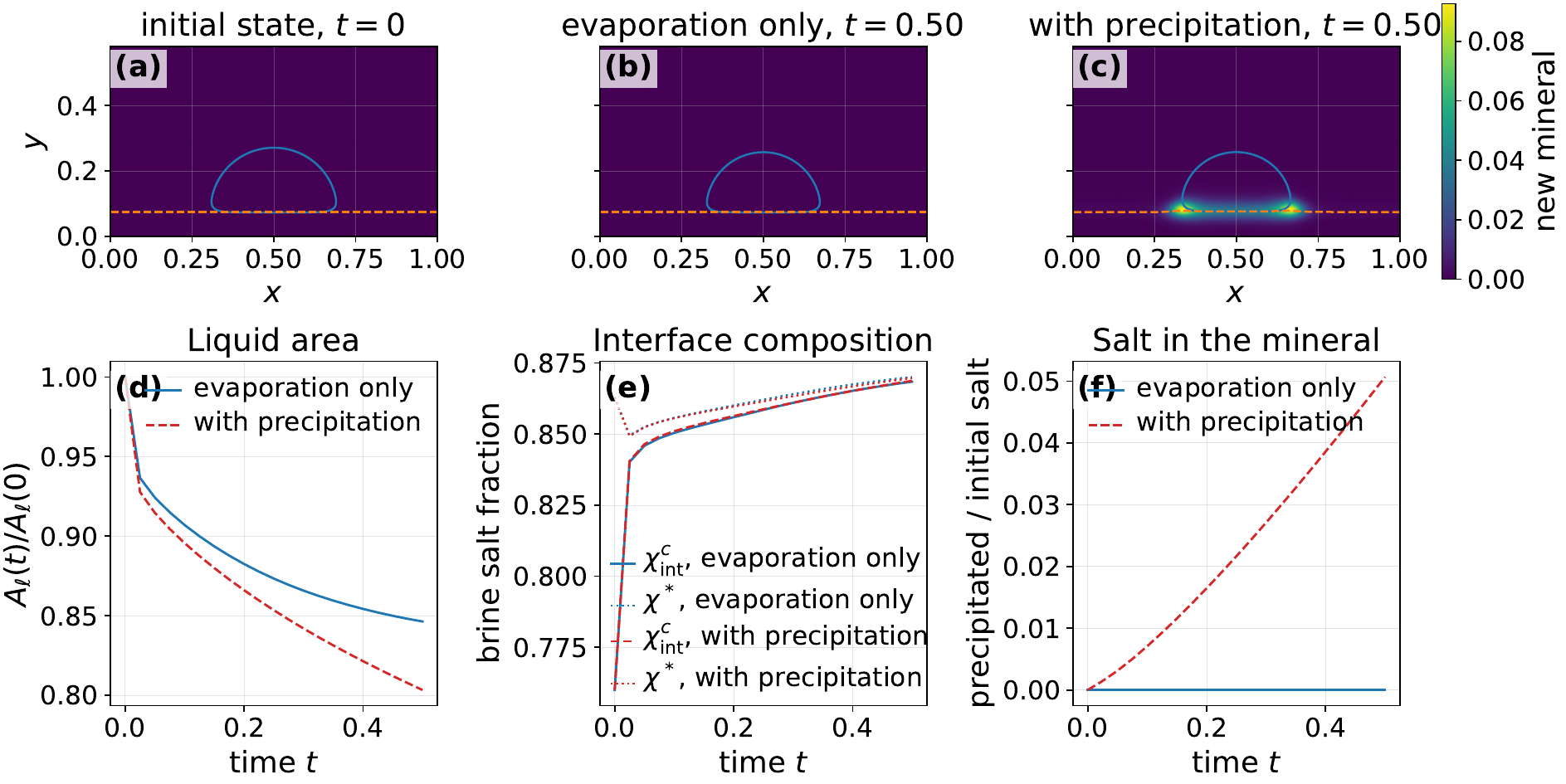}
\caption{Evaporation without and with precipitation, for the same initial droplet. (a) Initial state. (b) Evaporation only and (c) with precipitation at \(t=0.5\); colour: newly formed mineral (same scale in (a)--(c)), solid line: liquid--gas interface, dashed line: mineral contour. (d) Liquid area. (e) Salt fraction of the brine at the liquid--gas interface, \(\chi^c_{\mathrm{int}}\), and the zero-evaporation salt fraction \(\chi^\ast\) of \eqref{eq:arrest_composition}. (f) Salt in the mineral, relative to the initial salt; the rest stays dissolved.}
\label{fig:evap_vs_precip}
\end{figure}

Before coupling all the processes, we focus on the evaporation exchange only. The set-up is similar to  the saline sessile droplet in Section~\ref{subsec:test_2}: the same geometry, initial brine salt fraction \(\chi^c=0.76\), ambient humidity, and parameters (EP column of Table~\ref{tab:benchmark_specific_parameters}). The only change is that the precipitation rate is set to zero. The liquid--mineral exchange then vanishes, and all salt stays dissolved in the brine. Comparing this run with the full run of Section~\ref{subsec:test_2} isolates the effect of precipitation (Figure~\ref{fig:evap_vs_precip}).

The droplet loses \(15.4\%\) of its liquid area by \(t=0.5\), and no mineral forms (Figure~\ref{fig:evap_vs_precip}(b)). Evaporation concentrates the brine. The salt fraction at the interface rises towards the zero-evaporation salt fraction \eqref{eq:arrest_composition} and lies \(0.0017\) below \(\chi^\ast=0.870\) at \(t=0.5\) (Figure~\ref{fig:evap_vs_precip}(e)). The  maximal salt fraction in the brine is \(0.869\), so the brine remains physical, and the salt is conserved to \(2\times10^{-11}\).

Without precipitation, the energy balance takes its simplest form. The salt projection is never active, so \(W_{\mathrm{con}}=0\), and the balance contains only the dissipation and the boundary work. By \(t=0.5\), the free energy decreases by \(2.1\%\) of \(E_h(0)\). Of this, \(4.7\%\) is dissipated and \(2.6\%\) is supplied by the vapour reservoir; the residual is \(0.03\%\). The quantity \(E_h-W_{\mathrm{bdry}}\) does not increase in any time step. The evaporation exchange itself dissipates only \(0.09\%\) of \(E_h(0)\).

This run is the reference for the full model. Section~\ref{subsec:test_2} adds the precipitation exchange and compares the two runs.

%--------------------------------------------------------------------
\subsection{Evaporation-driven precipitation in a sessile droplet} \label{subsec:test_2}
%--------------------------------------------------------------------

This test couples the three mechanisms of the model: capillary-driven interface motion, evaporation, and precipitation. It uses the set-up as in  Section~\ref{subsec:evap_only} with the precipitation exchange switched on. We study  how evaporation concentrates the brine, where the mineral forms, and whether the energy law still holds when the system exchanges vapour with its surroundings. A saline droplet on a mineral substrate is exposed to an undersaturated gas with relative humidity \(0.23\), and the top boundary acts as a vapour reservoir. The brine starts supersaturated (\(\chi^c=0.76>\chi^c_{eq}=0.65\)), so precipitation is active from the outset (EP column of Table~\ref{tab:benchmark_specific_parameters}).

\paragraph{\bf Comparison with evaporation alone}
Figure~\ref{fig:evap_vs_precip}(c) and (f) show this run next to the reference of Section~\ref{subsec:evap_only}. With precipitation, the droplet loses \(19.7\%\) of its liquid area by \(t=0.5\), against \(15.4\%\) without. Since precipitation exchanges brine and mineral volume one to one, \(2.2\%\) of this loss is brine converted into mineral at the contact lines, and \(17.4\%\) evaporates. By \(t=0.5\), \(5.1\%\) of the salt is in the mineral.

Precipitation does not change where evaporation stops. The salt fraction at the interface differs by less than \(0.001\) between the two runs, and both approach the same zero-evaporation salt fraction (Figure~\ref{fig:evap_vs_precip}(e)). It does increase the evaporated liquid, by \(2.0\%\) of the initial liquid area, about one eighth more than without precipitation. Since the interfacial composition is the same, this difference is not caused by the composition at the interface. It develops near the contact lines, where the mineral grows. The reaction dissipation rises from \(0.09\%\) to \(1.4\%\) of \(E_h(0)\). The rest of this subsection follows how the deposits form and how the energy is exchanged.

\begin{figure}[htbp]
\centering
\includegraphics[width=\textwidth]{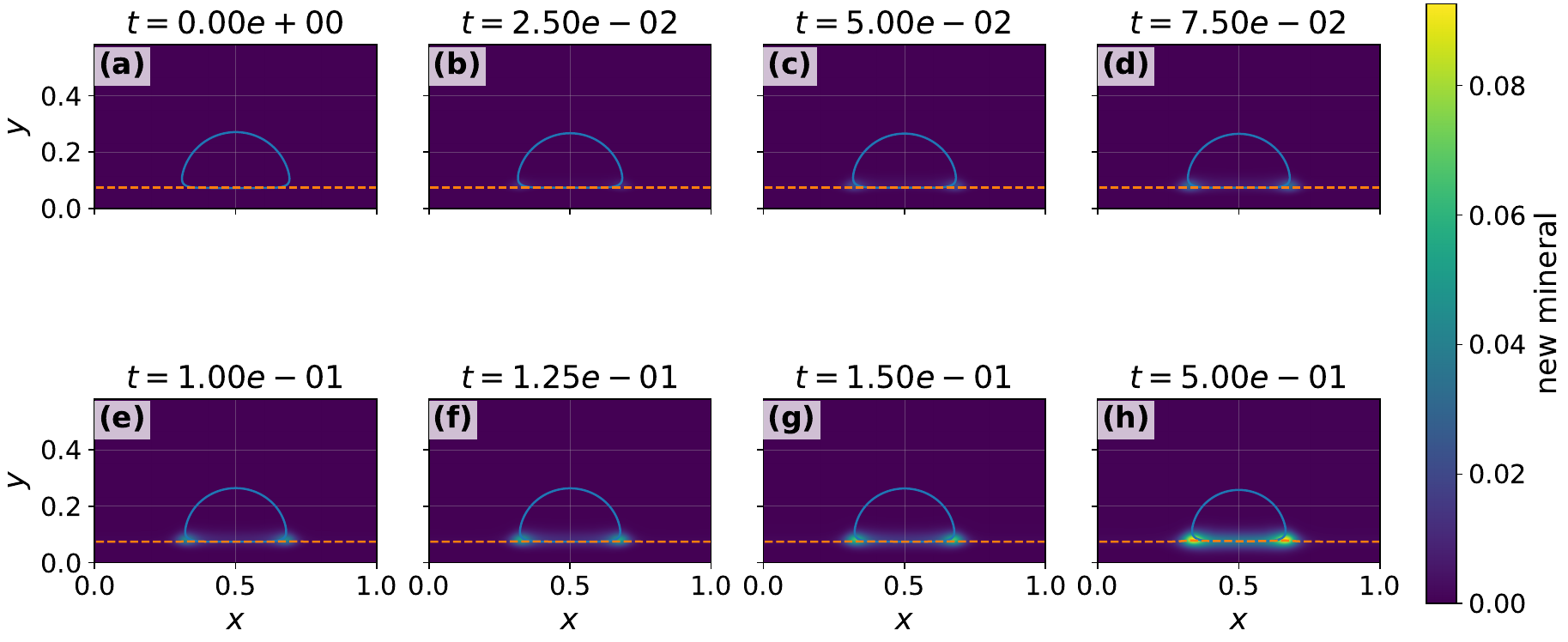}
\caption{Evaporation-driven precipitation in a saline sessile droplet. Colour: newly formed mineral \(\max(\varphi_3-\varphi_3^{\mathrm{sub}},0)\); solid line: liquid--gas interface; dashed line: mineral contour.}
\label{fig:precip_interfaces}
\end{figure}

\begin{figure}[htbp]
\centering
\includegraphics[width=.95\textwidth]{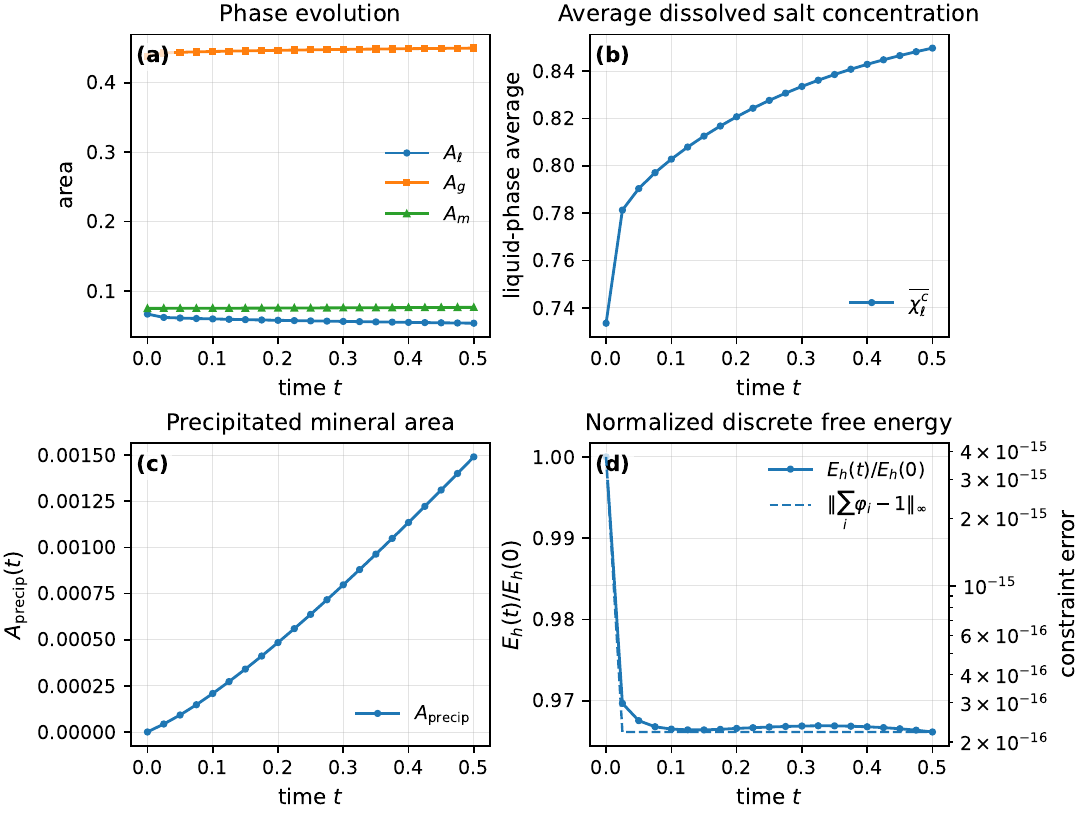}
\caption{Integral diagnostics of the sessile precipitation test: (a) phase areas, (b) mean salt fraction of the brine, (c) precipitated mineral area, (d) normalized discrete free energy and error of the phase-fraction constraint (right axis).}
\label{fig:precip_diagnostics}
\end{figure}

Evaporation proceeds in two stages
(Figures~\ref{fig:precip_interfaces} and~\ref{fig:precip_diagnostics}). In the first stage, the mean salt fraction of the brine rises from
\(0.73\) to \(0.78\) within \(t=0.025\). It starts below the initial value
\(0.76\) because the weighted mean \eqref{eq:mean_salt} also includes the
thin tail of \(\varphi_1\) inside the substrate, where \(\chi^c\) is set to
zero (\ref{subsec:numerical_setup}). This stage ends when the brine at
the interface reaches the composition at which evaporation stops: the
dissolved salt lowers the equilibrium vapour content (Raoult's law,
Section~\ref{subsec:tc_affinities}) until it matches the vapour content
of the gas. Evaporation is then no longer limited by interfacial
kinetics but by the diffusion of salt away from the interface into the
droplet. In this second stage, the mean salt fraction increases slowly
to \(0.85\) at \(t=0.5\) and approaches the zero-evaporation value
\(\chi^\ast\approx0.87\) of Section~\ref{subsec:evaporation_law}.

New mineral first forms at the two contact lines, where the salt-enriched evaporating layer meets the substrate, and later also as a thin layer along the wetted base. The precipitated area grows at an increasing rate, to about
\(1.5\times10^{-3}\) at \(t=0.5\), because evaporation keeps raising the
supersaturation and the precipitation law \eqref{ES2-25} is quadratic in
the salt fraction. Throughout the run, the phase fractions sum to one up
to round-off (at most \(4\times10^{-15}\)).

\begin{figure}[htbp]
\centering
\begin{subfigure}{\textwidth}
\centering
\includegraphics[width=\textwidth]{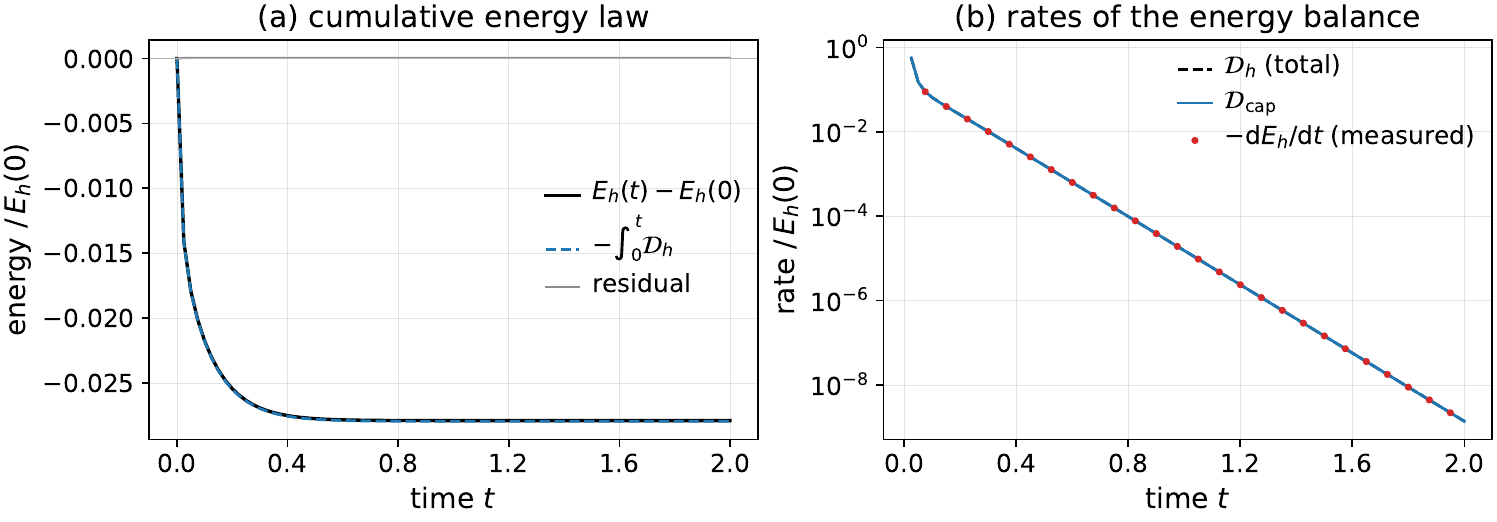}
\caption{Contact-angle test (closed system).}\label{fig:ca_energy_law}
\end{subfigure}

\vspace{0.5em}
\begin{subfigure}{\textwidth}
\centering
\includegraphics[width=\textwidth]{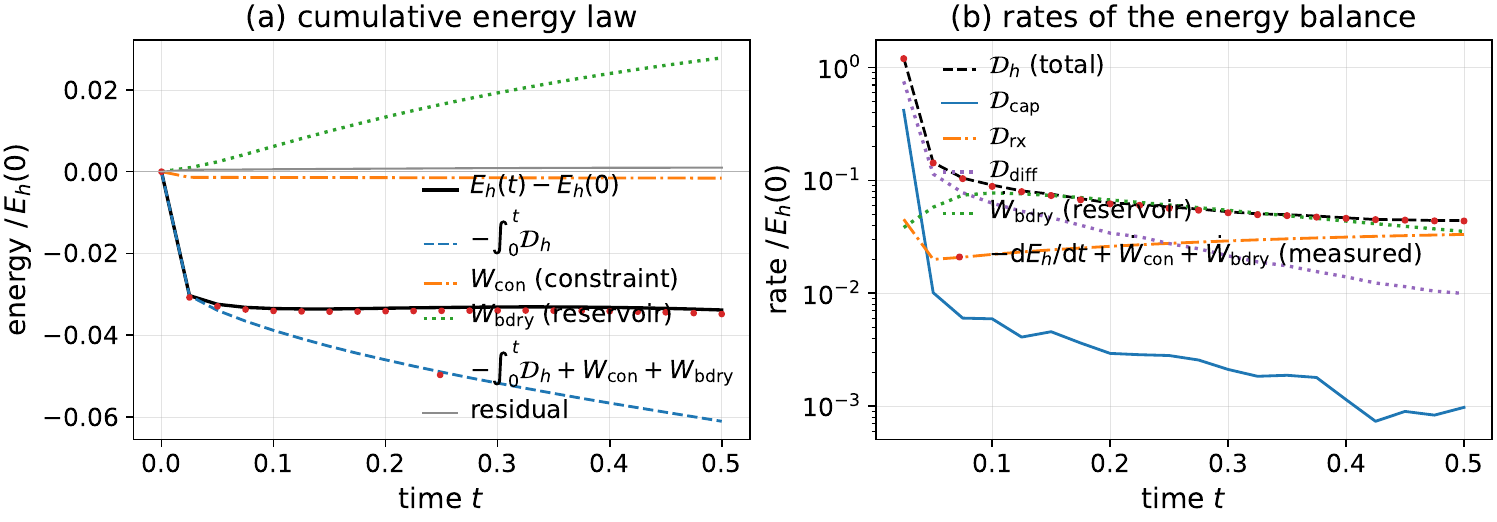}
\caption{Sessile precipitation test (open system with vapour reservoir).}\label{fig:precip_dissipation}
\end{subfigure}
\caption{Discrete energy law. Left: change of the discrete free energy
\(E_h(t)-E_h(0)\), accumulated dissipation \(-\int_0^t\mathcal D_h\),
constraint work \(W_{\mathrm{con}}\), boundary work \(W_{\mathrm{bdry}}\)
of the vapour reservoir, their sum (dots), and the residual. Right:
capillary, reactive, and diffusive dissipation rates and their sum
\(\mathcal D_h\), the power \(\dot W_{\mathrm{bdry}}\) supplied by the
reservoir, and the measured rate
\(-\mathrm dE_h/\mathrm dt+\dot W_{\mathrm{con}}+\dot W_{\mathrm{bdry}}\)
(dots), which equals \(\mathcal D_h\) by the energy law; in the closed
system it reduces to \(-\mathrm dE_h/\mathrm dt\). Rates are averaged
over the output intervals. All quantities are normalized by \(E_h(0)\).}
\label{fig:energy_law}
\end{figure}

\paragraph{\bf Energy balance}
Unlike the contact-angle test, the system is open, and the vapour
reservoir exchanges energy with the domain
(Figure~\ref{fig:energy_law}(b)). Up to \(t\approx0.12\), the free energy
decreases by about \(3.4\%\) of \(E_h(0)\) and then stays almost
constant. After the transient phase, the reservoir supplies energy at nearly the rate at which it is dissipated (Figure~\ref{fig:energy_law}(b), right), so the
free energy changes only slightly; between \(t\approx0.15\) and
\(t\approx0.35\) it even increases a little, as the energy law permits
for an open system. By \(t=0.5\), the system has dissipated about \(6.1\%\) of
\(E_h(0)\), and the reservoir has supplied about \(2.8\%\). The
constraint work of the salt projection is small (\(-0.16\%\)). With the
boundary and constraint work included, the balance of
Theorem~\ref{thm:tc_reduced} closes to within \(0.1\%\) of \(E_h(0)\), and
most of this residual accumulates during the first stage.

The dissipation split shows which process controls the evolution at
each stage. The capillary dissipation is large only during the initial
transient. Diffusion of salt and vapour then dominates until \(t\approx0.24\), and
the reactions take over afterwards as precipitation accelerates. This
order mirrors the two stages of evaporation described above. The
capillary, reactive, and diffusive parts of the dissipation remain
positive in every time step, and \(E_h-W_{\mathrm{con}}-W_{\mathrm{bdry}}\)
does not increase in any step. The capillary part decays by more than two
orders of magnitude over the run.

%--------------------------------------------------------------------
\subsection{Evaporation law} \label{subsec:evaporation_law}
%--------------------------------------------------------------------

In the present model, the evaporation rate is not prescribed but is determined from the difference of the chemical potentials across the liquid–gas interface and the velocity law in Proposition~\ref{prop:tc_sharp}.  As a consequence, evaporation stops at the salt content set by Raoult's law and the Kelvin effect. Its rate is linear for  undersaturated  gas  fraction. And it is reduced when vapour diffusion becomes  slow, with interfacial kinetics and vapour transport acting in series. We test all three effects  using the setup of Section~\ref{subsec:test_2}, starting each run from a capillary-relaxed interface (\ref{subsec:numerical_setup}). The liquid-loss rate \(-\dot A_\ell\) is the least-squares slope of \(A_\ell(t)\) over \(t\in\ratewindow\) for the humidity sweep and over \(t\in\ratewindowdv\) for the \(D_v\) sweep; the later window \(t\in\ratewindowdv\) gives the vapour field time to develop.

\paragraph{\bf Zero-evaporation salt fraction}
Evaporation stops when the liquid--gas interface no longer moves relative to the gas, \(\nu_{\ell g}^n-{\bf v}_g\cdot{\bf n}_{\ell g}=0\). By \eqref{eq:asymptotic_velocity_lg}, this requires \(\mathcal A_e=-\sigma_{\ell g}\mathcal H_{\ell g}\), where we used \(\sigma_{\ell g}=\omega k_{\ell g}/3\); the kinetic factors \(\tau\) and \(\mathcal E(\beta_{\ell g})\) drop out. With the quadratic energy \(\psi_c\) and the affinity \eqref{eq:tc_affinities}, the salt fraction at which evaporation stops at a curved interface, which we call the zero-evaporation salt fraction, is
\begin{equation}
(\chi^\ast)^2
=
(\chi^c_{\mathrm{ref}})^2
+
\frac{2}{\rho_\ell a_c}
\Bigl[
Q_e\Bigl(1-\frac{\chi^v}{\chi^v_{sat}}\Bigr)
+\sigma_{\ell g}\mathcal H_{\ell g}
\Bigr].
\label{eq:arrest_composition}
\end{equation}
The bracket collects the two drivers of evaporation: the undersaturation of the gas and the Kelvin overpressure due to the interface curvature. Evaporation stops when the chemical term of the brine has grown enough to balance both. The zero-evaporation salt fraction therefore depends only on the free energy, not on the kinetic coefficients. Comparing it with the computed salt fraction checks the equilibrium content of the model separately from its kinetics. A physical brine requires \(\chi^\ast<1\), which bounds the salt energy from below:
\begin{equation}
a_c>\frac{2\bigl[Q_e(1-\chi^v/\chi^v_{sat})+\sigma_{\ell g}\mathcal H_{\ell g}\bigr]}{\rho_\ell\bigl(1-(\chi^c_{\mathrm{ref}})^2\bigr)} .
\label{eq:ac_bound}
\end{equation}
This gives \(a_c\gtrsim18\) for the sessile droplet in the driest gas tested and \(a_c\gtrsim27\) for the more strongly curved liquid bridge of Section~\ref{subsec:test_3}. With \(a_c=\acval\), the salt fraction of the brine stays below one in all runs, with a largest value of \(0.90\) in the sessile runs and \(0.95\) in the pore case.

\begin{figure}[htbp]
\centering
\includegraphics[width=\textwidth]{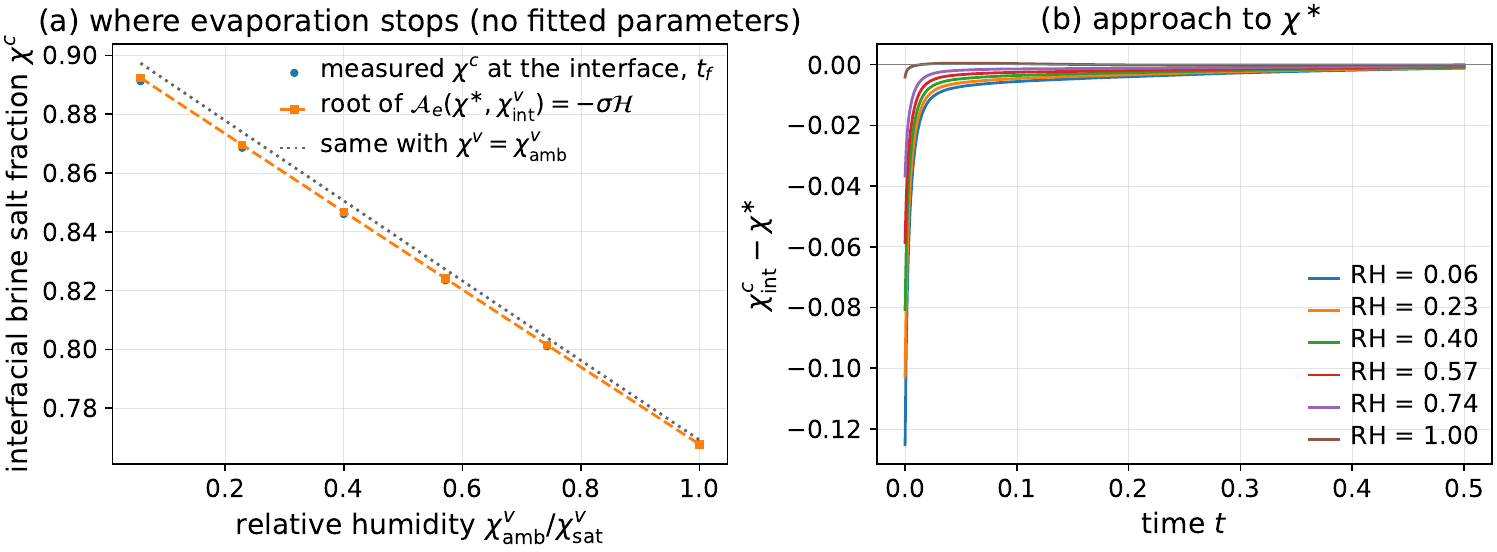}
\caption{End of evaporation by the Raoult and Kelvin effects. (a) Salt fraction of the brine at the liquid--gas interface at \(t=0.5\) (circles), compared with the zero-evaporation salt fraction \eqref{eq:arrest_composition} evaluated with the measured interfacial vapour fraction (squares) and with the ambient vapour fraction (dotted). No parameter is fitted. (b) Distance \(\chi^c_{\mathrm{int}}-\chi^\ast\) from the zero-evaporation salt fraction versus time.}
\label{fig:raoult_kelvin_arrest}
\end{figure}

\paragraph{\bf Where evaporation stops}
We vary the relative humidity \(\mathrm{RH}=\chi^v_{\mathrm{amb}}/\chi^v_{sat}\) from \(0.06\) to \(1\) and compare the salt fraction at the interface at \(t=0.5\) with \eqref{eq:arrest_composition}, evaluated with the measured interfacial vapour fraction and curvature (Figure~\ref{fig:raoult_kelvin_arrest}(a)). The zero-evaporation salt fraction falls from \(0.89\) in the driest gas to \(0.77\) in saturated gas. The measured values agree with it at every humidity to within \(0.0012\), with a small mean offset of \(-0.0007\). No parameter is fitted. Panel (b) shows how this state is reached. The interfacial salt fraction starts up to \(0.12\) below \(\chi^\ast\) and closes most of this gap by \(t\approx0.02\). It then follows \(\chi^\ast\) closely while the droplet slowly shrinks. The interface thus reaches a quasi-equilibrium within the first stage of Section~\ref{subsec:test_2}. After that, the evaporation rate is set by how fast this equilibrium is shifted, not by the interfacial kinetics. The test thus shows that the model captures both effects that stop evaporation, the lowering of the vapour pressure by the dissolved salt (Raoult) and its increase at the curved interface (Kelvin), and that evaporation stops where the sharp-interface velocity law predicts zero velocity.

\begin{figure}[htbp]
\centering
\includegraphics[width=\textwidth]{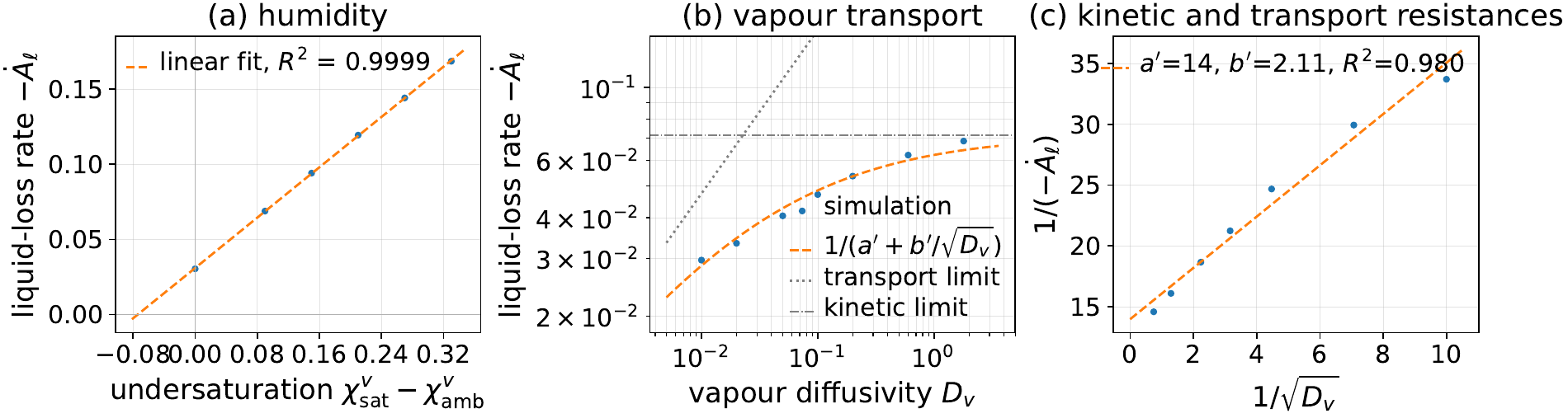}
\caption{Evaporation rate. (a) Initial liquid-loss rate versus undersaturation of the reservoir, \(t\in\ratewindow\), with a linear fit. (b) Liquid-loss rate versus vapour diffusivity \(D_v\), \(t\in\ratewindowdv\), with the fit of \eqref{eq:series_resistance} and its transport-limited and kinetically limited asymptotes. (c) Inverse rate versus \(1/\sqrt{D_v}\), with the linear fit.}
\label{fig:evaporation_rate}
\end{figure}

\paragraph{\bf Humidity}
In the same runs, the initial liquid-loss rate is linear in the undersaturation \(\chi^v_{sat}-\chi^v_{\mathrm{amb}}\), with slope \(0.42\) and \(R^2=0.9999\) (Figure~\ref{fig:evaporation_rate}(a)). This is the linearized Hertz--Knudsen law \eqref{ES2-24}, recovered here from the Onsager exchange. The rate window starts at \(t=0.002\), because in the first \(10^{-3}\) the profile adjusts to the chemical energy, which is switched off during the pre-equilibration. The fitted line has a positive intercept: even in saturated gas, the droplet keeps losing liquid, at a rate that decays to about \(0.007\) at \(t=0.5\). This loss is the Kelvin effect. The curved interface converts brine into vapour through the capillary channel, integrated over the whole interface including the contact-line regions. The intercept is therefore a property of the whole droplet. We do not compare it with the zero-evaporation salt fraction \eqref{eq:arrest_composition}, which holds locally at the apex, because the loss rate integrates over the whole interface, along which the curvature and the composition vary.

\paragraph{\bf Vapour transport}
Reducing the vapour diffusivity from \(D_v=1.8\) to \(0.01\) lowers the liquid-loss rate monotonically, by about a factor of two (Figure~\ref{fig:evaporation_rate}(b)). Slow diffusion lets vapour accumulate near the droplet, so the gas at the interface comes closer to saturation and the driving force for evaporation decreases. Interfacial kinetics and vapour transport then act as two resistances in series, and the inverse rate is their sum. The kinetic resistance does not depend on \(D_v\). The transport resistance depends on the state of the vapour field. If the field were quasi-steady, it would be set by a diffusion layer of fixed thickness and scale as \(1/D_v\). Within the rate window, however, the field is still developing: at small \(D_v\), its diffusion length \(\sqrt{D_v t}\) is smaller than the droplet. The transport resistance of such a growing layer scales as \(1/\sqrt{D_v}\), which gives
\begin{equation}
\frac{1}{-\dot A_\ell}=a'+\frac{b'}{\sqrt{D_v}}.
\label{eq:series_resistance}
\end{equation}
This form describes the data well (panel c, \(R^2=0.980\), \(a'=14.0\), \(b'=2.11\)). The quasi-steady form, with \(b'/\sqrt{D_v}\) replaced by \(b/D_v\), fits clearly worse (\(R^2=0.86\)), which confirms that the vapour field is transient on the time scale of the measurement. The two resistances are equal at \(D_v^\ast=(b'/a')^2\approx0.023\), which lies inside the tested range. Below \(D_v^\ast\), evaporation is limited mainly by vapour transport, and above it by the interfacial kinetics. At \(D_v=0.6\), the value used in the other tests, transport contributes about \(16\%\) of the total resistance, so these tests run in the kinetically controlled regime.

%--------------------------------------------------------------------
\subsection{Mineral growth and pore clogging} \label{subsec:test_3}
%--------------------------------------------------------------------

The last test addresses the situation that motivates the diffuse-interface approach: a pore whose solid geometry changes as mineral forms. It asks where the mineral grows in a confined geometry and whether the model can follow the deposits until they reconnect the solid. Two grains on a substrate form a pore, filled by a liquid bridge of supersaturated brine (\(\chi^c=0.78\); PC column of Table~\ref{tab:benchmark_specific_parameters} and Table~\ref{tab:auxiliary_benchmark_parameters}). The bridge wets both grains, spans the throat between them, and extends down to the substrate. The run is continued to \(t=4\), long enough for the deposits to change the pore geometry.

\begin{figure}[htbp]
\centering
\includegraphics[width=\textwidth]{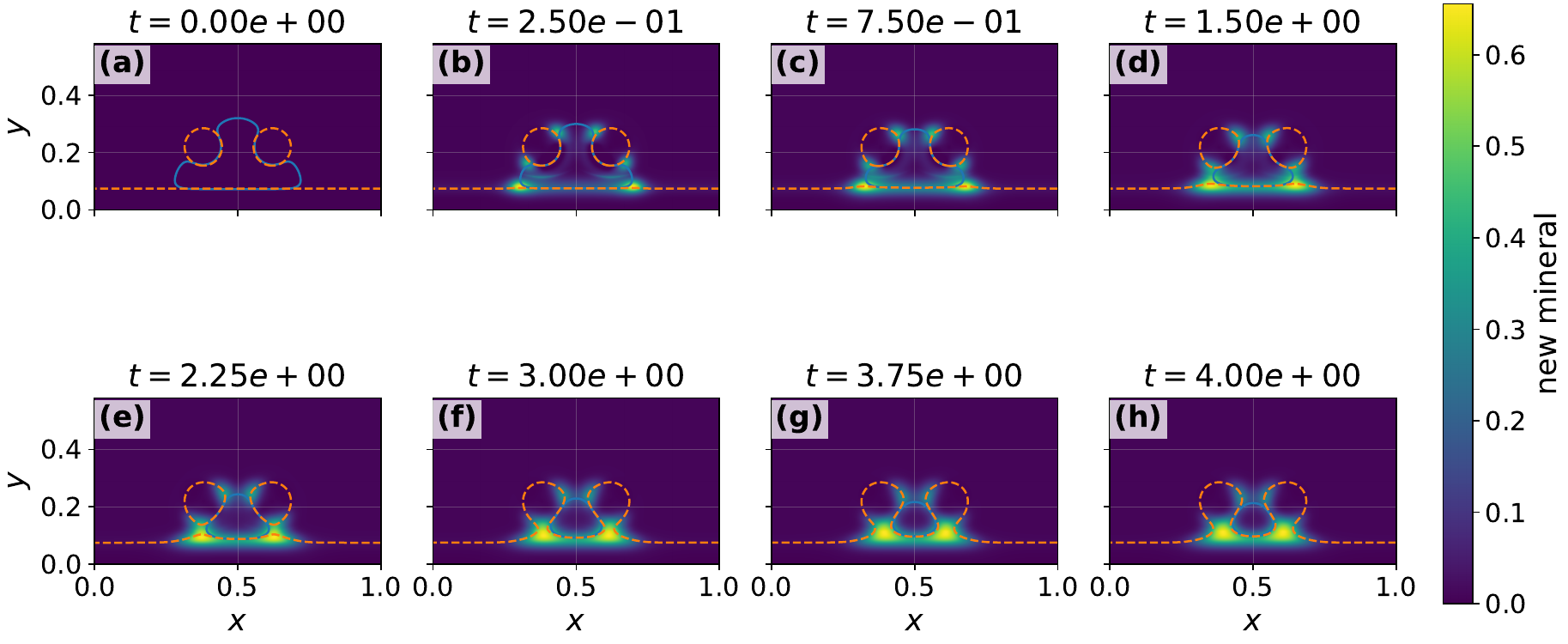}
\caption{Mineral growth and pore clogging between two grains on a substrate, up to \(t=4\). Colour: newly formed mineral; solid line: liquid--gas interface; dashed lines: mineral contour \(\varphi_3=0.5\) (grains, substrate, and deposits).}
\label{fig:pore_interfaces}
\end{figure}

\begin{figure}[htbp]
\centering
\includegraphics[width=.62\textwidth]{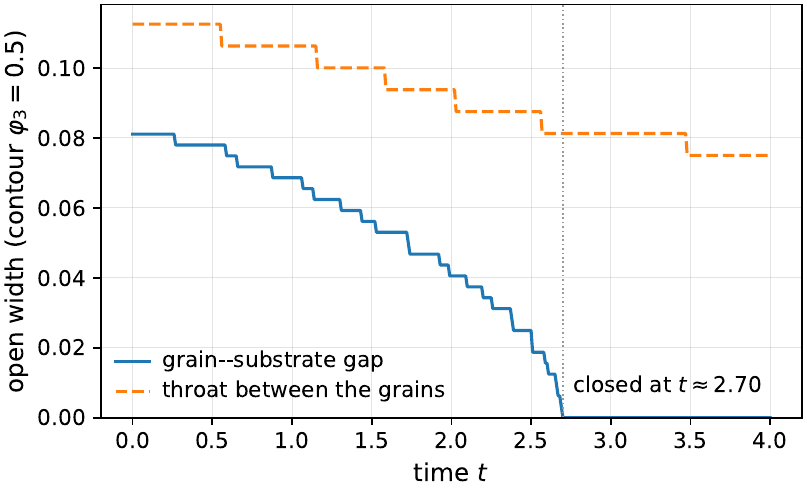}
\caption{Open widths of the pore on the mineral contour \(\varphi_3=0.5\): smallest gap between a grain and the substrate, and smallest width of the throat between the grains \eqref{eq:pore_closure}. The dotted line marks the time at which a grain is joined to the substrate.}
\label{fig:pore_closure}
\end{figure}

As the bridge evaporates, its shape is controlled by the solid (Figure~\ref{fig:pore_interfaces}). The meniscus between the grains stays pinned at the top of the throat. The outer parts of the bridge retreat towards the grains, and the liquid collects in the space below them. Mineral forms where the liquid--gas interface meets a solid, as in Section~\ref{subsec:test_2}. Most of it forms at the contact lines on the substrate, and less at the pinned contact lines on the grains. The deposits on the substrate grow upwards below the grains and close the gap between each grain and the substrate at an increasing rate (Figure~\ref{fig:pore_closure}). At \(t\approx2.7\), they join both grains to the substrate, and the openings on both sides of the pore are clogged. By then, \(58\%\) of the salt has precipitated (\(74\%\) at \(t=4\)), and the liquid area has fallen to \(33\%\) of its initial value.

Clogging is selective. By the time of closure, the throat between the grains has narrowed by only \(28\%\), from \(0.113\) to \(0.081\). It narrows to \(0.075\) by \(t=4\) and stays open. The remaining brine is therefore trapped in a pocket below the grains, which connects to the gas only through the throat. In this geometry, the pore clogs beside the grains, where the contact lines sit, and not at the narrowest point between them.

In a diffuse-interface model, clogging means that the mineral contour \(\varphi_3=0.5\) becomes connected. The contour stays connected until the end of the run, while the precipitated area keeps growing. This change of topology requires no special treatment: no solid boundary is tracked, and no clogging criterion is imposed. Over this long run, the energy balance still closes to within \(0.2\%\) of \(E_h(0)\), all parts of the dissipation remain positive, and \(E_h-W_{\mathrm{con}}-W_{\mathrm{bdry}}\) does not increase in any time step.

%--------------------------------------------------------------------
\subsection{Accuracy and comparison with the asymptotics} \label{subsec:accuracy}
%--------------------------------------------------------------------

The computed interfaces agree with the inner solution and the velocity law of Section~\ref{sec:sharp_interface_asymptotics}. The interface width lies within \(3\%\) of its equilibrium value, and the velocity law holds to within \(2\%\) of its capillary part, without fitted parameters (\ref{subsec:supplementary}). At fixed \(\lambda/\Delta x\), the results converge as \(\lambda\to0\) (\ref{subsec:lambda_limit}). The precipitated area and the distance from the zero-evaporation salt fraction are essentially independent of \(\lambda\). The liquid loss carries a first-order error in \(\lambda\), which at the production value \(\lambda=0.018\) amounts to \(4\%\) of the liquid area and arises almost entirely in the initial transient. For the test of Section~\ref{subsec:test_2}, the production grid and time step reproduce the liquid area and the energy of the finest computations to within \(0.25\%\) (\ref{subsec:disc_convergence}). The precipitated area is the most sensitive quantity. It differs by \(3.5\%\) from the finest grid and by \(6.5\%\) from the smallest time step. This is expected, because precipitation is concentrated near the contact lines and depends quadratically on the supersaturation, so it amplifies small errors in the salt fraction. The observed temporal order is close to one for the liquid area and approaches one from below for the precipitated area, as expected for the semi-implicit scheme. Table~\ref{tab:verification_summary} summarizes the theoretical predictions and how each was tested.

{\renewcommand{\arraystretch}{1.25}
\begin{longtable}{p{3.5cm}p{4.8cm}p{6.0cm}}
\caption{Summary of the numerical verification of the theoretical properties
derived for the proposed ternary phase-field model.}
\label{tab:verification_summary}
\\
\hline
\textbf{Analytical prediction}
&
\textbf{Derived in}
&
\textbf{Numerical verification}
\\
\hline
\endfirsthead

\multicolumn{3}{l}{\tablename\ \thetable\ -- continued from previous page}\\
\hline
\textbf{Analytical prediction}
&
\textbf{Derived in}
&
\textbf{Numerical verification}
\\
\hline
\endhead

\hline
\multicolumn{3}{r}{continued on next page}\\
\endfoot

\hline
\endlastfoot

Young angle at a diffuse triple junction
&
Triple-junction balance and Young relation
(Section~\ref{subsec:triple_asymptotics},
\ref{subsec:diffuse_triple_junction})
&
The contact angle relaxes from \(120^\circ\) to \(\CAthetafinal^\circ\) and from \(60^\circ\) to \(89.84^\circ\). For six radii, \(\lambda/R=0.044\)--\(0.117\), all final angles lie within \(0.36^\circ\) of \(\theta_Y=90^\circ\) (Figure~\ref{fig:contact_angle_relaxation}). Only the flat-substrate (Young) case is tested.
\\

Thermodynamic consistency
&
Monotone decay of the reduced free energy
(Theorem~\ref{thm:tc_reduced})
&
Closed system (contact angle): the free-energy change equals the accumulated dissipation (residual \(<10^{-4}E_h(0)\)). Open system (precipitation): the balance closes with the reservoir work (residual \(0.1\%\)), \(E_h-W_{\mathrm{con}}-W_{\mathrm{bdry}}\) never increases, and all dissipation channels stay positive. The constraint holds to round-off (Figures~\ref{fig:precip_diagnostics} and~\ref{fig:energy_law}). Without precipitation, \(W_{\mathrm{con}}=0\) and the balance closes with the reservoir work alone (residual \(0.03\%\), Figure~\ref{fig:evap_vs_precip}).
\\

End of evaporation (Raoult--Kelvin)
&
Raoult and Kelvin terms of the affinity \eqref{eq:tc_affinities}; zero of the velocity law (Proposition~\ref{prop:tc_sharp}); zero-evaporation salt fraction \eqref{eq:arrest_composition}
&
Measured interfacial salt fraction agrees with the parameter-free zero-evaporation salt fraction at six humidities, within \(0.0012\); with precipitation switched off, the interfacial salt fraction approaches the same value (within \(0.0017\) at \(t=0.5\)); the agreement persists as \(\lambda\to0\) (Figure~\ref{fig:raoult_kelvin_arrest}).
\\

Evaporation rate
&
Linearized Hertz--Knudsen law \eqref{ES2-24}; vapour transport
&
Rate linear in the undersaturation (\(R^2=0.9999\)); kinetic and transient-diffusion resistances in series (\(R^2=0.980\)), crossover at \(D_v^\ast\approx0.023\)
(Figure~\ref{fig:evaporation_rate}).
\\

Evaporation--precipitation coupling
&
Exchange model
(Section~\ref{sec:phasefield})
&
Evaporation concentrates the brine until the interface reaches its zero-evaporation salt fraction; mineral grows at the contact lines (Figures~\ref{fig:precip_interfaces} and~\ref{fig:precip_diagnostics}).
\\

Pore-scale mineral growth
&
Diffuse-interface evolution on evolving geometries
&
Mineral grows from the contact lines; the deposits join the grains to the substrate at \(t\approx2.7\), clogging the pore openings beside the grains, while the throat between the grains narrows by \(28\%\) up to closure (Figures~\ref{fig:pore_interfaces} and~\ref{fig:pore_closure}).
\\

Interface profile and width
&
Pairwise inner profile and \(w_{10-90}=2\ln9\,\lambda/k\)
(Lemma~\ref{lem:monotone_profile})
&
Profiles for three \(\lambda\) collapse onto the predicted shape; width \(3.19\lambda\) against \(3.11\lambda\) predicted (Figure~\ref{fig:profile_collapse}).
\\

Interface velocity law
&
Curvature- and reaction-driven velocity
(Proposition~\ref{prop:tc_sharp})
&
RMS deviation \(1.5\%\) of the capillary term (\(31\%\) of the net velocity, which is a small difference of two large terms), no fitted parameter (Figure~\ref{fig:interface_velocity}).
\\

Discretization and interface thickness
&
Mesh and time-step refinement at fixed \(\lambda\); \(\lambda\to0\) at fixed \(\lambda/\Delta x\)
(Appendices~\ref{subsec:disc_convergence} and~\ref{subsec:lambda_limit})
&
Production grid within \(3.5\%\) of the finest grid, production time step within \(6.5\%\) of the smallest (precipitated area); observed temporal order \(0.56\)--\(0.76\) (precipitate) and \(1.2\) (liquid area); as \(\lambda\to0\), precipitated area and distance from \(\chi^\ast\) independent of \(\lambda\), liquid loss with an \(\mathcal O(\lambda)\) error of \(4\%\) of the area at \(\lambda=0.018\) (Figures~\ref{fig:mesh_convergence}, \ref{fig:time_step_convergence}, and~\ref{fig:lambda_limit}).
\\

\end{longtable}
}

%-----------------------------------------------------------------------
%-----------------------------------------------------------------------
\section{Conclusions}\label{sec:conclusion}
%-----------------------------------------------------------------------
%-----------------------------------------------------------------------
We have derived a constrained ternary Allen--Cahn model for evaporation-induced salt precipitation from a sharp-interface formulation of the coupled mass, momentum, component, and energy balances. Following \citet{zendehroud2026combined}, every change of phase composition is a pairwise Onsager exchange driven by differences of chemical potentials derived from a single free energy. We extended this structure by distinguishing water in the brine from vapour in the gas, so that evaporation responds to the humidity and to vapour transport, and by including substrates and moving contact lines. Capillary, chemical, and reaction work are balanced exactly in the full model (Proposition~\ref{prop:formal_energy_balance}), and the reduced, diffusion-dominated model is thermodynamically consistent with reactions active (Theorem~\ref{thm:tc_reduced}). Matched asymptotic expansions recover the sharp-interface problem, including the Young--Neumann condition and the interface velocity laws. They also link the Onsager coefficients to linearized Hertz--Knudsen evaporation and quadratic mass-action precipitation.

A finite-volume scheme in exchange form confirms these results for the reduced model (Table~\ref{tab:verification_summary}). The scheme preserves the phase-fraction constraint and the salt inventory to round-off, and the discrete energy balance closes in both closed and open systems. The contact angle relaxes to the Young angle from both sides, and the computed interfaces agree with the asymptotic predictions without fitted parameters. As the interface thickness tends to zero at fixed resolution, the precipitated area and the zero-evaporation salt fraction do not change, and the liquid loss converges linearly. Evaporation stops at the salt content predicted by the Raoult and Kelvin terms of the free energy, and its rate follows the Hertz--Knudsen law, with vapour transport acting as a resistance in series. In the coupled process, mineral forms mainly at the contact lines, and in a pore between two grains the deposits grow until they clog the pore openings beside the grains, while the throat between them stays open.

\paragraph{\bf Limitations}
The computations use the reduced model only, and thermodynamic consistency in the strict sense holds only for this model; in the full model, the conversion of fluid into mineral and the coupling to heat remain outside the dissipation structure. The sharp-interface limit is formal, and the computations are verified against the model's own predictions, since comparable experimental or sharp-interface reference data are not yet available. The equal well depths required for an exact pairwise reduction restrict the model to neutral wetting, and the quadratic salt energy keeps the brine physical only for a sufficiently large \(a_c\) \eqref{eq:ac_bound}. Finally, the weak dependence on \(\lambda\) requires a salt diffusivity larger than in real brines, and in the nondimensional parameters used here the Kelvin effect is stronger than for a macroscopic droplet. At the interface thickness used, the liquid loss carries a first-order error in \(\lambda\) of about \(4\%\) of the liquid area, which arises in the initial transient.

\paragraph{\bf Future work}
The most immediate step is to solve the full flow- and heat-coupled model and to test whether the conclusions of the reduced model persist. On the analytical side, the asymptotic analysis should resolve the salt-enriched layer at the evaporating interface, so that the velocity law also holds at larger interface P\'eclet numbers, and be extended towards a rigorous convergence result. On the numerical side, a discrete energy inequality for the scheme, a \(\lambda\to0\) study at several resolutions, and refinement studies for all benchmarks would strengthen the verification. An ideal-solution salt energy would bound the salt fraction for any \(a_c\), and phase-dependent gradient coefficients or the interpolation functions of \citet{folch2005quantitative} would allow general wettability (Remark~\ref{rem:modelling_choices}). Finally, an extension to three dimensions would allow comparison with experiments and with pore-scale reference simulations of evaporation-induced precipitation.

%========================================================================
%========================================================================
\section*{CRediT authorship contribution statement}
{\bf Tufan Ghosh:} Conceptualization, Methodology, Investigation, Formal analysis, Visualization, Validation, Software, Data curation, Writing -- original draft, Writing -- review \& editing. {\bf Christian Rohde:} Conceptualization, Methodology, Validation, Formal analysis, Writing -- review \& editing, Funding acquisition. {\bf Rainer Helmig:} Conceptualization, Methodology, Formal analysis, Writing -- review \& editing, Funding acquisition, Supervision.

\section*{Declaration of competing interest}
The authors declare that they have no known competing financial interests or personal relationships that could have appeared to influence the work reported in this article.

\section*{Funding}
We acknowledge funding by the Deutsche Forschungsgemeinschaft (DFG, German Research Foundation), within the framework of the Collaborative Research Centre ``Interface-Driven Multi-Field Processes in Porous Media'' (SFB 1313, Project Number 327154368). Open Access funding enabled and organized by Project DEAL.

\section*{Data availability}
The code, the simulation results, and the figure data underlying this article are openly available in DaRUS at \url{https://doi.org/10.18419/DARUS-6879} \citep{Ghosh_DaRUS2026}. The code is also maintained at \url{https://github.com/tufu0321/tpf_evaporation_salt_precipitation}; the results in this article were obtained with release v1.4.0.

%========================================================================
%========================================================================
\appendix
%========================================================================
%========================================================================
\section{Details of the sharp-interface asymptotics}
\label{app:sharp_interface_asymptotics}
%========================================================================
%========================================================================

This appendix records the main order-by-order calculations underlying Section~\ref{sec:sharp_interface_asymptotics}. The purpose is to keep the main text concise while preserving the formal matched asymptotic derivation of the interface profiles, velocity laws, jump conditions, and triple-junction angle relation. As in Section~\ref{sec:sharp_interface_asymptotics}, \(\lambda=\zeta L\) with a fixed reference length \(L\).

%========================================================================
\subsection{Outer expansions}
%========================================================================

The outer expansion of the phase vector is
\begin{equation}
\varPhi^{\rm out}
=
\sum_{k=0}^{\infty}\zeta^k\varPhi_k^{\rm out}
=
\left(
\sum_{k=0}^{\infty}\zeta^k\varphi^{\rm out}_{1,k},
\sum_{k=0}^{\infty}\zeta^k\varphi^{\rm out}_{2,k},
\sum_{k=0}^{\infty}\zeta^k\varphi^{\rm out}_{3,k}
\right)^\top .
\label{eq:app_outer_expansion}
\end{equation}
The leading-order phase-field equation gives
\begin{equation}
\sum_{j\neq i}
\left(
\partial_{\varphi_i}-\partial_{\varphi_j}
\right)
W(\varPhi^{\rm out}_0)=0,
\qquad i=1,2,3.
\label{eq:app_outer_stationarity}
\end{equation}
The stable outer states are
\begin{equation}
\varPhi^{\rm out}_0
\in
\{(1,0,0)^\top,(0,1,0)^\top,(0,0,1)^\top\}.
\label{eq:app_outer_pure_states}
\end{equation}
Mixed critical points such as \((1/2,1/2,0)\) and \((1/3,1/3,1/3)\) are not selected as stable bulk states.

For \(\varPhi^{\rm out}_0=(1,0,0)^\top\), one obtains the liquid equations in \(\Omega_\ell^0(t)\). For \(\varPhi^{\rm out}_0=(0,1,0)^\top\), one obtains the gas equations. For \(\varPhi^{\rm out}_0=(0,0,1)^\top\), one obtains the stationary mineral phase with heat conduction. These equations are listed in Section~\ref{sec:sharp_interface_asymptotics}.

%========================================================================
\subsection{Inner phase-field expansions}
%========================================================================

Near an interface \(\Gamma_{ij}^0(t)\), the inner expansion is
\begin{equation}
\varPhi^{\rm in}
=
\sum_{k=0}^{\infty}\zeta^k\varPhi_k^{\rm in}.
\label{eq:app_inner_expansion}
\end{equation}
Near a pairwise interface, the leading-order mixture density entering the first-order equations is the mixture rule of Section~\ref{subsec:diff-mass-species} evaluated on the pairwise profile, e.g.\ near \(\Gamma_{\ell g}^0(t)\), \(\rho_0^{\rm in}(z)=\varphi_{\ell,0}^{\rm in}(z)\rho_\ell+\varphi_{g,0}^{\rm in}(z)\rho_g\), and analogously on the other two interfaces.

Since the same heteroclinic profile recurs on all three pairwise interfaces
(with \(\delta_{ij}\) in place of \(\delta_{\ell g}\)), it is convenient to
record the moment integrals needed for every solvability calculation once.

\begin{lemma}[Profile moments]
\label{lem:app_profile_moments}
Let \(\phi(z)=\bigl[1+\exp(\sqrt{\delta_{ij}}\,z/L)\bigr]^{-1}\) be the
monotone profile of Lemma~\ref{lem:monotone_profile} on the edge
\(\{\varphi_i+\varphi_j=1\}\), and let \(\rho(z)=\rho_i\phi(z)+\rho_j(1-\phi(z))\)
be the corresponding mixture density. Then
\begin{align}
\int_{-\infty}^{\infty}\bigl(\partial_z\phi\bigr)^2\,dz
&=
\frac{\sqrt{\delta_{ij}}}{6L},
\label{eq:app_moment_grad2}
\\
\int_{-\infty}^{\infty}\rho(z)\bigl(\partial_z\phi\bigr)^2\,dz
&=
\frac{(\rho_i+\rho_j)\sqrt{\delta_{ij}}}{12L},
\label{eq:app_moment_rho_grad2}
\\
\int_{-\infty}^{\infty}\phi(1-\phi)\,\partial_z\phi\,dz
&=
-\frac16.
\label{eq:app_moment_source}
\end{align}
\end{lemma}

\begin{proof}
Write \(k=\sqrt{\delta_{ij}}/L\), so that \(\partial_z\phi=-k\phi(1-\phi)\)
by \eqref{eq:app_lg_profile_first_order}. Substituting \(u=\phi(z)\)
(monotonically decreasing from \(1\) to \(0\) as \(z\) runs from \(-\infty\)
to \(\infty\), with \(dz=-du/[k u(1-u)]\)) converts each integral into a Beta
integral in \(u\):
\[
\int_{-\infty}^{\infty}\phi^m(1-\phi)^n\,dz
=
\frac1k\int_0^1 u^{m-1}(1-u)^{n-1}\,du,
\qquad m,n\geq 1.
\]
For \eqref{eq:app_moment_grad2}, \((\partial_z\phi)^2=k^2\phi^2(1-\phi)^2\),
so with \(m=n=2\),
\(\int\phi^2(1-\phi)^2\,dz=k^{-1}\int_0^1 u(1-u)\,du=1/(6k)\), giving
\(\int(\partial_z\phi)^2\,dz=k^2/(6k)=k/6=\sqrt{\delta_{ij}}/(6L)\).

For \eqref{eq:app_moment_rho_grad2}, write
\(\rho(z)=\rho_j+(\rho_i-\rho_j)\phi(z)\), so
\(\rho(\partial_z\phi)^2=k^2\bigl[\rho_j\phi^2(1-\phi)^2+(\rho_i-\rho_j)\phi^3(1-\phi)^2\bigr]\).
The first bracket integrates to \(1/(6k)\) as above; for the second,
\(m=3,n=2\) gives \(\int\phi^3(1-\phi)^2\,dz=k^{-1}\int_0^1 u^2(1-u)\,du=k^{-1}(1/3-1/4)=1/(12k)\).
Hence
\(\int\rho(\partial_z\phi)^2\,dz=k^2\bigl[\rho_j/(6k)+(\rho_i-\rho_j)/(12k)\bigr]=k(\rho_i+\rho_j)/12=(\rho_i+\rho_j)\sqrt{\delta_{ij}}/(12L)\).

For \eqref{eq:app_moment_source}, \(\phi(1-\phi)\partial_z\phi=\phi(1-\phi)\,d\phi\), so
\(\int\phi(1-\phi)\partial_z\phi\,dz=\int_1^0 u(1-u)\,du=-1/6\).
\end{proof}

\begin{lemma}[Geodesic characterization of pairwise surface tensions]
\label{lem:surface_tension_geodesic}
Let
\begin{equation}
\sigma_{\ell g}
=
\inf_{\substack{\mathcal P\in C^1\\
\mathcal P(-1)=\be_1,\ \mathcal P(1)=\be_2}}
\sqrt2\int_{-1}^{1}
\sqrt{W(\mathcal P(s))}\,|\mathcal P'(s)|\,ds .
\label{eq:app_surface_tension_geodesic}
\end{equation}
If \(\mathcal P_{\ell g}\) is a minimizing path connecting \(\be_1\) to \(\be_2\), then there exists a smooth increasing function
\(\varkappa:\mathbb R\to(-1,1)\) such that
\[
\Psi_{\ell g}(z)=\mathcal P_{\ell g}(\varkappa(z))
\]
solves the one-dimensional profile equation and satisfies
\[
\Psi_{\ell g}(z)\to\be_1\quad\text{as }z\to-\infty,
\qquad
\Psi_{\ell g}(z)\to\be_2\quad\text{as }z\to+\infty.
\]
Moreover,
\[
|\partial_z\Psi_{\ell g}|^2
=
\frac{2}{L^2}W(\Psi_{\ell g}),
\qquad
\sigma_{\ell g}
=
L\int_{-\infty}^{+\infty}
|\partial_z\Psi_{\ell g}(z)|^2\,dz .
\]
The analogous characterization holds for \(\sigma_{\ell m}\) and \(\sigma_{gm}\).
\end{lemma}

This variational characterization is standard \citep{caginalp1986stefan,pego1989front}, and we do not prove it here. On the edge \(\{\varphi_\ell+\varphi_g=1\}\), \(W\) reduces to \(\delta_{\ell g}P(\varphi_\ell)\), and the minimizing path is the heteroclinic profile of Lemma~\ref{lem:monotone_profile}. Consequently \(\Psi_{\ell g}=\varphi_{\ell,0}^{\rm in}\), and the surface tension has the closed form
\begin{equation}
\sigma_{\ell g}
=
2L\int_{-\infty}^{\infty}\bigl(\partial_z\varphi_{\ell,0}^{\rm in}\bigr)^2\,dz
=
\frac{\sqrt{\delta_{\ell g}}}{3},
\label{eq:app_surface_tension_closed_form}
\end{equation}
using \eqref{eq:app_moment_grad2}, and analogously
\(\sigma_{\ell m}=\sqrt{\delta_{\ell m}}/3\) and
\(\sigma_{gm}=\sqrt{\delta_{gm}}/3\), in units of the capillary coefficient \(\omega\) (i.e.\ \(\sigma_{ij}=\omega\sqrt{\delta_{ij}}/3=\omega k_{ij}/3\)).
The factor \(L\) cancels, because the inner energy density is \(W/L+\tfrac L2|\partial_z\varPhi|^2\) and equipartition gives \(|\partial_z\varPhi|^2=2W/L^2\) on the profile. The closed form \eqref{eq:app_surface_tension_closed_form} connects the phase-field parameters \(\omega\) and \(c_i\) to the surface tensions of Section~\ref{sec:sharpinterface}. The pairwise velocity laws below use only Lemma~\ref{lem:app_profile_moments}; the closed form is needed in the triple-junction proof (\ref{app:tj_expansion}) to identify the transverse energy integrals with the \(\sigma_{ij}\).

%%%%%%%%%%%%%%%%%%%%%%%%%%%%%%%%%%%%%
\subsubsection{Liquid--gas interface}
%%%%%%%%%%%%%%%%%%%%%%%%%%%%%%%%%%%%%

Near \(\Gamma_{\ell g}^0(t)\), one has \(\varphi_3^{\rm in}=0\) at leading order. The \(O(\zeta^{-2})\) terms in the phase-field equation reduce to
\begin{equation}
L^2\partial_z^2\varphi_{\ell,0}^{\rm in}
-
\tfrac12\delta_{\ell g}P'(\varphi_{\ell,0}^{\rm in})
=0,
\qquad
\delta_{\ell g}=c_1+c_2,
\quad
P(\varphi)=\varphi^2(1-\varphi)^2.
\label{eq:app_lg_profile_ode}
\end{equation}
Equivalently,
\begin{equation}
\partial_z\varphi_{\ell,0}^{\rm in}
=
-\frac{\sqrt{\delta_{\ell g}}}{L}
\varphi_{\ell,0}^{\rm in}
(1-\varphi_{\ell,0}^{\rm in}),
\qquad
\varphi_{\ell,0}^{\rm in}(0)=\frac12.
\label{eq:app_lg_profile_first_order}
\end{equation}
Thus
\begin{align}
\varphi_{\ell,0}^{\rm in}(z)
&=
\frac{1}{1+\exp(\sqrt{\delta_{\ell g}}z/L)},\\
\varphi_{g,0}^{\rm in}(z)
&=
1-\varphi_{\ell,0}^{\rm in}(z)
=
\frac{1}{1+\exp(-\sqrt{\delta_{\ell g}}z/L)}.
\end{align}

At order \(O(\zeta^{-1})\), the first correction is determined by the exchange law \eqref{eq:pf_phase_equations}. We treat a general pairwise interface $\Gamma_{ij}^0$, $k\notin\{i,j\}$, and write $\phi_0=\varphi_{i,0}^{\rm in}$, with $x=\zeta z$ the signed distance increasing from phase $i$ into phase $j$ and $k_{ij}=\sqrt{\delta_{ij}}$, so that $\partial_x\phi_0=-(k_{ij}/\lambda)\phi_0(1-\phi_0)$.

\emph{Step 1 (edge equation).} Subtract the $j$-equation of \eqref{eq:pf_phase_equations} from the $i$-equation and halve. The coefficients $H_{ik},H_{jk}$ act on the inactive phase $k$, and their contributions are negligible: $K_{ik},K_{jk}\propto|\varphi_k|$, and there is no capillary exchange with the mineral. With $d_{ij}=2\eta_i+\mathcal A_{ij}$ and the affinity $\mathcal A_{ij}$ of \eqref{eq:tc_pair_affinity}, one obtains
\begin{equation}
\rho\,D_t\phi
=
-\Bigl(H^{\rm cap}_{ij}+\frac{K_{ij}}{\lambda^2}\Bigr)\bigl(2\eta_i+\mathcal A_{ij}\bigr)
=
-\frac{\iota_{ij}+\beta_{ij}\phi(1-\phi)}{\tau\lambda}\Bigl(\eta_i+\tfrac12\mathcal A_{ij}\Bigr),
\qquad
\beta_{ij}=2\tau k_{ij}\ell_{ij},
\label{eq:app_lg_first_order}
\end{equation}
where $K_{ij}=\lambda k_{ij}\phi(1-\phi)\ell_{ij}$ has been used, and $\iota_{\ell g}=1$, $\iota_{\ell m}=0$ indicate whether a capillary channel is present. For $\beta_{ij}=0$ and with the chemistry replaced by a prescribed source, \eqref{eq:app_lg_first_order} is the edge equation of the capillary flow \eqref{eq:pf_capillary_ac}. The gas--mineral edge carries no exchange at all.

\emph{Step 2 (weighted moment).} For the monotone profile and $\rho=\rho_j+(\rho_i-\rho_j)\phi_0$,
\begin{equation}
\int_{\mathbb R}\frac{\rho\,(\partial_x\phi_0)^2}{\iota+\beta\phi_0(1-\phi_0)}\,dx
=
\frac{k_{ij}}{\lambda}\,\bar\rho_{ij}\,J_\iota(\beta),
\qquad
J_1=J,\quad J_0(\beta)=\frac1\beta,
\qquad
\bar\rho_{ij}=\frac{\rho_i+\rho_j}{2}.
\label{eq:app_tc_moment}
\end{equation}
Indeed, with $u=\phi_0$ and $dx=-\lambda\,du/[k_{ij}u(1-u)]$, the integral equals $(k_{ij}/\lambda)\int_0^1\rho(u)\,w(u)\,du$ with $w(u)=u(1-u)/(\iota+\beta u(1-u))$. Since $w(u)=w(1-u)$, $\int_0^1u\,w\,du=\tfrac12\int_0^1w\,du$, so $\rho$ enters only through $\bar\rho_{ij}$. For the closed form in \eqref{eq:tc_enhancement}, write $J=\beta^{-1}(1-I_0)$ with $I_0=\int_0^1du/(1+\beta u(1-u))$. With $s=u-\tfrac12$ and $r^2=(\beta+4)/(4\beta)$, $I_0=\beta^{-1}\int_{-1/2}^{1/2}ds/(r^2-s^2)=\tfrac{2}{\beta r}\operatorname{artanh}\tfrac{1}{2r}=\tfrac{4}{\sqrt{\beta(\beta+4)}}\operatorname{artanh}\sqrt{\beta/(\beta+4)}$. For $\beta=0$, \eqref{eq:app_tc_moment} reduces to \eqref{eq:app_moment_rho_grad2}.

\emph{Step 3 (solvability).} Divide \eqref{eq:app_lg_first_order} by its mobility and expand, with $D_t\phi_0=-V_{ij}\,\partial_x\phi_0$ and the relative normal velocity $V_{\ell g}=\nu^n_{\ell g}-{\bf v}_g\cdot\bn_{\ell g}$, $V_{\ell m}=\nu^n_{\ell m}$, $V_{gm}=\nu^n_{gm}$. The linearized operator is self-adjoint with kernel spanned by $\partial_x\phi_0$. The mobility weights only the time-derivative term. The curvature contribution of $\eta_i$ is $-\omega\lambda\,\mathcal H_{ij}\,\partial_x\phi_0$, with moment $\int(\partial_x\phi_0)^2dx=k_{ij}/(6\lambda)$ by \eqref{eq:app_moment_grad2}. The tilt contributes $\tfrac12\mathcal A_{ij}\int\partial_x\phi_0\,dx=-\tfrac12\mathcal A_{ij}$. Orthogonality of the first-order right-hand side to $\partial_x\phi_0$ therefore gives
\begin{equation}
\tau k_{ij}\,\bar\rho_{ij}\,J_\iota(\beta_{ij})\,V_{ij}
=
-\frac{\omega k_{ij}}{6}\,\mathcal H_{ij}
-\frac12\,\mathcal A_{ij}.
\label{eq:app_lg_solvability_reduced}
\end{equation}
Dividing by $\tau k_{ij}J_\iota(\beta_{ij})$ gives \eqref{eq:lg_solvability_velocity_law} for the liquid--gas edge ($\iota=1$). For the liquid--mineral edge ($\iota=0$, $J_0=1/\beta$) it gives $\bar\rho\,V=-\tfrac{\beta}{6}\bigl[(\omega/\tau)\mathcal H+3\mathcal A_c/(\tau k)\bigr]=-\ell_c\bigl[\sigma_{\ell m}\mathcal H+\mathcal A_c\bigr]$, which is \eqref{eq:asymptotic_velocity_lm}. For $\beta\to\infty$, $J(\beta)=\beta^{-1}-2\beta^{-2}\ln\beta+\mathcal O(\beta^{-2})$, so $\mathcal E(\beta)\,3/(\tau k)\to\ell$, which recovers the pointwise rates \eqref{eq:tc_recovery}.

%%%%%%%%%%%%%%%%%%%%%%%%%%%%%%%%%%%%%%%%%%%%%%%%%%%%%%%%%%%
\subsubsection{Liquid--mineral and gas--mineral interfaces}
%%%%%%%%%%%%%%%%%%%%%%%%%%%%%%%%%%%%%%%%%%%%%%%%%%%%%%%%%%%

Near \(\Gamma_{\ell m}^0(t)\), the inactive gas phase vanishes at leading order. With
\(\delta_{\ell m}=c_1+c_3\), the leading profile is
\begin{align}
\varphi_{m,0}^{\rm in}(z)
&=
\frac{1}{1+\exp(\sqrt{\delta_{\ell m}}z/L)},\\
\varphi_{\ell,0}^{\rm in}(z)
&=
1-\varphi_{m,0}^{\rm in}(z).
\end{align}
Near \(\Gamma_{gm}^0(t)\), the inactive liquid phase vanishes. With
\(\delta_{gm}=c_2+c_3\), the leading profile is
\begin{align}
\varphi_{g,0}^{\rm in}(z)
&=
\frac{1}{1+\exp(\sqrt{\delta_{gm}}z/L)},\\
\varphi_{m,0}^{\rm in}(z)
&=
1-\varphi_{g,0}^{\rm in}(z).
\end{align}
The mineral phase is stationary (\({\bf v}_m=\mathbf 0\)). Steps~1--3 apply to the liquid--mineral edge with \(\rho_j=\rho_m^\ast\), affinity \(\mathcal A_c\) and \(\iota=0\) (no capillary exchange with the crystal), which gives \eqref{eq:asymptotic_velocity_lm}. On the gas--mineral edge no exchange is active, so \(\varphi_{3}\) is stationary to all orders and \(\nu_{gm}^n=0\), consistent with the salt jump condition \eqref{eq:asymptotic_gm_stationary}.

%========================================================================
\subsection{Inner mass and component balances}
%========================================================================

%%%%%%%%%%%%%%%%%%%%%%%%%%%%%%%%%%%%%
\subsubsection{Liquid--gas interface}
%%%%%%%%%%%%%%%%%%%%%%%%%%%%%%%%%%%%%

The \(O(\zeta^{-1})\) terms in the total mass balance near \(\Gamma_{\ell g}^0(t)\) read
\begin{equation}
\nu_{\ell g}^{n}
\partial_z
\left(
\varphi_{\ell,0}^{\rm in}\rho_\ell+
\varphi_{g,0}^{\rm in}\rho_g
\right)
-
\partial_z
\left[
\left(
\varphi_{\ell,0}^{\rm in}\rho_\ell+
\varphi_{g,0}^{\rm in}\rho_g
\right)
{\bf v}_0^{\rm in}
\right]\cdot\bn_{\ell g}
=0.
\end{equation}
Integration with respect to \(z\) and matching yield
\begin{equation}
\nu_{\ell g}^{n}(\rho_g-\rho_\ell)
=
(\rho_g{\bf v}_g-\rho_\ell{\bf v}_\ell)\cdot\bn_{\ell g}.
\label{eq:app_lg_mass_jump}
\end{equation}

For dissolved salt, the leading \(O(\zeta^{-2})\) equation implies
\begin{equation}
\partial_z
\left(
D_\ell^c\rho_\ell\varphi_{\ell,0}^{\rm in}
\partial_z\chi_{\ell,0}^{c,\rm in}
\right)=0,
\qquad
\partial_z\chi_{\ell,0}^{c,\rm in}=0.
\end{equation}
The next order gives
\begin{equation}
\rho_\ell\chi_\ell^c\nu_{\ell g}^{n}
=
\left(
\rho_\ell\chi_\ell^c{\bf v}_\ell
-
D_\ell^c\rho_\ell\nabla\chi_\ell^c
\right)\cdot\bn_{\ell g}.
\label{eq:app_lg_salt_jump}
\end{equation}

For the water/vapour component, the leading normal derivative vanishes,
\[
\partial_z\chi_0^{v,\rm in}=0,
\]
and the next-order balance gives
\begin{align}
(\rho_\ell\chi_\ell^w-\rho_g\chi_g^v)\nu_{\ell g}^{n}
&=
\Big[
\rho_\ell\chi_\ell^w{\bf v}_\ell
-
D_\ell^w\rho_\ell\nabla\chi_\ell^w
\nonumber\\
&\qquad
-
\bigl(
\rho_g\chi_g^v{\bf v}_g
-
D_g^v\rho_g\nabla\chi_g^v
\bigr)
\Big]\cdot\bn_{\ell g}.
\label{eq:app_lg_water_vapor_jump}
\end{align}

%%%%%%%%%%%%%%%%%%%%%%%%%%%%%%%%%%%%%%%%%
\subsubsection{Liquid--mineral interface}
%%%%%%%%%%%%%%%%%%%%%%%%%%%%%%%%%%%%%%%%%

The total mass balance gives
\begin{equation}
\nu_{\ell m}^{n}(\rho_\ell-\rho_m^\ast)
=
\rho_\ell{\bf v}_\ell\cdot\bn_{\ell m},
\label{eq:app_lm_mass_jump}
\end{equation}
where \({\bf v}_m=\mathbf 0\). The salt/mineral balance yields
\begin{equation}
\left(
\rho_\ell\chi_\ell^c{\bf v}_\ell
-
D_\ell^c\rho_\ell\nabla\chi_\ell^c
\right)\cdot\bn_{\ell m}
=
(\rho_\ell\chi_\ell^c-\rho_m^\ast)\nu_{\ell m}^{n},
\label{eq:app_lm_salt_jump}
\end{equation}
and the water balance gives
\begin{equation}
\rho_\ell\chi_\ell^w\nu_{\ell m}^{n}
=
\left(
\rho_\ell\chi_\ell^w{\bf v}_\ell
-
D_\ell^w\rho_\ell\nabla\chi_\ell^w
\right)\cdot\bn_{\ell m}.
\label{eq:app_lm_water_jump}
\end{equation}

%%%%%%%%%%%%%%%%%%%%%%%%%%%%%%%%%%%%%%
\subsubsection{Gas--mineral interface}
%%%%%%%%%%%%%%%%%%%%%%%%%%%%%%%%%%%%%%

The total mass balance gives
\begin{equation}
\nu_{gm}^{n}(\rho_g-\rho_m^\ast)
=
\rho_g{\bf v}_g\cdot\bn_{gm}.
\label{eq:app_gm_mass_jump}
\end{equation}
The mineral balance implies
\begin{equation}
\rho_m^\ast\nu_{gm}^{n}=0,
\label{eq:app_gm_stationary}
\end{equation}
and the vapour balance yields
\begin{equation}
\rho_g\chi_g^v\nu_{gm}^{n}
=
\left(
\rho_g\chi_g^v{\bf v}_g
-
D_g^v\rho_g\nabla\chi_g^v
\right)\cdot\bn_{gm}.
\label{eq:app_gm_vapor_jump}
\end{equation}

%========================================================================
\subsection{Momentum and energy balances}
%========================================================================

Near \(\Gamma_{\ell m}^0(t)\), the leading \(O(\zeta^{-2})\) terms in the momentum balance imply
\[
\partial_z
\left(
\mu^{\mathrm{vis}}(\varphi_{\ell,0}^{\rm in})
\partial_z{\bf v}_0^{\rm in}\cdot{\bf t}_{\ell m}
\right)=0.
\]
Integration in \(z\), together with matching and the condition \({\bf v}_m=\mathbf 0\), gives
\[
{\bf v}_\ell\cdot{\bf t}_{\ell m}=0.
\]
The same calculation at \(\Gamma_{gm}^0(t)\) gives
\[
{\bf v}_g\cdot{\bf t}_{gm}=0.
\]

Near \(\Gamma_{\ell g}^0(t)\), let \(\bn=\bn_{\ell g}=\nabla d\), \(\kappa=\nabla\cdot\bn\), and write the momentum balance in conservative form with the total stress \(\Sigma=-p_f{\bf I}+\mathcal T_f+\mathbb S_K\). Since \(\varphi_3\equiv0\) on this layer, \(\varphi_f=1\) and the penalization and \(\partial_t\varphi_f\) terms vanish. We expand \(p_f=\zeta^{-1}p_{-1}+p_0+\cdots\) and \(\Sigma=\zeta^{-1}\Sigma_{-1}+\Sigma_0+\cdots\). By equipartition \(|\partial_z\varPhi_0^{\rm in}|^2=2W/L^2\),
\[
\mathbb S_{K,-1}=e(z)\,({\bf I}-\bn\otimes\bn),
\qquad
e:=\omega L|\partial_z\varPhi_0^{\rm in}|^2,
\qquad
\int_{\mathbb R}e\,dz=\sigma_{\ell g},
\]
by \eqref{eq:app_surface_tension_closed_form}, while the chemical part of \(\mathbb S_K\) is \(O(1)\) and tends to \(-\pi_\alpha{\bf I}\) in the bulk phases. The \(O(\zeta^{-1})\) mass balance gives \(\rho_0^{\rm in}({\bf v}_0^{\rm in}\cdot\bn-\nu_{\ell g}^n)=\dot m\), independent of \(z\).

At \(O(\zeta^{-2})\), \(\partial_z(\Sigma_{-1}\bn)=0\); matching gives \(\Sigma_{-1}\bn=0\). Its tangential part yields \(\partial_z({\bf v}_0^{\rm in}\cdot{\bf t}_{\ell g})=0\), i.e.\ \eqref{ES2-14}, and its normal part \(p_{-1}=(2\mu^{\mathrm{vis}}_0+\xi_0)a\) with \(a:=\partial_z({\bf v}_0^{\rm in}\cdot\bn)\). Hence
\[
\Sigma_{-1}=\big(e-2\mu^{\mathrm{vis}}_0a\big)({\bf I}-\bn\otimes\bn).
\]
At \(O(\zeta^{-1})\), using \(\nabla\cdot|_z({\bf I}-\bn\otimes\bn)=-\kappa\bn\),
\[
\partial_z\big[\rho_0^{\rm in}{\bf v}_0^{\rm in}({\bf v}_0^{\rm in}\cdot\bn-\nu_{\ell g}^n)\big]
=\partial_z(\Sigma_0\bn)+\nabla_\Gamma(e-2\mu^{\mathrm{vis}}_0a)-(e-2\mu^{\mathrm{vis}}_0a)\kappa\bn .
\]
Integrating over \(z\in\mathbb R\), matching \(\Sigma_0\to-(p_\alpha+\pi_\alpha){\bf I}+\mathcal T_\alpha\), and using
\[
\int_{\mathbb R}\mu^{\mathrm{vis}}_0a\,dz=\dot m\int_{\mathbb R}\mu^{\mathrm{vis}}_0\,\partial_z\Big(\frac1{\rho_0^{\rm in}}\Big)dz=\dot m\,M_{\ell g},
\qquad
M_{\ell g}=\frac{\mu^{\mathrm{vis}}_g}{\rho_g}-\frac{\mu^{\mathrm{vis}}_\ell}{\rho_\ell}+\frac{(\mu^{\mathrm{vis}}_\ell-\mu^{\mathrm{vis}}_g)\ln(\rho_\ell/\rho_g)}{\rho_\ell-\rho_g},
\]
which follows from the linear interpolation of \(\mu^{\mathrm{vis}}\) and \(\rho\) in \(\varphi_{\ell,0}^{\rm in}\), gives \eqref{eq:asymptotic_lg_stress}. Its normal component follows from \({\bf v}_\alpha\cdot\bn-\nu^n_{\ell g}=\dot m/\rho_\alpha\).

For the energy equation, the leading order near \(\Gamma_{\ell m}^0(t)\) gives
\[
\partial_z(\kappa_0^{\rm in}\partial_z T_0^{\rm in})=0,
\qquad
\partial_zT_0^{\rm in}=0.
\]
Hence
\[
T_\ell=T_m
\qquad\text{on }\Gamma_{\ell m}^0(t).
\]
The next-order balance gives
\begin{equation}
\left(
\rho_\ell u_\ell{\bf v}_\ell
-
\kappa_\ell\nabla T_\ell
+
\kappa_m\nabla T_m
\right)\cdot\bn_{\ell m}
=
(\rho_\ell u_\ell-\rho_m^\ast c_{p,m}T_m)\nu_{\ell m}^{n}.
\label{eq:app_lm_energy_jump}
\end{equation}
Analogously, at \(\Gamma_{gm}^0(t)\),
\[
T_g=T_m,
\]
and
\begin{equation}
\kappa_g\nabla T_g\cdot\bn_{gm}
=
\kappa_m\nabla T_m\cdot\bn_{gm}.
\label{eq:app_gm_heat_flux}
\end{equation}

%========================================================================
\subsection{Triple-junction expansion}\label{app:tj_expansion}
%========================================================================

Near \(P_{\ell gm}(t)\), all three phases are active. Introducing
\[
\mathcal Z=\frac{x-P_{\ell gm}(t)}{\zeta},
\]
we write
\[
\varPhi
=
\varPhi_0^{tj}(\mathcal Z,t)
+
\zeta\varPhi_1^{tj}(\mathcal Z,t)
+
O(\zeta^2).
\]
The leading-order triple-junction problem is
\begin{equation}
\nabla_{\mathcal Z}^2\varPhi_0^{tj}
-
\frac{1}{3L^2}
\left[
3\nabla_\varPhi W(\varPhi_0^{tj})
-
\be(\nabla_\varPhi W(\varPhi_0^{tj})\cdot\be)
\right]
=0,
\qquad
\be=(1,1,1)^\top .
\label{eq:app_tj_leading}
\end{equation}
The profile \(\varPhi_0^{tj}\) is matched to the one-dimensional inner profiles in the three far-field directions along the interfaces. For each pair \(ij\in\{\ell g,gm,\ell m\}\), we introduce local Cartesian coordinates \(({\mathsf n}_{ij},{\mathsf t}_{ij})\) centred at \(P_{\ell gm}(t)\). The coordinate \({\mathsf t}_{ij}\) runs along the tangent \({\bf t}_{ij}\) to \(\Gamma_{ij}^0(t)\) at the triple point, and \({\mathsf n}_{ij}\) is perpendicular to it, pointing into the bulk region on the far side of the interface. (The sans-serif symbols are coordinates; they are unrelated to the relaxation time \(\tau\) and the driving forces \(\eta_i\).) The matching condition is
\begin{equation}
\lim_{{\mathsf t}_{ij}\to\pm\infty}
\varPhi_0^{tj}({\mathsf n}_{ij},{\mathsf t}_{ij})
=
\varPhi_{i,0}^{\rm in}({\mathsf n}_{ij})
\quad\text{(the appropriate pairwise profile of Section~\ref{subsec:inner}),}
\label{eq:app_tj_matching}
\end{equation}
uniformly on compact \({\mathsf n}_{ij}\)-sets, and \(\varPhi_0^{tj}\to\varPhi^{\rm out}_0\) (a pure-phase vertex of the Gibbs simplex) along any direction that stays a bounded distance from all three interfaces as \(|\mathcal Z|\to\infty\).

\begin{proof}[Proof of Lemma~\ref{lem:triple_junction_balance}]
Fix the frame \(({\mathsf n},{\mathsf t}):=({\mathsf n}_{\ell g},{\mathsf t}_{\ell g})\) aligned with
\(\Gamma_{\ell g}^0(t)\), and abbreviate \(\varPhi_0^{tj}=\varPhi\). Since
\(\varPhi\) satisfies the simplex constraint \(\varphi_1+\varphi_2+\varphi_3=1\)
identically, \(\partial_{\mathsf n}\varPhi\cdot\be=\partial_{\mathsf n}(1)=0\), and
likewise \(\partial_{\mathsf t}\varPhi\cdot\be=0\).

\emph{Step 1 (a divergence identity).} Taking the dot product of
\eqref{eq:app_tj_leading} with \(\partial_{\mathsf n}\varPhi\) and using
\(\partial_{\mathsf n}\varPhi\cdot\be=0\) eliminates the second bracket term,
leaving
\[
\partial_{\mathsf n}\varPhi\cdot\nabla^2_{\mathcal Z}\varPhi
=
\frac{1}{L^2}\,\partial_{\mathsf n}\varPhi\cdot\nabla_\varPhi W(\varPhi)
=
\frac{1}{L^2}\,\partial_{\mathsf n}\bigl[W(\varPhi)\bigr],
\]
by the chain rule. For the left-hand side, writing
\(\nabla^2_{\mathcal Z}\varPhi=\partial_{{\mathsf n}{\mathsf n}}\varPhi+\partial_{{\mathsf t}{\mathsf t}}\varPhi\)
and using
\(\partial_{\mathsf n}\varPhi\cdot\partial_{{\mathsf n}{\mathsf n}}\varPhi=\tfrac12\partial_{\mathsf n}|\partial_{\mathsf n}\varPhi|^2\)
together with
\(\partial_{\mathsf n}\varPhi\cdot\partial_{{\mathsf t}{\mathsf t}}\varPhi
=\partial_{\mathsf t}(\partial_{\mathsf n}\varPhi\cdot\partial_{\mathsf t}\varPhi)-\tfrac12\partial_{\mathsf n}|\partial_{\mathsf t}\varPhi|^2\)
gives
\[
\partial_{\mathsf n}\varPhi\cdot\nabla^2_{\mathcal Z}\varPhi
=
\partial_{\mathsf t}\bigl(\partial_{\mathsf n}\varPhi\cdot\partial_{\mathsf t}\varPhi\bigr)
+
\frac12\partial_{\mathsf n}\bigl[|\partial_{\mathsf n}\varPhi|^2-|\partial_{\mathsf t}\varPhi|^2\bigr].
\]
Equating the two expressions, multiplying by \(2\), and rearranging yields the exact
divergence identity
\begin{equation}
\partial_{\mathsf n}
\left[
\frac{2}{L^2}W(\varPhi)
+
|\partial_{\mathsf t}\varPhi|^2
-
|\partial_{\mathsf n}\varPhi|^2
\right]
=
2\,\partial_{\mathsf t}\bigl(\partial_{\mathsf n}\varPhi\cdot\partial_{\mathsf t}\varPhi\bigr).
\label{eq:app_tj_divergence_identity}
\end{equation}

\emph{Step 2 (control-volume integration).} Let \(T\) be the isosceles
triangle with apex at the origin, base of half-length \(R\) perpendicular
to the \({\mathsf n}\)-axis at distance \(\delta\) from it, and base angle
\(\vartheta\); \(T\) is oriented so that its two equal sides run out along the
far-field directions of \(\Gamma_{gm}^0(t)\) and \(\Gamma_{\ell m}^0(t)\).
Integrating \eqref{eq:app_tj_divergence_identity} over \(T\) and applying
the divergence theorem (with outward normal \(\bnu=(\nu_1,\nu_2)\) on
\(\partial T\), parametrized by arclength \(s\)) gives
\begin{equation}
\oint_{\partial T}
\left[
\frac{2}{L^2}W(\varPhi)
+
|\partial_{\mathsf t}\varPhi|^2
-
|\partial_{\mathsf n}\varPhi|^2
\right]
\nu_1\,ds
=
-\oint_{\partial T}
2\,\partial_{\mathsf n}\varPhi\cdot\partial_{\mathsf t}\varPhi\;\nu_2\,ds .
\label{eq:app_tj_divthm}
\end{equation}
The three sides of \(\partial T\) run (i) along \({\mathsf t}=\pm R\) near the base
(perpendicular cut, contributing \(\nu_1d{\mathsf n}_1=0\) type terms that vanish
by construction), and (ii) along the two legs directed toward
\(\Gamma_{gm}^0(t)\) and \(\Gamma_{\ell m}^0(t)\). Writing each leg
integral in its own aligned frame \(({\mathsf n}_{ij},{\mathsf t}_{ij})\), related to
\(({\mathsf n},{\mathsf t})\) by the planar rotation
\[
{\mathsf n}_{ij}=-\sin\alpha_{ij}\,{\mathsf n}-\cos\alpha_{ij}\,{\mathsf t},
\qquad
{\mathsf t}_{ij}=\cos\alpha_{ij}\,{\mathsf n}-\sin\alpha_{ij}\,{\mathsf t},
\]
where \(\alpha_{ij}\) is the angle between the \({\mathsf n}\)-axis and
\(\Gamma_{ij}^0(t)\), the bracketed quantities transform as
\[
|\partial_{\mathsf t}\varPhi|^2-|\partial_{\mathsf n}\varPhi|^2
=
-\cos(2\alpha_{ij})|\partial_{{\mathsf t}_{ij}}\varPhi|^2
+4\sin\alpha_{ij}\cos\alpha_{ij}\,\partial_{{\mathsf t}_{ij}}\varPhi\cdot\partial_{{\mathsf n}_{ij}}\varPhi
+\cos(2\alpha_{ij})|\partial_{{\mathsf n}_{ij}}\varPhi|^2,
\]
\[
-\partial_{\mathsf n}\varPhi\cdot\partial_{\mathsf t}\varPhi
=
\sin\alpha_{ij}\cos\alpha_{ij}|\partial_{{\mathsf t}_{ij}}\varPhi|^2
+\cos(2\alpha_{ij})\,\partial_{{\mathsf t}_{ij}}\varPhi\cdot\partial_{{\mathsf n}_{ij}}\varPhi
-\sin\alpha_{ij}\cos\alpha_{ij}|\partial_{{\mathsf n}_{ij}}\varPhi|^2 .
\]

\emph{Step 3 (far-field limits).} By the matching condition
\eqref{eq:app_tj_matching}, on each leg \(\varPhi\to\varPhi_{i,0}^{\rm in}({\mathsf n}_{ij})\)
as \(|{\mathsf t}_{ij}|\to\infty\) for fixed \({\mathsf n}_{ij}\), so
\(\partial_{{\mathsf t}_{ij}}\varPhi\to0\); away from all three interfaces
\(\varPhi\to\) a pure-phase vertex, where \(W=0\) and all gradients vanish,
so those portions of \(\partial T\) contribute nothing in the limit. Taking
first \(R\to\infty\) (the length of each leg) and then the interior cutoff
\(\delta\to\infty\) (equivalently, restricting attention to a strip of
fixed half-width around each leg and letting that strip's length grow),
every term in \eqref{eq:app_tj_divthm} that is not evaluated in the
far-field limit along one of the two legs vanishes, and each surviving leg
integral collapses to a one-dimensional integral transverse to that
interface:
\begin{align}
\oint_{\partial T}[\cdots]\nu_1\,ds
&\longrightarrow
\int_{-\infty}^{\infty}
\left[
\cos(2\alpha_{gm})|\partial_{{\mathsf n}_{gm}}\varPhi_{2,0}^{\rm in}|^2
+\frac{2}{L^2}W(\varPhi_{2,0}^{\rm in})
\right]
\frac{\sin\vartheta}{\sin(\alpha_{gm}+\vartheta)}\,d{\mathsf n}_{gm}
\nonumber\\
&\quad
-
\int_{-\infty}^{\infty}
\left[
\cos(2\alpha_{\ell m})|\partial_{{\mathsf n}_{\ell m}}\varPhi_{3,0}^{\rm in}|^2
+\frac{2}{L^2}W(\varPhi_{3,0}^{\rm in})
\right]
\frac{\sin\vartheta}{\sin(\alpha_{\ell m}-\vartheta)}\,d{\mathsf n}_{\ell m},
\label{eq:app_tj_left_limit}
\end{align}
and analogously for the right-hand side of \eqref{eq:app_tj_divthm}, with
\(\cos(2\alpha_{ij})|\partial_{{\mathsf n}_{ij}}\varPhi|^2\) replaced by
\(-2\cos\alpha_{ij}\sin\alpha_{ij}|\partial_{{\mathsf n}_{ij}}\varPhi|^2\) and the
same angular prefactors. (The leg toward \(\Gamma_{\ell g}^0(t)\) itself
does not contribute, since it is the base direction along which
\(\nu_1\,ds\) vanishes identically by construction.) By
\eqref{eq:app_lg_profile_ode} evaluated on each edge, the one-dimensional
profile satisfies \(|\partial_{{\mathsf n}_{ij}}\varPhi_{k,0}^{\rm in}|^2=(2/L^2)W(\varPhi_{k,0}^{\rm in})\)
(the first integral used already in Lemma~\ref{lem:app_profile_moments}),
so \(\cos(2\alpha_{ij})|\partial_{{\mathsf n}_{ij}}\varPhi|^2+\tfrac{2}{L^2}W(\varPhi)
=(1+\cos(2\alpha_{ij}))\,\tfrac{2}{L^2}W(\varPhi_{k,0}^{\rm in})\), and the
transverse integral of \(\tfrac{2}{L^2}W(\varPhi_{k,0}^{\rm in})\) over
\({\mathsf n}_{ij}\in\mathbb R\) is \(\sigma_{ij}/L\) (in units of \(\omega\)) by
Lemma~\ref{lem:surface_tension_geodesic} and
\eqref{eq:app_surface_tension_closed_form}. Substituting these evaluations
into \eqref{eq:app_tj_left_limit} and its right-hand-side counterpart and
collecting terms in \eqref{eq:app_tj_divthm} gives, after elementary
trigonometric simplification of the angle sums (using
\(\alpha_{gm}+\pi/2=\theta_1\), \(\alpha_{\ell m}-\alpha_{gm}=\theta_2\)),
\begin{equation}
\sin\theta_1\,\sigma_{gm}
=
\sin\theta_3\,\sigma_{\ell m}.
\label{eq:app_tj_relation_1}
\end{equation}
Rotating the same control-volume argument so that the triangle's base is
aligned instead with \(\Gamma_{gm}^0(t)\) gives, by the identical steps,
\begin{equation}
\sin\theta_2\,\sigma_{\ell m}
=
\sin\theta_1\,\sigma_{\ell g}.
\label{eq:app_tj_relation_2}
\end{equation}
Together, \eqref{eq:app_tj_relation_1} and \eqref{eq:app_tj_relation_2} give
\begin{equation}
\frac{\sin\theta_1}{\sigma_{\ell m}}
=
\frac{\sin\theta_2}{\sigma_{\ell g}}
=
\frac{\sin\theta_3}{\sigma_{gm}} .
\label{eq:app_tj_sine_rule}
\end{equation}

\emph{Step 4 (equivalence with the vector balance).} Relation
\eqref{eq:app_tj_sine_rule} is precisely the law of sines for a triangle
whose sides have lengths \(\sigma_{\ell g},\sigma_{gm},\sigma_{\ell m}\) and
opposite interior angles \(\theta_2,\theta_3,\theta_1\), i.e.\ for the
closed triangle formed by placing the three vectors
\(\sigma_{\ell g}{\bf t}_{\ell g}\), \(\sigma_{gm}{\bf t}_{gm}\),
\(\sigma_{\ell m}{\bf t}_{\ell m}\) tip-to-tail with the stated exterior
angles \(\theta_1,\theta_2,\theta_3\) (\(\theta_1+\theta_2+\theta_3=2\pi\))
between consecutive tangents. A triangle with prescribed side lengths and
consistent exterior angles summing to \(2\pi\) closes if and only if its
side vectors, taken with consistent orientation, sum to zero; this is
exactly \eqref{eq:triple_junction_vector_balance}. This proves
Lemma~\ref{lem:triple_junction_balance}, and Corollary~\ref{cor:young_neumann}
is \eqref{eq:app_tj_sine_rule} restated.
\end{proof}

%-----------------------------------------------------------------------
%-----------------------------------------------------------------------
\section{Numerical approximation}\label{app:numerics}
%-----------------------------------------------------------------------
%-----------------------------------------------------------------------

This appendix describes the finite-volume scheme for the reduced model, the admissibility conditions and diagnostics, and the common numerical setup. It also contains the convergence studies and supplementary results referred to in Section~\ref{sec:results}.

We discretize the reduced model of Section~\ref{sec:reduce_diff_model}, Eqs.~\eqref{eq:reduced_phase}--\eqref{eq:reduced_vapor}, using a finite-volume scheme, which preserves local conservation through flux balances over control volumes and is a standard choice for diffusion--reaction systems \citep{patankar1980numerical,eymard2000finite,moukalled2016finite,leveque2002finite}.

\paragraph{\bf Computational scaling}
The full model presented in the preceding sections is formulated in
dimensional variables. For the numerical verification problems, we introduce
a characteristic length \(L_0\), a characteristic time \(T_0\), and a
reference density \(\rho_0\), and define
\begin{equation}
    \widetilde{\mathbf{x}}
    =\frac{\mathbf{x}}{L_0},
    \qquad
    \widetilde{t}
    =\frac{t}{T_0},
    \qquad
    \widetilde{\lambda}
    =\frac{\lambda}{L_0},
    \qquad
    \widetilde{\rho}
    =\frac{\rho}{\rho_0},
    \qquad
    \widetilde{D}
    =\frac{D T_0}{L_0^2}.
    \label{eq:computational_scaling}
\end{equation}
The phase fractions and the mass fractions of the components are already dimensionless.
The remaining mobility, kinetic, and source coefficients are scaled using
the same length, time, and density scales so that the reduced equations are
dimensionless. After substitution, the dimensionless system has the same
algebraic form as that written below. For notational simplicity, the tildes
are omitted throughout the numerical sections. Consequently, the reported
interface thicknesses, times, interface velocities, and two-dimensional
areas represent
\[
    \frac{\lambda}{L_0},
    \qquad
    \frac{t}{T_0},
    \qquad
    \frac{V_nT_0}{L_0},
    \qquad
    \frac{A}{L_0^2},
\]
respectively. Energies are reported in normalized form as
\(E_h(t)/E_h(0)\).

In the implementation, evaporation and precipitation enter only through the pair exchanges of the phase step (\ref{subsec:temporal_dis}); the transport step receives the water released by evaporation, $\rho_\ell y_{12}$, and the salt bound in the mineral, $\rho_m^\ast\varphi_3$. The reduced system does not replace the full Navier--Stokes--energy model quantitatively. It is used to test the evaporation--precipitation mechanism of the diffuse-interface model under controlled conditions.

%-------------------------------------------------------------------
\subsection{Diffuse triple-junction formulation for contact-angle verification}
\label{subsec:diffuse_triple_junction}
%-------------------------------------------------------------------

The contact-angle benchmark retains the mineral phase $\varphi_3$ as a diffuse field that enters the same energy and the same system \eqref{eq:reduced_phase} as $\varphi_1$ and $\varphi_2$. With the chemistry inactive, all exchange coefficients of the mineral vanish, so $\varphi_3$ is stationary. With $\mathbf x=(x,y)$, the substrate is the mineral phase field itself, initialized as a flat diffuse layer $\varphi_3(\mathbf x,0)=H(y-y_s,\lambda)$ at height $y_s$. Here $H(d,\lambda)=\tfrac12\bigl(1-\tanh(\sqrt{\delta}\,d/2\lambda)\bigr)$, $\delta=2c$, is the equilibrium profile of Lemma~\ref{lem:monotone_profile} for equal well depths, evaluated at the signed distance $d$. A liquid droplet with a prescribed, generally non-equilibrium, geometric contact angle $\theta_{\mathrm{init}}$ is placed on top of this substrate, and the gas phase occupies the remainder of the domain. Because all three phases coexist in the same energy, the liquid--gas, liquid--mineral, and gas--mineral interfaces meet at a diffuse triple junction, and the benchmark tests the three-phase mechanism analysed asymptotically in Section~\ref{subsec:triple_asymptotics}.

\paragraph{\bf Setting the target angle through the triple-well coefficients}
By Lemma~\ref{lem:surface_tension_geodesic} and \eqref{eq:app_surface_tension_closed_form}, the pairwise surface tensions are set by the triple-well coefficients,
\begin{equation}
    \sigma_{ij}
    =
    \frac{\omega}{3}\sqrt{\delta_{ij}},
    \qquad
    \delta_{ij}=c_i+c_j,
    \label{eq:sigma_from_delta}
\end{equation}
independently of \(\lambda\). For a flat, rigid mineral, which is realized here by zero capillary exchange with the mineral (see below), the triple-junction balance \eqref{eq:triple_junction_vector_balance} reduces to the Young equation \citep{deGennes2004capillarity},
\begin{equation}
    \sigma_{\ell g}\cos\theta_Y
    =
    \sigma_{gm}-\sigma_{\ell m}.
    \label{eq:young_relation}
\end{equation}
Only ratios of surface tensions enter \eqref{eq:young_relation}, so it relates \(\theta_Y\) directly to \(c_\ell,c_g,c_m\). For \(\theta_Y=90^\circ\), it requires \(\sigma_{gm}=\sigma_{\ell m}\), i.e.\ \(c_g=c_\ell\). We take all three coefficients equal, which in addition makes the pairwise reduction of Lemma~\ref{lem:pairwise_reduction} exact. Other angles would require \(c_g\neq c_\ell\), and the third phase would then be forced along the fluid--mineral edges (Remark~\ref{rem:tc_contamination}). With the present energy, an exact pairwise reduction and an arbitrary contact angle are therefore mutually exclusive, and the model represents neutral wetting.

\paragraph{\bf Freezing the substrate}
The mineral is kept stationary without any post-step reset. The capillary exchange coefficients between the mineral and the two fluids are set to zero, so $\varphi_3$ is exactly stationary. Evaporation and precipitation are switched off ($R_{\ell g}=R_{\ell m}=0$, and the chemical energy is inactive), which realizes $\nu_{\ell m}^n=\nu_{gm}^n=0$ in accordance with \eqref{ES2-25}--\eqref{ES2-26}. The liquid--gas interface and the position of the triple junction along the substrate remain free to relax.

The droplet area is conserved by a Rubinstein--Sternberg multiplier on the liquid--gas capillary channel (\ref{subsec:constraint_reaction}), so the observed evolution isolates capillary relaxation toward the Young angle. Both devices keep the energy law of Theorem~\ref{thm:tc_reduced} without constraint work.

\paragraph{\bf Finite \texorpdfstring{$\lambda/R$}{lambda/R}}
The diffuse triple junction recovers \eqref{eq:young_relation}
asymptotically as \(\lambda/R\to0\) (Section~\ref{subsec:triple_asymptotics}).
At finite \(\lambda/R\) the analysis allows an offset of the apparent angle
from \(\theta_Y\). The droplet-radius sweep of Section~\ref{subsec:test_1}
shows that, for the neutral wetting used here, this offset is at most
\(0.36^\circ\) for \(\lambda/R\le0.117\), and below \(0.09^\circ\) for
\(\lambda/R\le0.088\). With equal well depths,
liquid and gas play identical roles at the junction, which excludes a
finite-thickness bias towards either phase; for other Young angles a
larger offset is to be expected.

%------------------------------------------------------------
\subsection{Spatial discretization} \label{subsec:spatial_dis}
%------------------------------------------------------------

The governing equations are discretized on a two-dimensional Cartesian
finite-volume mesh using a cell-centred formulation. Integrating the governing equations over each control volume and applying the divergence theorem yields a locally conservative discretization, in which all transport processes are represented through numerical fluxes across the cell faces. On the structured Cartesian grid, diffusive fluxes in the phase-field and concentration equations are approximated using second-order two-point flux approximations, resulting in a consistent approximation of the Laplace operator while preserving local
conservation.

Homogeneous no-flux conditions are imposed on all outer boundary faces for the phase fields and the salt. The vapour satisfies no-flux conditions except on the top boundary, which is a Dirichlet reservoir when active (\ref{subsec:numerical_setup}). The phase-field operator $L_h$ is the constant-coefficient five-point operator; the transport operators use harmonic face means of their phase-weighted diffusivities (\ref{subsec:temporal_dis}).

%------------------------------------------------------------
\subsection{Temporal discretization} \label{subsec:temporal_dis}
%------------------------------------------------------------

Each time step consists of a phase step followed by a transport step. Both are first order in time.

\paragraph{\bf Discrete energy and potentials}
The interfacial energy is discretized with face differences (with \(\omega=1\), Table~\ref{tab:common_numerical_parameters}),
\[
E_{GL,h}=\sum_K\Bigl[\lambda^{-1}W(\varPhi_K)+\tfrac{\lambda}{2}\sum_i|\nabla_h\varphi_{i}|_K^2\Bigr]|K|,
\]
so that its exact derivative is $\lambda^{-1}\partial_{\varphi_i}W-\lambda L_h\varphi_i$, with $L_h$ the five-point no-flux operator. The chemical energy $E_{ch,h}=\sum_K f_{ch}(\varPhi_K,S_K,V_K)|K|$ is evaluated cellwise. The discrete potentials $\mu_{i,K}=\partial E_h/\partial\varphi_{i,K}/|K|$ are thus exact derivatives of the reported discrete energy $E_h=E_{GL,h}+E_{ch,h}$.

\paragraph{\bf Phase step}
The pair differences $d_{12}^n=\mu_1^n-\mu_2^n-\rho_\ell\mu_V^n$ and $d_{13}^n=\mu_1^n-\mu_3^n$ of \eqref{eq:pf_pair_differences} are evaluated explicitly, together with the exchange coefficients \eqref{eq:pf_exchange_coeffs}: the capillary coefficient $M/(2\lambda)$ on the liquid--gas pair, with mobility $M=\omega/\tau$, and the reaction coefficients $K_{12}^n/\lambda^2$, $K_{13}^n/\lambda^2$. The admissibility factors of \ref{subsec:constraint_reaction} are included. Each pair is advanced separately. With the operator
\begin{equation}
\mathcal L^n=\mathrm{diag}(\rho^n)-\Delta t\,\bar M\,L_h+\Delta t\,\bar M\,\frac{S_{\rm st}}{\lambda^2}\Bigl(I-\frac{\mathbb 1\mathbb 1^{\top}}{N}\Bigr),
\qquad \bar M=M+b_{\rm rx} ,
\label{eq:num_phase_step}
\end{equation}
the converted volumes are
\[
y_{12}=(\mathcal L^n)^{-1}\bigl(\Delta t\,H_{12}^nd_{12}^n\bigr),
\qquad
y_{13}=(\mathcal L^n)^{-1}\bigl(\Delta t\,H_{13}^nd_{13}^n\bigr),
\]
and the phase fields are updated as $\varphi_1^{n+1}=\varphi_1^n-y_{12}-y_{13}$, $\varphi_2^{n+1}=\varphi_2^n+y_{12}$, $\varphi_3^{n+1}=\varphi_3^n+y_{13}$.

Here $\rho^n=\rho(\varPhi^n)$ is the mixture density \eqref{eq:rho_pf}, $S_{\rm st}$ is a linear stabilization constant, and $N$ is the number of cells. The constant $b_{\rm rx}\ge2\lambda\max_K(K_{12}+K_{13})/\lambda^2$ bounds the effective diffusivity of the reaction channel, whose Laplacian part is explicit; at each factorization, $b_{\rm rx}$ is set to $1.5$ times this bound.

\paragraph{\bf Character of the scheme}
The phase step is a linearly stabilized semi-implicit Euler scheme. The potentials $\mu^n$, including the gradient term $-\lambda L_h\varphi_i^n$, the density $\rho^n$, and the exchange coefficients are evaluated at $t^n$, so the right-hand side of \eqref{eq:num_phase_step} is an explicit Euler step of the exchange law \eqref{eq:reduced_phase}. The implicit terms $-\Delta t\,\bar M\,L_h+\Delta t\,\bar M\,S_{\rm st}\lambda^{-2}(I-\mathbb 1\mathbb 1^{\top}/N)$ act only on the increment $\varphi^{n+1}-\varphi^n=\mathcal O(\Delta t)$. They add an $\mathcal O(\Delta t^2)$ perturbation per step and provide stability without changing consistency. With the lagged coefficients and the sequential phase and transport steps, the method is formally first order in time and second order in space.
The rank-one term leaves the uniform mode unstabilized, so reaction-driven volume changes are not damped. Equation~\eqref{eq:num_phase_step} is solved with a sparse LU factorization and one Sherman--Morrison correction. The factorization is renewed only when $\rho^n$ has changed by more than $2\%$ (relative, maximum norm) or $b_{\rm rx}$ has left $[0.25,1]$ times its factorized value. Between renewals the lagged density keeps $\mathcal L^n$ symmetric positive definite, so every solve is well posed.

This update preserves the simplex constraint \eqref{eq:pf_constraint} exactly, without projection. It also delivers the liquid volume $y_{12}$ converted into gas, which feeds the vapour source exactly. The capillary and reaction parts of $y_{12}$ are computed separately. Their powers, together with that of $y_{13}$, split the dissipation of the step exactly:
\[
\mathcal D_{\rm cap}=\frac{1}{\Delta t}\sum_K y_{12}^{\rm cap}d_{12}|K|,
\qquad
\mathcal D_{\rm rx}=\frac{1}{\Delta t}\sum_K\bigl(y_{12}^{\rm rx}d_{12}+y_{13}d_{13}\bigr)|K|.
\]
If $H_{ij}$ were constant in space, these powers would be nonnegative, since $\mathcal L^n$ is symmetric positive definite. The reaction coefficients and the admissibility factors vary from cell to cell, so nonnegativity of $\mathcal D_{\rm cap}$ and $\mathcal D_{\rm rx}$ is not guaranteed a priori. Nor does the scheme guarantee $E_h^{n+1}\le E_h^n$: the difference $E_h^{n+1}-E_h^n+\Delta t\,\mathcal D_h$ is the $\mathcal O(\Delta t^2)$ remainder of the explicit potentials. Both are recorded (\ref{subsec:diagnostics}).

\paragraph{\bf Transport step}
With the updated phase fields, the inventories are advanced by backward Euler in the mass fractions:
\begin{align}
\rho_\ell\tilde\varphi_1^{n+1}\chi^{c,n+1}-\Delta t\,L_h\bigl[D_\ell^c\rho_\ell\varphi_1^{n+1,+}\bigr]\chi^{c,n+1}&=S^n-\rho_m^\ast\varphi_3^{n+1},\label{eq:num_salt}\\
\rho_g\tilde\varphi_2^{n+1}\chi^{v,n+1}-\Delta t\,L_h\bigl[D_g^v\rho_g\varphi_2^{n+1,+}\bigr]\chi^{v,n+1}&=V^n+\rho_\ell\,y_{12}.\label{eq:num_water}
\end{align}
Here $L_h[a]$ is the conservative flux operator with harmonic face means of $a$, and $\tilde\varphi_1,\tilde\varphi_2$ are the regularized weights of \eqref{eq:tc_massfractions}. The source $\rho_\ell y_{12}$ transfers exactly the water lost by the liquid in the phase step into the vapour. If the right-hand side of \eqref{eq:num_water} is negative in a cell, it is set to zero there, and the water removed is booked in the water balance; the vapour-availability condition of \ref{subsec:constraint_reaction} is designed to prevent this.

When the vapour reservoir is active (\ref{subsec:numerical_setup}), the top boundary face carries the Dirichlet value $\chi^v=\chi^v_{\rm amb}$. It adds $2a_{\rm top}/\Delta y^2$ to the diagonal of the top row of \eqref{eq:num_water} and the corresponding term to its right-hand side.

Both matrices are symmetric M-matrices. They are solved by Jacobi-preconditioned conjugate gradients, warm-started from the previous mass fractions, with a relative tolerance of $10^{-13}$ and a direct solve as fallback. For convex $\psi_c,\psi_v$ the backward-Euler transport step is energy dissipating.

%------------------------------------------------------------
\subsection{Conservative scalar formulation} \label{subsec:conservative_scalar}
%------------------------------------------------------------

The transported variables are the inventories $S$ and $V$ of \eqref{eq:tc_conserved}. The mass fractions are recovered from them by \eqref{eq:tc_massfractions}. The same regularized weights $\tilde\varphi_i=\varphi_i^++\varepsilon_\ell$ enter the energy $f_{ch}$ and all its derivatives, so the regularization changes the model consistently rather than only its discretization. The value $\varepsilon_\ell$ sets the stiffness with which the perspective energy keeps salt out of liquid-free cells and vapour out of gas-free cells.

Because the columns of $L_h$ sum to zero, \eqref{eq:num_salt} conserves $\sum_KS_K|K|$ exactly. Together with the phase update, \eqref{eq:num_water} conserves the total water $\sum_K\bigl(\rho_\ell\varphi_1-(S-\rho_m^\ast\varphi_3)+V\bigr)_K|K|$ exactly, except for the exchange with the vapour reservoir and the change $(\rho_m^\ast-\rho_\ell)\sum_Ky_{13}|K|$ at the liquid--mineral interface discussed in Section~\ref{subsec:diff-mass-species}.
The harmonic face means carry no flux into cells without the carrying phase. By the M-matrix structure, the mass fractions are nonnegative whenever the right-hand sides are. This is guaranteed by the availability conditions of \ref{subsec:constraint_reaction}.

%------------------------------------------------------------
\subsection{Admissibility conditions and numerical constraints} \label{subsec:constraint_reaction}
%------------------------------------------------------------

The simplex constraint needs no enforcement, since the phase step preserves it exactly. Conditions of physical admissibility are imposed through the exchange coefficients instead. Theorem~\ref{thm:tc_reduced} requires only symmetric, nonnegative coefficients and admits state dependence, so these conditions stay inside its energy structure. Each is a factor in $[0,1]$ applied to a pair coefficient.

\emph{Inert substrate.} Let $\varphi_3^{\mathrm{sub}}(\mathbf x)$ denote the initially prescribed mineral geometry: the flat diffuse substrate $H(y-y_s,\lambda)$, and for the pore-clogging benchmark also the two diffuse grains (Table~\ref{tab:auxiliary_benchmark_parameters}). $K_{13}$ is set to zero where $d_{13}<0$ and $\varphi_3\le\varphi_3^{\mathrm{sub}}$, so the substrate cannot dissolve. Precipitated mineral above it may dissolve.

\emph{Salt availability.} Where $d_{13}>0$, $K_{13}$ is scaled such that $\rho_m^\ast\Delta t\,K_{13}d_{13}/(\rho\lambda^2)\le S-\rho_m^\ast\varphi_3$: one step cannot consume more salt than is dissolved.

\emph{Vapour availability.} Where $d_{12}<0$ (condensation), $H_{12}$ is scaled such that $\rho_\ell\Delta t\,H_{12}|d_{12}|/\rho\le V$.

\emph{Phase availability.} Each exchange converts at most the volume of its donor phase present in the cell: liquid for evaporation and precipitation, gas for condensation. Without this condition, the stoichiometric term $-\rho_\ell\mu_V$ would convert liquid in bulk gas where $\varphi_1\approx0$ and create water.

\paragraph{\bf Salt projection}
Because the increments are spatially smoothed by the implicit operator, a small excess can remain after the phase step. Where $S^n-\rho_m^\ast\varphi_3^{n+1}<0$, the excess mineral (never below $\varphi_3^{\mathrm{sub}}$) is returned to the fluids in proportion to the positive parts of their fractions, so that the refilled fractions stay in \([0,1]\). Together with the vapour clipping of the transport step (Appendix~\ref{subsec:temporal_dis}), it is the only numerical operation outside the energy structure. Its energy change is recorded as constraint work $W_{\mathrm{con}}$, and its water change is booked in the water balance (\ref{subsec:diagnostics}).

\paragraph{\bf Contact-angle benchmark}
The crystal is immobile in all benchmarks. In the contact-angle benchmark, in addition, the chemistry is off and the droplet area is conserved. The liquid--gas capillary channel carries a Rubinstein--Sternberg multiplier in the $\rho$-weighted metric, $d\mapsto d-\Lambda$ with $\Lambda=\sum(h\,d/\rho)/\sum(h/\rho)$ and $d=\mu_1-\mu_2$. The implicit operator with variable $\rho$ does not preserve the plain mean, so the remaining volume change of $y_{12}$ is removed along the same direction $h/\rho$. This is the discrete Lagrange correction, and the droplet area is conserved to round-off.

%------------------------------------------------------------
\subsection{Diagnostics} \label{subsec:diagnostics}
%------------------------------------------------------------

We monitor the following integral quantities.

\paragraph{\bf Phase evolution}
The total volume (area in two dimensions) occupied by each phase is computed as
\begin{align}
    A_\ell(t) &= \int_\Omega \varphi_1(t,\mathbf{x})\,d\mathbf{x},\\
    A_g(t) &= \int_\Omega \varphi_2(t,\mathbf{x})\,d\mathbf{x},\\
    A_m(t) &= \int_\Omega \varphi_3(t,\mathbf{x})\,d\mathbf{x},
\end{align}
for the liquid, gas, and mineral phases, respectively.

\paragraph{\bf Dissolved salt}
The average dissolved salt concentration within the liquid phase is evaluated by
\begin{equation}
    \overline{\chi_\ell^c}(t)
    =
    \frac{\displaystyle
        \int_\Omega
        \varphi_1(t,\mathbf{x})\,\chi^c(t,\mathbf{x})\,d\mathbf{x}}
         {\displaystyle
        \int_\Omega
        \varphi_1(t,\mathbf{x})\,d\mathbf{x}},
    \label{eq:mean_salt}
\end{equation}
which measures the enrichment of the brine by evaporation.

\paragraph{\bf Geometric evolution}
For simulations involving mineral precipitation, the total amount of newly
formed mineral is quantified by the precipitation measure
\(A_{\mathrm{precip}}(t)\), computed as
\[
    A_{\mathrm{precip}}(t)
    =
    \int_{\Omega}
    \max\!\left(
        \varphi_{3}(t,\mathbf{x})
        -
        \varphi_{3}^{\mathrm{sub}}(\mathbf{x}),
        0
    \right)\,
    d\mathbf{x}.
\]
This is the integrated excess of the mineral phase field over its originally
prescribed substrate value \(\varphi_3^{\mathrm{sub}}\)
(Section~\ref{subsec:constraint_reaction}). It isolates newly precipitated
material from the (inert) initial substrate and grain geometry.

For the contact-angle benchmark, the apparent contact angle
\(\theta_{\mathrm{app}}(t)\) is extracted from the liquid--gas level set
\(\psi=\varphi_1-\varphi_2\), rather than from any fixed \(\varphi_1=0.5\)
threshold, so that it reflects the sign change between the two fluid
phases directly. At each saved time, sign changes of \(\psi\) between
adjacent cells are located along the horizontal and vertical grid lines.
To exclude spurious crossings inside the mineral and next to the substrate, the search is restricted to cells with \(\varphi_1+\varphi_2>0.55\) at heights \(y_s+\lambda/2<y<y_s+0.35\). The located crossings are linearly interpolated to sub-cell precision. A circular arc is then least-squares fitted to the
resulting liquid--gas interface points. This fitted circle is extrapolated
to its intersection with the (fixed) substrate height \(y_s\), and
\(\theta_{\mathrm{app}}(t)\) is obtained as the angle between the circle's
tangent there and the substrate. At least 20 crossing points are required.

For the pore-clogging benchmark, we measure the remaining open widths of
the pore on the mineral contour \(\varphi_3=0.5\). Only the mineral is
treated as blocking: a cell occupied by liquid or gas counts as open,
since the liquid does not itself block a later flow through the pore.
Two widths are recorded,
\begin{equation}
w_{\mathrm{gs}}(t)=\Delta y\,\min_{i\in I_g}\#\bigl\{j:\ y_{\mathrm{sub}}<y_j<y_g,\ \varphi_3(t,x_i,y_j)\le0.5\bigr\},
\qquad
w_{\mathrm{th}}(t)=\min_{j\in J_g}\ \ell_j(t),
\label{eq:pore_closure}
\end{equation}
where \(I_g\) are the columns below either grain
(\(|x_i-x_g|<0.9\,R_g\)), \(y_{\mathrm{sub}}\) is the substrate height,
\(y_g\) and \(R_g\) are the height of the grain centres and the grain
radius (Table~\ref{tab:auxiliary_benchmark_parameters}), \(J_g\) are the rows within the vertical extent of the grains, and
\(\ell_j\) is the length of the open segment in row \(j\) that contains the
mid-point between the grains and is bounded by mineral on both sides.
\(w_{\mathrm{gs}}\) is the smallest open gap between a grain and the
substrate, and \(w_{\mathrm{th}}\) the smallest width of the throat between
the grains; a value of zero means that the corresponding opening is
closed. Both are geometric measures of blockage, not permeabilities, and
since they count whole cells, they change in steps of \(\Delta x\).

\paragraph{\bf Thermodynamic consistency}
The discrete free energy $E_h=E_{GL,h}+E_{ch,h}$ of \ref{subsec:temporal_dis} is reported together with the discrete energy law
\[
E_h(t)-E_h(0)=-\int_0^t\mathcal D_h+W_{\mathrm{con}}(t)+W_{\mathrm{bdry}}(t)+\mathrm{res}(t).
\]
Here $\mathcal D_h=\mathcal D_{\mathrm{cap}}+\mathcal D_{\mathrm{rx}}+\mathcal D_{\mathrm{diff}}$ is the exact power of the pair increments plus the diffusive dissipation of the transport step, including the boundary face. $W_{\mathrm{con}}$ is the energy change of the salt projection, and $W_{\mathrm{bdry}}$ is $\mu_V(\chi^v_{\rm amb})$ times the vapour inflow, i.e.\ the energy supplied by the vapour reservoir (Section~\ref{subsec:reduce-energy-dissipation}). The residual is the time-discretization error of the first-order scheme.
For a closed system $W_{\mathrm{bdry}}=0$. With the reservoir, $E_h-W_{\mathrm{con}}-W_{\mathrm{bdry}}$, with the works accumulated in time, is the quantity whose decay corresponds to Theorem~\ref{thm:tc_reduced}. The largest single-step increase of this quantity is recorded; zero indicates monotone decay. The smallest single-step values of $\mathcal D_{\mathrm{cap}}$ and $\mathcal D_{\mathrm{rx}}$ are recorded as well. Because the scheme is linearly stabilized with explicit potentials (\ref{subsec:temporal_dis}), neither the sign of the step dissipation nor monotone decay is guaranteed a priori; these diagnostics check both numerically.

\paragraph{\bf Conservation}
The relative change of the salt inventory $\sum_K(S_K-\rho_m^\ast\varphi_{3,K}^{\mathrm{sub}})|K|$ is reported. So is the water balance: the change of total water, minus the reservoir inflow and the liquid--mineral displacement $(\rho_m^\ast-\rho_\ell)\sum y_{13}$ (including the salt projection) and any water removed by the vapour clipping. Both vanish up to round-off and the transport-solver tolerance.

\paragraph{\bf Interface-velocity verification}
The normal velocity $V_n$ of the liquid--gas interface is measured at the droplet centreline from the motion of the level set $\varphi_1-\varphi_2=0$, by differencing the saved interface heights in time; the first saved sample is discarded. It is compared with the parameter-free prediction of Proposition~\ref{prop:tc_sharp},
\[
\bar\rho\,V_n=-\mathcal E(\beta_{\ell g})\Bigl[M\mathcal H+\frac{3M}{k_{\ell g}}\,\langle\mathcal A_e\rangle\Bigr].
\]
Here $\mathcal H$ is the local mean curvature, and $\langle\mathcal A_e\rangle=\int\mathcal A_e\,\partial_z\varphi_{1,0}\,dz/\int\partial_z\varphi_{1,0}\,dz$ is the profile-weighted average of the local evaporation affinity across the layer, evaluated along the centreline within $6\lambda$ of the crossing. The Onsager coefficient in $\beta_{\ell g}$ is evaluated with the mass fractions at the crossing, and $\bar\rho=(\rho_\ell+\rho_g)/2$. This is the combination that enters the first-order solvability condition, and it remains correct when $\mathcal A_e$ varies across the layer. No fitted parameter is used.

Near the end of evaporation, curvature and affinity nearly cancel, so the deviation is also reported relative to the capillary term. The results for the sessile precipitation benchmark are given in \ref{subsec:velocity}.

%------------------------------------------------------------
\subsection{Numerical setup} \label{subsec:numerical_setup}
%------------------------------------------------------------

Unless stated otherwise, all computations use the same setup. The governing
equations are solved on a structured Cartesian finite-volume mesh, using
the cell-centred discretization described above. Homogeneous no-flux
conditions are imposed for the phase fields and the salt on all boundaries.
For the vapour, the top boundary is a reservoir at the ambient vapour fraction
$\chi^v_{\rm amb}$ (relative humidity $\chi^v_{\rm amb}/\chi^v_{sat}$), which
by default equals the initial vapour fraction of the gas; the other boundaries
are impermeable. Salt is therefore conserved, and water leaves or enters the
domain only through the reservoir.

\paragraph{\bf Initial data}
The droplet, the liquid bridge, the substrate, and the grains are
initialized with the equilibrium profile $H(d,\lambda)$ of
\ref{subsec:diffuse_triple_junction}, evaluated at the signed
distance to each shape. Overlapping shapes of the same phase are combined
by the pointwise maximum, and the fluids are set to
$\varphi_1=H_{\mathrm{liq}}(1-\varphi_3^{\mathrm{sub}})$,
$\varphi_2=1-\varphi_1-\varphi_3^{\mathrm{sub}}$. These profiles are
already in equilibrium, so no further smoothing is applied, and the
initial data are the same function on every grid of a mesh study. When
the chemistry is active, the interface is then relaxed for a time
\(\tpreeq\) before \(t=0\), with the chemistry off and the liquid area
fixed by the volume multiplier. Only the relaxed phase field is kept: the
salt and vapour fractions are reset to their uniform initial values,
because without chemistry the capillary exchange converts pure water and
would leave salt behind where the profile recedes. The measured dynamics
then start from a relaxed interface, and the initial capillary
relaxation does not enter the evaporation rates.
The salt and vapour fractions
are initialized uniformly (Table~\ref{tab:benchmark_specific_parameters})
and set to zero where $\varphi_3^{\mathrm{sub}}>0.75$.

\paragraph{\bf Salt diffusivity}
The salt diffusivity is chosen such that the salt boundary layer at the
evaporating interface is resolved by the diffuse layer. Its width is
\(D_c/V\), with \(V\) the interface speed, so the interface P\'eclet number
\(\lambda V/D_c\) must be below one. With the kinetic speed
\(V\approx R_{\ell g}(1-\mathrm{RH})/\bar\rho\approx0.15\) and
\(\lambda=0.018\), this requires \(D_c\gtrsim3\times10^{-3}\); we use
\(D_c=\Dcval\), which gives \(\lambda V/D_c\approx0.1\). With this choice, the results converge as \(\lambda\to0\) at fixed \(\lambda/\Delta x\) (\ref{subsec:lambda_limit}). A much smaller value, \(D_c=8\times10^{-5}\), gives \(\lambda V/D_c\approx35\); salt then cannot diffuse back across the receding diffuse layer and accumulates on its gas side. The ratio \(D_v/D_c=20\) is therefore much smaller than in
real brines; it is a choice for verification, not a calibration to a
specific salt.

The common model and discretization parameters are listed in Table~\ref{tab:common_numerical_parameters} of \ref{app:benchmark_parameters}. Benchmark-specific parameters, initial conditions, and geometric data are given in Tables~\ref{tab:benchmark_specific_parameters} and~\ref{tab:auxiliary_benchmark_parameters}.

All simulations use the semi-implicit finite-volume solver of
\ref{subsec:temporal_dis}. The time step is
$\Delta t=10^{-4}$; its adequacy is assessed by the time-step study of
\ref{subsec:disc_convergence}. The inert-substrate and salt-availability
conditions of \ref{subsec:constraint_reaction} are active whenever
the chemistry is active. In the contact-angle benchmark, the mineral is instead
kept stationary by zero capillary exchange coefficients, and the droplet
area is conserved by the volume multiplier.

%--------------------------------------------------------------------
\subsection{Discretization (mesh and time-step) convergence} \label{subsec:disc_convergence}
%--------------------------------------------------------------------

The interface-thickness study of Section~\ref{subsec:robustness} varies
\(\lambda\) at a fixed grid and time step, so it mixes the effect of
\(\lambda\) with that of the resolution. Here we keep \(\lambda=0.018\)
fixed and vary only the grid or only the time step, for the
evaporation--precipitation benchmark of Section~\ref{subsec:test_2}. The
diagnostics are compared at \(t=0.15\), when the brine is still
concentrating and the mineral is growing.

\paragraph{\bf Mesh refinement} The grid \(N_x\times N_y\) is scaled by
\(0.75,1,1.25,1.5,1.75\) relative to the production grid \(320\times186\),
at fixed \(\Delta t=10^{-4}\). This gives \(\Delta x\) from
\(4.17\times10^{-3}\) to \(1.79\times10^{-3}\), i.e.\ \(\lambda/\Delta x\)
from \(4.3\) to \(10\), with the production grid inside the range. We show
the raw diagnostic values rather than a fitted convergence order. A fitted
order needs a wide refinement range and errors that are clearly larger
than the run-to-run scatter; over the present range (a factor of
\(2.3\) in \(\Delta x\)) neither holds, and the fitted order changes
strongly with the choice of grids.

\begin{figure}[htbp]
\centering
\includegraphics[width=\textwidth]{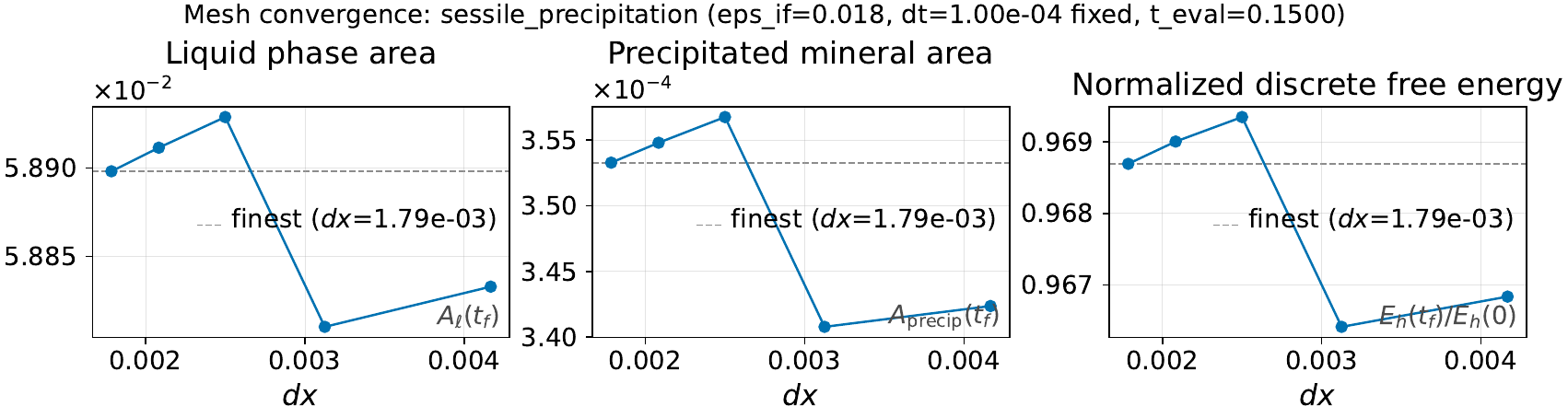}
\caption{Mesh refinement for the sessile precipitation benchmark at fixed
\(\lambda=0.018\), \(\Delta t=10^{-4}\), evaluated at \(t=0.15\): liquid
area, precipitated mineral area, and normalized discrete free energy
versus \(\Delta x\). Dashed: value on the finest grid.}
\label{fig:mesh_convergence}
\end{figure}

Figure~\ref{fig:mesh_convergence} shows that the changes are small. Over
all five grids, the liquid area varies by \(0.2\%\), the free energy by
\(0.3\%\), and the precipitated area by about \(4.5\%\). All three quantities
jump between \(\Delta x=3.1\times10^{-3}\) and \(2.5\times10^{-3}\); the three
finest grids agree within \(0.05\%\), \(0.07\%\), and \(1\%\),
respectively. The production grid (\(\Delta x=3.125\times10^{-3}\)) lies on
the coarse side of this jump and differs from the finest grid by
\(0.15\%\) (liquid area), \(0.24\%\) (energy), and \(3.5\%\) (precipitated
area).

\paragraph{\bf Time-step refinement} The time step is varied over
\(\Delta t=2\times10^{-4},\,10^{-4},\,5\times10^{-5},\,2.5\times10^{-5}\) on the
production grid, with the number of steps adjusted so that every run
reaches the same time.

\begin{figure}[htbp]
\centering
\includegraphics[width=\textwidth]{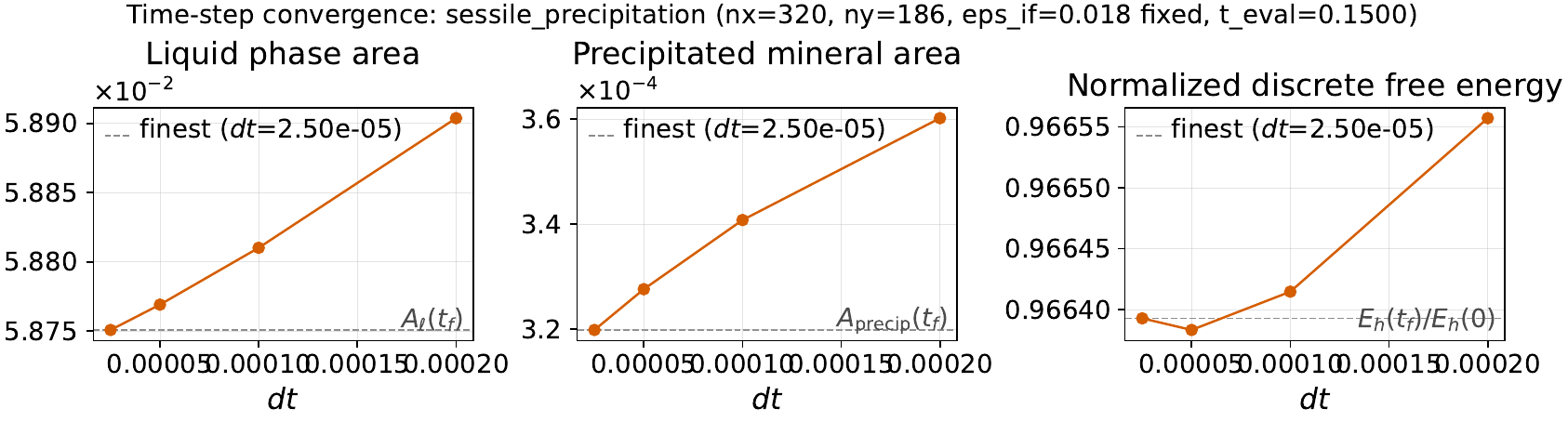}
\caption{Time-step refinement for the sessile precipitation benchmark on
the \(320\times186\) grid, \(\lambda=0.018\), evaluated at \(t=0.15\):
liquid area, precipitated mineral area, and normalized discrete free
energy versus \(\Delta t\) (linear axes). Dashed: value for the smallest
time step.}
\label{fig:time_step_convergence}
\end{figure}

Figure~\ref{fig:time_step_convergence} shows the raw values. The
precipitated area and the liquid area change monotonically and almost
linearly with \(\Delta t\), which is the signature of a first-order method.
With four time steps halved each time, the observed order can be
computed from two consecutive triplets \((\Delta t,\Delta t/2,\Delta t/4)\)
without a reference solution, as
\(p=\log_2\bigl[(f_{\Delta t}-f_{\Delta t/2})/(f_{\Delta t/2}-f_{\Delta t/4})\bigr]\)
(Table~\ref{tab:time_step_orders}). For the precipitated area the order
increases towards one as \(\Delta t\) decreases, i.e.\ it approaches the
design order from below (\ref{subsec:temporal_dis}: potentials
and exchange coefficients from the previous time level, phase and transport
steps applied one after the other); for the liquid area it is slightly
above one. The free energy changes by only \(0.02\%\) over the whole
range, and not monotonically, so no order is computed for it.

\begin{table}[htbp]
\centering
\caption{Observed temporal order from consecutive time-step triplets, sessile precipitation benchmark at \(t=0.15\).}
\label{tab:time_step_orders}
\begin{tabular}{lcc}
\toprule
Quantity & \(\Delta t=(20,10,5)\times10^{-5}\) & \(\Delta t=(10,5,2.5)\times10^{-5}\) \\
\midrule
Precipitated area \(A_{\mathrm{precip}}\) & \(0.56\) & \(0.76\) \\
Liquid area \(A_\ell\) & \(1.19\) & \(1.17\) \\
\bottomrule
\end{tabular}
\end{table}

At the production step \(\Delta t=10^{-4}\), the values differ from those
of the smallest step by \(0.1\%\) for the liquid area, \(0.002\%\) for the
energy, and \(6.5\%\) for the precipitated area. For the precipitated area
this time-step error is larger than the mesh error (\(3.5\%\)), so the
time step, not the grid, limits the accuracy of the precipitation
results. Both errors are of the same size as the effect of the interface
thickness (\ref{subsec:robustness}), and all are small compared
with the trends discussed in Section~\ref{sec:results}.

%--------------------------------------------------------------------
\subsection{Supplementary results} \label{subsec:supplementary}
%--------------------------------------------------------------------

This subsection collects further results for the sessile precipitation
test of Section~\ref{subsec:test_2}: a comparison of the computed interface
profile and velocity with the inner solution and the velocity law of
Section~\ref{sec:sharp_interface_asymptotics}, the dependence of the
results on the interface thickness, and their limit as \(\lambda\to0\).

\subsubsection{Interface profile}\label{subsec:profile}
\begin{figure}[htbp]
\centering
\includegraphics[width=0.95\textwidth]{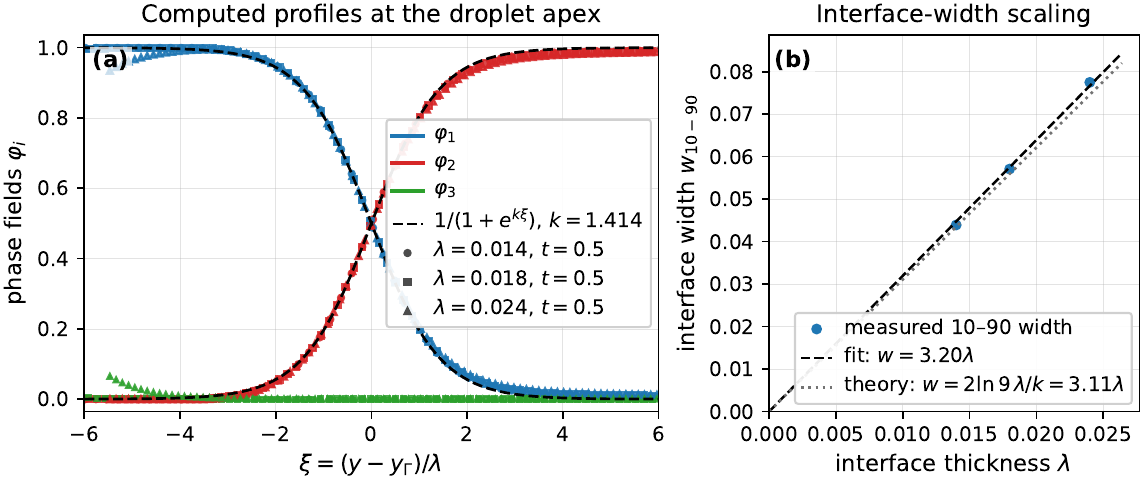}
\caption{Computed liquid--gas profiles at the droplet apex at \(t=0.5\). (a) Phase fields for three interface thicknesses plotted against \(\xi=(y-y_\Gamma)/\lambda\); dashed: equilibrium profile \(1/(1+e^{k\xi})\), \(k=\sqrt{\delta_{\ell g}}\). (b) Measured \(10\)--\(90\) width versus \(\lambda\), with a fit through the origin and the equilibrium value \(w=2\ln9\,\lambda/k\).}
\label{fig:profile_collapse}
\end{figure}

Figure~\ref{fig:profile_collapse} compares the computed liquid--gas profile at the droplet apex with the inner solution of Lemma~\ref{lem:monotone_profile}. For each \(\lambda\) of the interface-thickness study (\ref{subsec:robustness}), the phase fields at \(t=0.5\) are sampled along the centreline and plotted against \(\xi=(y-y_\Gamma)/\lambda\), where \(y_\Gamma\) is the zero crossing of \(\varphi_1-\varphi_2\). The three profiles fall onto one curve, which agrees closely with the predicted profile \(1/(1+e^{k\xi})\), \(k=\sqrt2\). The interface width scales with \(\lambda\), as the theory predicts (panel b): the measured \(10\)--\(90\) width is \(w=3.19\lambda\), within \(3\%\) of the equilibrium value \(2\ln9\,\lambda/k=3.11\lambda\), although the interface is moving and reacting. Small deviations remain only in the tails: \(\varphi_1\) decays slightly more slowly on the gas side, and for the largest \(\lambda\) the substrate is close enough to the apex that \(\varphi_3\) appears at \(\xi\approx-5\).

\subsubsection{Interface velocity}\label{subsec:velocity}
\begin{figure}[htbp]
\centering
\includegraphics[width=.70\textwidth]{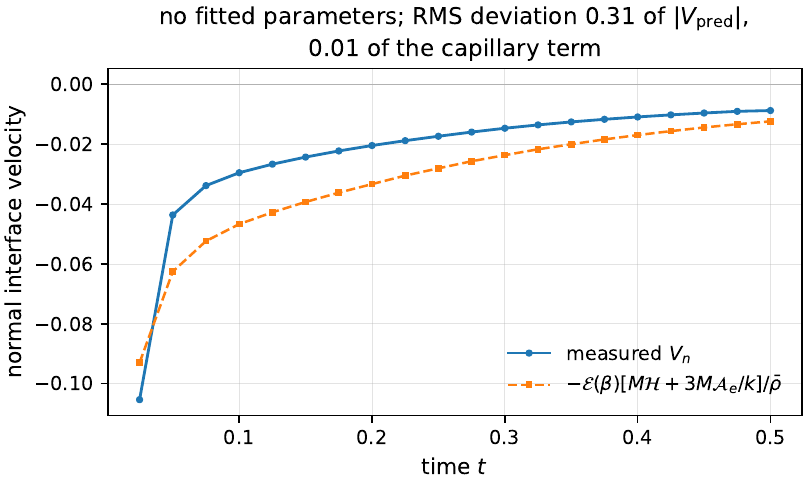}
\caption{Normal velocity of the liquid--gas interface at the droplet apex, measured from the saved interface heights (solid) and predicted by the velocity law of Proposition~\ref{prop:tc_sharp} (dashed, \ref{subsec:diagnostics}). No parameter is fitted.}
\label{fig:interface_velocity}
\end{figure}

Figure~\ref{fig:interface_velocity} compares, for the sessile precipitation test of Section~\ref{subsec:test_2}, the measured normal velocity of the liquid--gas interface at the droplet apex with the velocity law of Proposition~\ref{prop:tc_sharp}, evaluated from the computed fields without any fitted parameter (\ref{subsec:diagnostics}). The two have the same sign and the same time dependence. At the first
sample (\(t=0.025\)) they differ by about \(13\%\); afterwards the
prediction is faster than the measurement by \(30\)--\(40\%\), and both
decay to about \(-0.01\) at \(t=0.5\). The RMS deviation is \(0.31\) of
the predicted velocity and only \(0.015\) of its capillary part.

\begin{figure}[htbp]
\centering
\includegraphics[width=\textwidth]{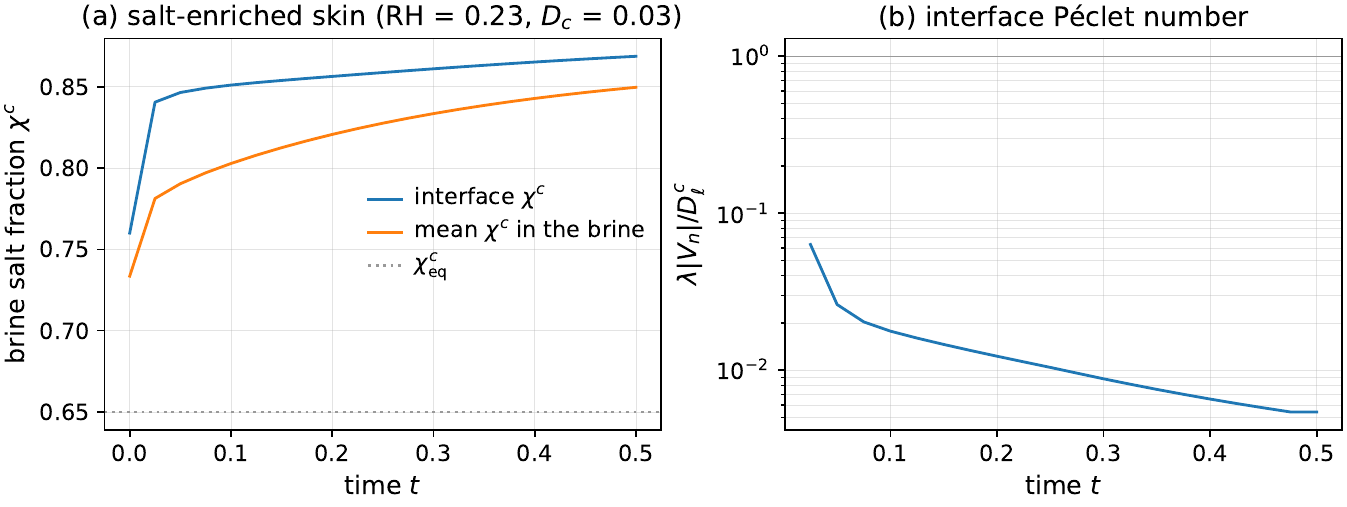}
\caption{Salt at the evaporating interface. (a) Salt fraction of the brine at the liquid--gas interface (apex) and its mean over the brine, with \(\chi^c_{eq}\) for reference. (b) Interface P\'eclet number \(\lambda|V_n|/D_c\); the horizontal line marks one.}
\label{fig:salt_skin}
\end{figure}

The relative deviation of the net velocity is large for the same reason
as the end of evaporation in Section~\ref{subsec:evaporation_law}: the curvature term
and the evaporation affinity nearly cancel, so the predicted velocity is
a small difference of two large terms, and an error of \(1\%\) in either
term changes it by a large fraction. The salt distribution across the
interface no longer contributes noticeably (Figure~\ref{fig:salt_skin}).
The interface P\'eclet number \(\lambda|V_n|/D_c\) stays below
\(0.07\) throughout, so the diffuse layer resolves the salt boundary layer.
The salt fraction at the interface exceeds the mean of the brine by at
most about \(0.06\) in the initial stage and by \(0.02\) at \(t=0.5\); this
difference is the bulk gradient that drives salt from the interface into
the droplet, not a layer inside the diffuse interface. For the slow late
stage, the zero-evaporation salt fraction of Section~\ref{subsec:evaporation_law} is
the more precise test, because it checks where the interface stops rather
than how fast it moves.

\subsubsection{Interface-thickness dependence}\label{subsec:robustness}

The interface thickness \(\lambda\) is a model parameter of every diffuse-interface method. To see how strongly the results depend on it, the sessile precipitation benchmark was repeated for \(\lambda=0.014\), \(0.018\), and \(0.024\) at the same grid and time step.

\begin{figure}[ht]
\centering
\includegraphics[width=.72\textwidth]{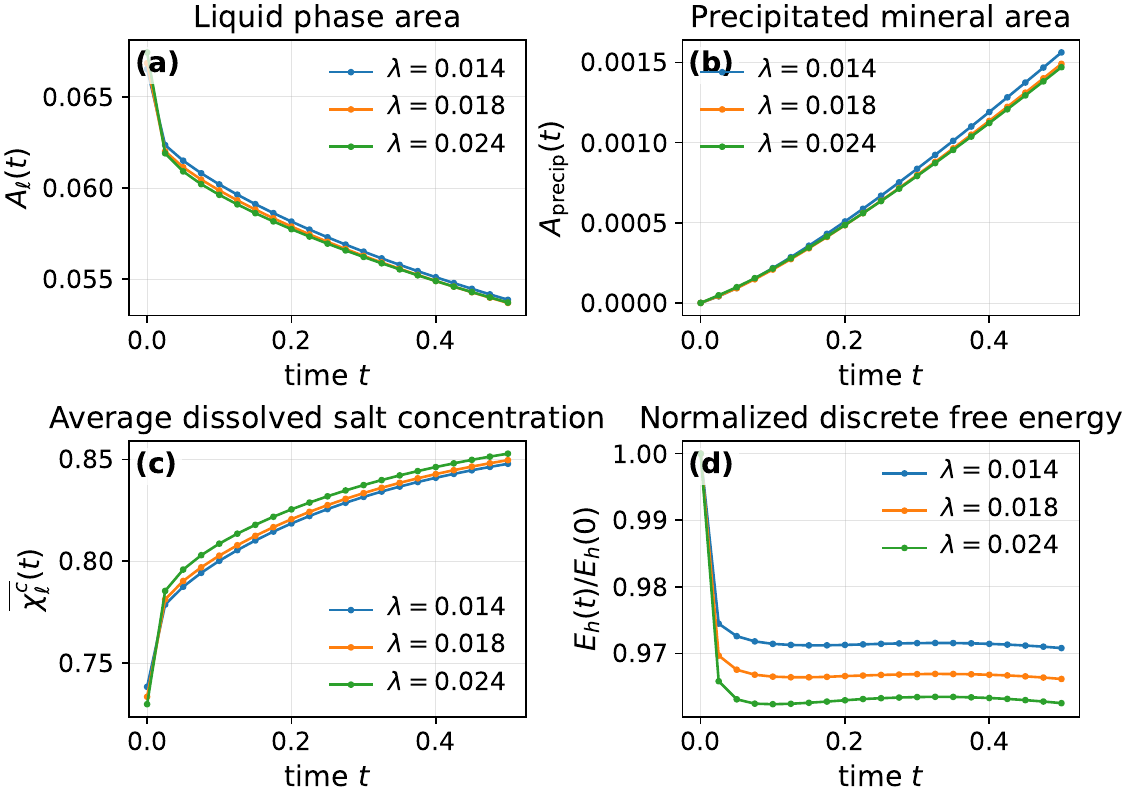}
\caption{Interface-thickness study for the sessile precipitation benchmark, \(\lambda=0.014\), \(0.018\), \(0.024\): (a) liquid area, (b) precipitated mineral area, (c) average dissolved salt fraction, and (d) normalized discrete free energy.}
\label{fig:robustness}
\end{figure}

Figure~\ref{fig:robustness} shows that the results depend only weakly on
\(\lambda\). At \(t=0.5\), going from \(\lambda=0.014\) to \(0.024\), the liquid area and the mean salt fraction change by less than \(0.4\%\) and \(0.6\%\), respectively. The precipitated area decreases from about \(1.56\times10^{-3}\) to \(1.47\times10^{-3}\), a spread of about \(6\%\) of the \(\lambda=0.018\) value. The relative decrease of the normalized free energy grows from \(2.9\%\) to \(3.7\%\), most of it in the initial transient.
The weak dependence is consistent with the choice of the salt diffusivity
(\ref{subsec:numerical_setup}): with \(\lambda V/D_c\ll1\), the
diffuse layer resolves the salt boundary layer. The
remaining dependence of the precipitated area is of the same size as the
discretization error (\ref{subsec:disc_convergence}). Because
\(\lambda/\Delta x\) changes with \(\lambda\) in this study, the two
effects cannot be separated here. The next subsection therefore varies
\(\lambda\) at fixed \(\lambda/\Delta x\).

\subsubsection{Limit of vanishing interface thickness}\label{subsec:lambda_limit}
\begin{figure}[htbp]
\centering
\includegraphics[width=\textwidth]{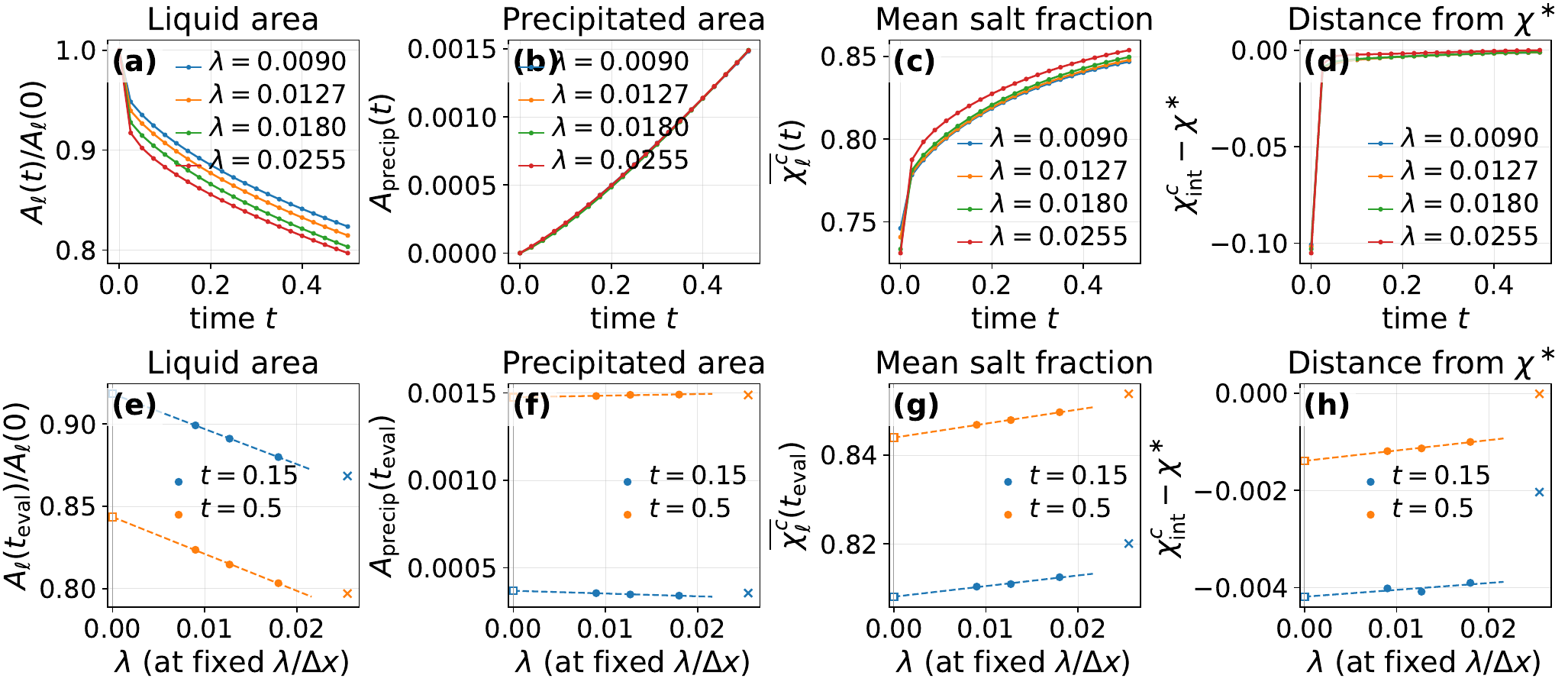}
\caption{Limit \(\lambda\to0\) of the sessile precipitation benchmark at fixed \(\lambda/\Delta x=5.76\). (a)--(d) Liquid area, precipitated mineral area, mean salt fraction of the brine, and distance \(\chi^c_{\mathrm{int}}-\chi^\ast\) from the zero-evaporation salt fraction, for four interface thicknesses. (e)--(h) The same quantities at \(t=0.15\) and \(t=0.5\) versus \(\lambda\), with linear fits through \(\lambda\le0.018\) (dashed) and the extrapolated values at \(\lambda=0\) (open squares); crosses mark \(\lambda=0.0255\), which is not used in the fits.}
\label{fig:lambda_limit}
\end{figure}

To isolate the finite-thickness effect, the sessile precipitation
benchmark was repeated for \(\lambda=0.009\), \(0.0127\), \(0.018\), and
\(0.0255\) at fixed \(\lambda/\Delta x=5.76\). Holding this ratio fixed
keeps the number of cells across the interface constant, so the study
follows the joint limit \(\lambda,\Delta x\to0\). The grid error at fixed
\(\lambda\) is quantified separately in
\ref{subsec:disc_convergence}; for the liquid area it is about
\(0.3\%\), much smaller than the effects of \(\lambda\) reported below.
The grid is refined with
\(1/\lambda\), from \(226\times131\) to \(640\times372\) cells, and the time
step is scaled as \(\Delta t=10^{-4}(\lambda/0.018)^2\) for
\(\lambda<0.018\). Figure~\ref{fig:lambda_limit} shows the diagnostics
and their linear extrapolation to \(\lambda\to0\). The fits use the
three values \(\lambda\le0.018\); the largest value is discussed at the
end of this subsection.

The precipitated area is essentially independent of \(\lambda\): at
\(t=0.5\), the four values differ by \(0.6\%\), without a trend. The
zero-evaporation condition also persists. At \(t=0.5\), the distance
\(\chi^c_{\mathrm{int}}-\chi^\ast\) is \(-0.0012\), \(-0.0011\), \(-0.0010\),
and \(-1\times10^{-5}\) for the four values of \(\lambda\), and the linear
extrapolation gives \(-0.0014\) at \(\lambda=0\). The zero-evaporation salt fraction of Section~\ref{subsec:evaporation_law}
is therefore not an artefact of the finite interface thickness.

The liquid area, in contrast, has a clear first-order dependence on
\(\lambda\). At \(t=0.5\), the liquid lost is \(17.6\%\), \(18.5\%\),
\(19.7\%\), and \(20.3\%\) of the initial area, and \(15.6\%\) when
extrapolated to \(\lambda=0\) (\(R^2=0.999\)). At the production value
\(\lambda=0.018\), the liquid loss is therefore overestimated by about a
quarter, which is \(4\%\) of the liquid area. Most of this difference
arises at the start of the run (panel a). Between \(t=0.15\) and
\(t=0.5\), the three smallest values of \(\lambda\) lose the same amount
of liquid to within \(1.3\%\), so the later evaporation rate is nearly
independent of \(\lambda\). The early difference is consistent with the
initial adjustment of the diffuse profile to the chemical energy
(Section~\ref{subsec:evaporation_law}), which involves a volume
proportional to \(\lambda\). The mean salt fraction follows the liquid
loss; at \(t=0.5\), it is \(0.7\%\) higher at \(\lambda=0.018\) than in the
extrapolated limit. The largest thickness, \(\lambda=0.0255\), deviates
from the linear trend in the salt fraction, the distance from \(\chi^\ast\), and the
late liquid loss. At this thickness, the diffuse layer at the apex
begins to overlap the layer along the substrate; already at
\(\lambda=0.024\), \(\varphi_3\) appears at \(\xi\approx-5\) in the apex
profile (Figure~\ref{fig:profile_collapse}). The interface is then no
longer thin compared with the droplet, and the inner expansion of
Section~\ref{sec:sharp_interface_asymptotics} does not apply. We therefore regard
\(\lambda\lesssim0.02\) as the asymptotic regime and exclude
\(\lambda=0.0255\) from the extrapolations.

\section{Parameters for the numerical benchmarks}
\label{app:benchmark_parameters}

All quantities reported in this appendix are nondimensional according to the
computational scaling introduced in \ref{app:numerics}, particularly
Eq.~\eqref{eq:computational_scaling}.
Unless stated otherwise, the three benchmarks use the common parameters listed
in Table~\ref{tab:common_numerical_parameters}. Parameters that define the
individual geometries, initial data, and active physical mechanisms are given
in Table~\ref{tab:benchmark_specific_parameters}.

\begin{table}[htbp]
    \centering
    \caption{Common nondimensional model and numerical parameters used in the
    benchmark computations.}
    \label{tab:common_numerical_parameters}
    \small
    \begin{tabular}{@{}lll@{}}
        \toprule
        Quantity & Symbol & Value \\
        \midrule
        Computational domain
            & $\Omega$
            & $(0,1)\times(0,0.58)$ \\
        Finite-volume grid
            & $N_x\times N_y$
            & $320\times186$ \\
        Cell widths
            & $\Delta x,\Delta y$
            & $1/320,\;0.58/186$ \\
        Time-step size
            & $\Delta t$
            & $10^{-4}$ \\
        Output interval
            & $N_{\mathrm{save}}$
            & $250$ time steps \\
        Diffuse-interface thickness
            & $\lambda$
            & $0.018$ \\
        Phase-field mobility
            & $M=\omega/\tau$ ($\omega=1$)
            & $0.08$ \\
        Linear stabilization coefficient
            & $S_{\rm st}$
            & $4c=4.0$ \\
        Triple-well coefficients
            & $(c_\ell,c_g,c_m)$
            & $(1,1,1)$ (equal; neutral wetting) \\
        Solute diffusivity
            & $D_c$
            & $\Dcval$ \\
        Vapour diffusivity in the gas
            & $D_g^v$
            & $0.6$ \\
        Vapour saturation value
            & $\chi_{g,\mathrm{sat}}^v$
            & $0.35$ \\
        Solute equilibrium value
            & $\chi_{\ell,\mathrm{eq}}^c$
            & $0.65$ \\
        Interfacial-source weight
            & $C_\gamma$ in $\gamma_{ij}=C_\gamma\lambda\sqrt{\delta_{ij}}\varphi_i\varphi_j$
            & $1$ \\
        Densities of brine and gas
            & $(\rho_\ell,\rho_g)$
            & $(1,\,0.5)$ \\
        Thermodynamic factors of $\psi_c,\psi_v$
            & $(a_c,a_v)$
            & $(\acval,\,10)$ \\
        Perspective regularization
            & $\varepsilon_\ell$
            & $10^{-2}$ \\
        Salt density of the mineral phase
            & $\rho_m^\ast$
            & $1.8$ \\
        Safety factor on $\sigma$ at factorization
            & ---
            & $1.5$ \\
        Reference salt fraction in $e_1$
            & $\chi^c_{\mathrm{ref}}$
            & $\chi^c_{eq}$ \\
        Onsager calibration
            & ---
            & pointwise, Eq.~\eqref{eq:tc_pointwise} \\
        Lower bound of $Q_c,Q_e$
            & ---
            & $10^{-8}$ \\
        Capillary pre-equilibration time (chemistry active)
            & $t_{\mathrm{pre}}$
            & $\tpreeq$ \\
        Initial scalar cutoff in mineral
            & $\varphi_{m,\mathrm{cut}}$
            & $0.75$ \\
        Refactorization tolerance for $\rho(\varPhi)$
            & $\max|\Delta\rho|/\rho$
            & $0.02$ \\
        Transport solver (PCG) relative tolerance
            & ---
            & $10^{-13}$ \\
        \bottomrule
    \end{tabular}
\end{table}

\begin{table}[htbp]
    \centering
    \caption{Benchmark-specific nondimensional parameters and initial
    conditions. Here CA denotes the diffuse triple-junction contact-angle
    relaxation test,
    EP the sessile evaporation--precipitation test, and PC the pore-clogging
    test. The concentration entries give the initial values in the indicated
    bulk phases.}
    \label{tab:benchmark_specific_parameters}
    \small
    \setlength{\tabcolsep}{4.5pt}
    \begin{tabularx}{\textwidth}{@{}>{\raggedright\arraybackslash}X
        >{\centering\arraybackslash}p{0.14\textwidth}
        >{\centering\arraybackslash}p{0.18\textwidth}
        >{\centering\arraybackslash}p{0.18\textwidth}@{}}
        \toprule
        Parameter & CA & EP & PC \\
        \midrule
        Substrate height $y_s$
            & $0.075$ & $0.075$ & $0.075$ \\
        Droplet centre $x_c$
            & $0.50$ & $0.50$ & $0.50$ \\
        Droplet radius $R_0$
            & $0.205$ & $0.205$ & $0.205$ \\
        Initial geometric contact angle
            & $120^\circ$ & $90^\circ$ & $90^\circ$ \\
        Prescribed Young angle $\theta_Y$
            & $90^\circ$ & --- & --- \\
        Contact-angle tolerance
            & $1^\circ$ & --- & --- \\
        Evaporation coefficient $R_{\mathrm{evap}}=R_{\ell g}$ (linear law)
            & $0$ & $0.15$ & $0.15$ \\
        Precipitation coefficient $R_{\mathrm{prec}}=R_{\ell m}$ (quadratic law)
            & $0$ & $0.014$ & $0.014$ \\
        Initial salt fraction of the brine $\chi^c$
            & $0$ & $0.76$ & $0.78$ \\
        Initial vapour fraction of the gas $\chi^v$$^{\dagger}$
            & $0$ & $0.08$ & $0.08$ \\
        Vapour reservoir (top boundary) $\chi^v_{\rm amb}$$^{\dagger}$
            & --- & $0.08$ & $0.08$ \\
        Mineral representation
            & diffuse substrate
            & diffuse substrate
            & diffuse substrate and grains \\
        Mineral exchange (immobile crystal)
            & none
            & precipitation or dissolution, inert substrate
            & precipitation or dissolution, inert substrate \\
        Chemical energy $E_{ch}$
            & inactive & active & active \\
        Liquid-area multiplier
            & active & inactive & inactive \\
        Number of time steps $N_t$
            & $20000^{\ast}$ & $5000$ & $40000$ \\
        Final time $t_f=N_t\Delta t$
            & $2.0^{\ast}$ & $0.5$ & $4.0$ \\
        \bottomrule
    \end{tabularx}

    \vspace{0.4em}
    \parbox{0.96\textwidth}{\footnotesize
    ${}^{\ast}$The contact-angle values correspond to the manuscript run
    reporting $t_{\mathrm{final}}=2.0$. The Python class default is
    $N_t=5000$; hence this calculation requires the command-line override
    \texttt{--steps 20000}.

    ${}^{\dagger}$The salt fraction $\chi^c$ is a property of the brine and
    the vapour fraction $\chi^v$ a property of the gas
    (Section~\ref{subsec:tc_energy}); both are initialized uniformly. The
    ambient vapour fraction of the top reservoir equals the initial gas
    value, i.e.\ relative humidity $\chi^v_{\rm amb}/\chi^v_{sat}\approx0.23$,
    so the droplet is exposed to undersaturated gas
    (Section~\ref{subsec:test_2}).}
\end{table}

\begin{table}[htbp]
    \centering
    \caption{Additional geometry used in the pore-clogging benchmark and
    parameter variations used for the interface-thickness study and the
    evaporation-law tests (Section~\ref{subsec:evaporation_law}).}
    \label{tab:auxiliary_benchmark_parameters}
    \small
    \begin{tabular}{@{}lll@{}}
        \toprule
        Quantity & Symbol or definition & Value \\
        \midrule
        Grain centres
            & $(x_{g,1},y_{g,1})$, $(x_{g,2},y_{g,2})$
            & $(0.38,0.22)$, $(0.62,0.22)$ \\
        Grain radii
            & $R_{g,1}=R_{g,2}$
            & $0.065$ \\
        Liquid-bridge centre
            & $(x_b,y_b)$
            & $(0.50,0.22)$ \\
        Liquid-bridge semiaxes
            & $(a_b,b_b)$
            & $(0.24,0.10)$ \\
        Columns for the grain--substrate gap
            & $|x-x_g|<0.9\,R_g$
            & below either grain \\
        Interface-thickness study
            & $\lambda$
            & $0.014,\;0.018,\;0.024$ \\
        Humidity sweep
            & $\chi^v_{\mathrm{amb}}/\chi^v_{sat}$
            & $0.06,\;0.23,\;0.40,\;0.57,\;0.74,\;1$ \\
        Vapour-diffusivity sweep
            & $D_v$
            & $0.01,\;0.02,\;0.05,\;0.1,\;0.2,\;0.6,\;1.8$ \\
        Rate window (humidity / \(D_v\) sweep)
            & $t$
            & $\ratewindow$ / $\ratewindowdv$ \\
        \bottomrule
    \end{tabular}
\end{table}

The interface-thickness computations retain all other parameters of the
selected benchmark. The energy-dissipation and interface-velocity plots are
post-processing diagnostics of the corresponding completed benchmark runs and
therefore do not introduce additional simulation parameters.

%========================================================================
%========================================================================
% --- Bibliography Section ---

%========================================================================
%========================================================================

\end{document}